\documentclass[11pt,a4paper]{article}
\pdfoutput=1
\usepackage[margin=2.55cm]{geometry}
\usepackage[T1]{fontenc}
\usepackage[utf8]{inputenc}
\usepackage{amsmath,amssymb,mathtools}
\usepackage{xcolor}
\usepackage[nosort]{cite}
\usepackage{microtype}
\usepackage{bm}
\usepackage{titlesec,lmodern}
\usepackage{graphicx,booktabs}
\usepackage{tikz}
\usetikzlibrary{arrows.meta,decorations.markings,patterns.meta}
\usepackage{tabularx,array,enumitem,placeins,needspace}
\usepackage[symbol]{footmisc}
\usepackage{hyperref}
\usepackage{orcidlink}
\definecolor{midblue}{rgb}{0,0,0.5}
\hypersetup{
	colorlinks=true,linkcolor=midblue,citecolor=green!60!black,urlcolor=midblue,
	pdftitle={Geodesic focusing and signal delays in scalar--tensor effective field theory},
	pdfauthor={Bum-Hoon Lee, Nils A. Nilsson, Somyadip Thakur},
	pdfsubject={Geodesic focusing, signal delays and scalar--tensor effective field theory},
	pdfkeywords={causality, closed timelike curves, effective field theory, time delay, k-essence, Van Stockum}
}
\providecommand{\doi}[1]{doi: \href{https://doi.org/#1}{{\urlstyle{rm}\nolinkurl{#1}}}}

\allowdisplaybreaks[2]
\titleformat{\section}{\large\bfseries}{\thesection}{0.75em}{}
\titleformat{\subsection}{\normalsize\bfseries}{\thesubsection}{0.75em}{}
\titlespacing*{\section}{0pt}{2.1ex plus .5ex minus .2ex}{1.0ex}
\titlespacing*{\subsection}{0pt}{1.7ex plus .4ex minus .2ex}{0.7ex}
\numberwithin{equation}{section}

\definecolor{deepblue}{RGB}{31,79,121}
\definecolor{deepred}{RGB}{139,36,28}
\definecolor{softgray}{RGB}{245,245,245}

\newcommand{\dd}{\mathrm d}
\newcommand{\mpl}{M_{\rm Pl}}
\newcommand{\Leff}{\Lambda_{\rm eff}}
\newcommand{\avg}[1]{\left\langle #1\right\rangle}

\newcommand{\order}{\mathcal O}

\newcolumntype{L}[1]{>{\raggedright\arraybackslash}p{#1}}
\newcolumntype{Y}{>{\raggedright\arraybackslash}X}

\begin{document}
\setcounter{secnumdepth}{2}
\setcounter{tocdepth}{2}
\pagenumbering{roman}
\thispagestyle{empty}
	\renewcommand{\thefootnote}{\fnsymbol{footnote}}
	\vspace*{1.5em}
	\begin{center}
		{\LARGE\bfseries Geodesic focusing and signal delays in scalar--tensor effective field theory\par}
		\vspace{2.1em}
		{\large
  Bum-Hoon Lee\,\orcidlink{0009-0008-3322-2087}%
  \textsuperscript{a,b,c}\footnote{\texttt{bhl@sogang.ac.kr}},\quad
  Nils A. Nilsson\,\orcidlink{0000-0001-6949-3956}%
  \textsuperscript{d,e}\footnote{\texttt{nilsson@ibs.re.kr}},\quad
  Somyadip Thakur\,\orcidlink{0000-0003-2376-5906}%
  \textsuperscript{b}\footnote{\texttt{smydp3thkr@gmail.com}}\par}
		\vspace{0.45em}
		{\itshape
			$^a$Department of Physics, Shanghai University, Shanghai 200444, China\\[0.3em]
			$^b$Center for Quantum Spacetime, Sogang University, Seoul 121-742, Korea\\[0.3em]
			$^c$Department of Physics, Sogang University, Seoul 121-742, Korea\\[0.3em]
			$^d$Cosmology, Gravity and Astroparticle Physics Group,
			Center for Theoretical Physics of the Universe,
			Institute for Basic Science, Daejeon 34126, Korea\\[0.3em]
			$^e$LTE, Observatoire de Paris, Universit\'e PSL, CNRS, LNE, Sorbonne Universit\'e,\newline
			61 avenue de l'Observatoire, 75014 Paris, France\par}
		\vspace{0.45em}
         
	\end{center}

	\renewcommand{\thefootnote}{\arabic{footnote}}
	\setcounter{footnote}{0}

	\vspace{5.0em}
	\hrule
	\vspace{1.0em}
	\noindent\textbf{Abstract.}\quad
	We use the gravitational index theorem to derive a focusing test for a null
	geodesic from an emitter to a receiver. If the test gives a positive
	result, a signal from the same emission event can arrive earlier along
	another path. In scalar--tensor
	effective field theory, we calculate how an interaction changes this condition
	through its effect on the propagation metric and the signal path. In the slowly
	rotating Van Stockum cylinder, the first radar signal returns sooner than
	in flat spacetime for the same radial distance measured with rods, even
	though $R_{ab}k^ak^b>0$ on both legs. Faster rotation allows closed timelike
	curves in the exterior. Suppose the first scalar and light signals follow the same isolated path
	at zero coupling. Gravitational backreaction and the motion of the
	apparatus then shift both arrival times equally at first order. These
	shifts cancel when the receiver compares the two clock readings.
	In a plane-symmetric solution of quadratic $k$-essence, a negative quartic
	coupling makes the scalar arrive before light even though both modes share
	a time function. For the scales we study, a bound on the quartic coupling
	from gravitational scattering limits the first-order advance to much less
	than one pulse width.
	\vspace{1.0em}
	\hrule
	\vspace{1.0em}
	\vspace{0.8em}
	\vspace{1.2em}
	
	\clearpage
\tableofcontents
\clearpage
\pagenumbering{arabic}
	\newpage
	\section{Introduction}
	\label{sec:intro}

General relativity admits closed timelike curves (CTCs), along which an
observer can return to an event in their own past. Such curves occur in
the rotating universe of G\"odel \cite{Godel1949} and in the vacuum
exterior of the Van Stockum cylinder \cite{vanStockum1937,Tipler1974}.
In the latter case, sufficiently rapid rotation makes a circle at fixed
time and radius timelike, so an observer can return to the same event
after one revolution. These solutions raised the question of whether
CTCs could form in a spacetime that was initially causal, but the chronology
protection conjecture proposes that the laws of physics prevent their
formation \cite{Hawking1992}. Related questions arise in theories in
which different fields propagate at different speeds, and where a scalar signal
can arrive before light even when time increases along every
allowed path of both signals \cite{BabichevEtAl2008}.

Different propagation speeds arise naturally in gravitational effective
field theory (EFT). Corrections to photon propagation in curved
spacetime were found in \cite{DrummondHathrell1980}, and distinct
propagation cones for different graviton polarisations were studied in for example
\cite{ReallTanahashiWay2014,PapalloReall2017,Reall2021}. Cosmologically, such effects appear for example in $k$-inflation, where the nonlinear dependence
of the Lagrangian on the scalar kinetic term allows scalar perturbations
to travel at a speed different from that of light
\cite{GarrigaMukhanov1999}. The effective metric governing such
perturbations was later studied on more general backgrounds, including
cases in which the scalar travels faster than light
\cite{BabichevEtAl2008}. Subsequent work
identified the effective metric that governs these perturbations on
more general backgrounds and examined when it allows propagation faster
than light \cite{BabichevEtAl2008}. The choice of time slices on which
the scalar evolution is well posed was studied further in
\cite{SawickiTrenklerVikman2025}.

To predict which signal reaches a receiver first, one must also
determine which paths are available from the emission event. The
Raychaudhuri equation describes how curvature, shear and rotation
affect the expansion of a bundle of geodesics
\cite{Raychaudhuri1955,Borde1987}. To complement this, we use the gravitational index theorem\footnote{In the mathematical literature, this result is known as the Morse index theorem. We use its formulation for null geodesics~\cite{BeemEhrlich1979}.} to address whether neighbouring null geodesics from the
emitter refocus before reception~\cite{HawkingEllis1973,BeemEhrlich1979}? If they do, and the signal can
follow paths in that neighbourhood, another path can reach a timelike
receiver earlier \cite{Witten2020,FewsterKontou2020}. This gives a
necessary inequality on the Ricci curvature along any null geodesic
that gives the first arrival. The same inequality was derived from the
Raychaudhuri equation after a conformal rescaling in
\cite{LeichenauerLevine2019}. To turn a statement about first arrival
into a measured delay, we also need a reference signal and a clock
that records both arrivals. Such arrival times and scattering amplitudes have both been used to
constrain EFT interactions \cite{AdamsEtAl2006,CamanhoEtAl2016}. For
a scalar in flat spacetime, a dispersion relation for the scattering
amplitude can fix the sign of a derivative interaction
\cite{AdamsEtAl2006,deRhamEtAl2017}. Including gravity introduces a
pole from graviton exchange, and the bound then depends on the
high-energy behaviour of the amplitude \cite{TokudaEtAl2020}.
A complementary approach is to consider whether an EFT interaction produces a
time advance large enough to resolve at frequencies below the cutoff
\cite{GoonHinterbichler2017,deRhamTolley2020}. This has been
applied to gravitational perturbations around black holes
\cite{deRhamTolleyZhang2022} and to signals on scalar backgrounds
\cite{CarrilloGonzalezEtAl2022}. A related calculation in an expanding
universe was used to compare how far a scalar perturbation and a photon travel
over the same time interval \cite{CarrilloGonzalez2024}. The receiver measures the arrival time of a pulse by locating its peak, 
and the peak can arrive ahead of another pulse even when propagation
respects the light cone \cite{HollowoodShore2016}.

In this paper, we derive how an EFT interaction changes the curvature
condition for neighbouring signal paths to refocus before reception.
The interaction changes both the metric governing propagation and the
path along which the signal samples the curvature. In the slowly
rotating Van Stockum cylinder, we show that the first radar signal
returns sooner than in flat spacetime for the same proper radial
distance between the central observer and the mirror, even though
$R_{ab}k^ak^b>0$ on both the outward and return paths. We then
calculate the arrival-time difference between a scalar signal and
light emitted at the same event. If the two signals share an isolated
path of earliest arrival at zero coupling, gravitational backreaction
and the motion of the apparatus shift both arrival times equally at
first order. These shifts cancel when the receiver compares the two
readings on its clock. In a plane-symmetric solution of quadratic
$k$-essence, a negative quartic coupling makes the scalar arrive
before light while both modes still share a time function. For the
scales considered here, the bound on the coupling from gravitational
scattering keeps the leading advance much smaller than one pulse width
at every propagation distance for which the EFT applies.


The paper is organised as follows. 
In Section~\ref{sec:raychaudhuri}, we derive sufficient conditions for geodesic
focusing and explains when a signal can reach an observer along an earlier
path; in Section~\ref{sec:eft}, we compute how these conditions change when EFT
interactions perturb the propagation metric and the ray;
 in Section~\ref{sec:applications}, we then introduce the Van Stockum cylinder and
quadratic \(k\)-essence; we compare
signal travel times in these models using the observer's proper time in Section~\ref{sec:timedelay-synthesis}; 
we use a gravitational scattering bound
on the quartic coupling to assess whether the scalar time advance is
resolvable in Section~\ref{sec:quantum-consistency}; in Section~\ref{sec:conclusion} we discuss the results and their
range of validity.
We use metric signature $(-+++)$ and units $c=\hbar=1$, $\mpl^{-2}=8\pi G$, where $\mpl$ is the reduced Planck mass.

	\section{Geodesic focusing}
	\label{sec:raychaudhuri}
	\label{sec:global}
	
	A signal can follow a null geodesic to the receiver even when another
	path permits earlier reception. We examine when curvature makes
	geodesics from the emitter refocus before reception. To determine a
	delay, we also compare the arrival time with that of a reference signal.
	Both questions depend on where the signals can travel. In particular,
	access to a closed timelike curve can change whether the receiver
	records a first arrival at all.
	
	We describe propagation with a Lorentzian metric \(G_{ab}\) in \(D>2\)
	dimensions. We take \(G_{ab}\) to be smooth, fix a time orientation
	and use mostly-plus signature. The propagation metric can be the
	spacetime metric \(g_{ab}\) or an effective metric for the mode.
	Matter clocks measure proper time with \(g_{ab}\) in both cases.
	The null cone fixes the effective metric up to a conformal factor, which we must specify to
	calculate curvature and affine intervals. In Section~\ref{sec:general-eft},
	we obtain the propagation metric from the field equations.
	
	\subsection{A criterion for conjugate points}
	\label{sec:finite-identities}
	\label{sec:conjugate-criteria}
	
	Consider a bundle of null geodesics with tangent
	\(k^a=\dd x^a/\dd\lambda\), where \(\lambda\) is an affine parameter.
	In four spacetime dimensions, the cross-section of the bundle has two
	spatial directions transverse to propagation. In \(D\) dimensions,
	these \(D-2\) directions form the screen space. The expansion
	\(\theta\) gives the fractional rate of change of the cross-sectional
	area. The shear \(\sigma_{ab}\) describes the change in shape, and the
	twist \(\omega_{ab}\) describes the local rotation of the bundle.
	For timelike curves with unit tangent \(u^a\), we write the corresponding quantities as
	\(\Theta,\Sigma_{ab},\Omega_{ab}\) and the acceleration as
	\(A^a=u^b\nabla_bu^a\). The Raychaudhuri equations give the change in
	expansion along the null and timelike curves,
	\begin{align}
		\theta'&=-\frac{\theta^2}{D-2}-\sigma^2+\omega^2-R_{kk},
		\label{eq:null-ray}\\
		\dot\Theta&=-\frac{\Theta^2}{D-1}-\Sigma^2+\Omega^2-R_{uu}
		+\nabla_a A^a,
		\label{eq:timelike-ray}
	\end{align}
	where \(R_{kk}=R_{ab}k^ak^b\) and \(R_{uu}=R_{ab}u^au^b\).
	Primes denote derivatives with respect to \(\lambda\) and dots denote
	derivatives with respect to the proper time \(\tau\) of the metric \(G\).
	To relate the Ricci curvature along a geodesic to the expansion at
	its endpoints, we integrate over \([\lambda_1,\lambda_2]\). We write
	\(L_\lambda=\lambda_2-\lambda_1\), \(\theta_i=\theta(\lambda_i)\) and
	\(\avg{Q}_\lambda=L_\lambda^{-1}\int_{\lambda_1}^{\lambda_2}Q\,\dd\lambda\).
	For timelike curves, we average over the proper time
	\(T=\tau_2-\tau_1\) and write \(\Theta_i=\Theta(\tau_i)\).
	The two averages give
	\begin{align}
		\avg{R_{kk}}_\lambda
		&=-\frac{\theta_2-\theta_1}{L_\lambda}
		-\avg{\frac{\theta^2}{D-2}}_\lambda
		-\avg{\sigma^2}_\lambda+\avg{\omega^2}_\lambda,
		\label{eq:null-avg-identity}\\
		\avg{R_{uu}}_\tau
		&=-\frac{\Theta_2-\Theta_1}{T}
		-\avg{\frac{\Theta^2}{D-1}}_\tau
		-\avg{\Sigma^2}_\tau+\avg{\Omega^2}_\tau
		+\avg{\nabla_aA^a}_\tau.
		\label{eq:timelike-avg}
	\end{align}
	The null boundary term vanishes when the expansion has the same value
	at both endpoints, \(\theta(\lambda_2)=\theta(\lambda_1)\). The
	corresponding condition for timelike curves is \(\Theta(\tau_2)=\Theta(\tau_1)\).
	Both conditions involve the whole bundle. A geodesic can return to
	its starting point even when the surrounding bundle has a different
	expansion on return. For a bundle of timelike geodesics the
	acceleration vanishes throughout a neighbourhood. More generally, the
	acceleration term drops out of the average if \(\nabla_a A^a\)
	integrates to zero along the curve. These identities relate the average
	curvature to the evolution of a bundle \cite{Raychaudhuri1955,Borde1987}.
	At a caustic the expansion becomes singular. To test whether geodesics
	from one emission event refocus before reception, we vary a single
	geodesic in directions transverse to its tangent. For a null tangent
	\(k\), the orthogonal space \(k^\perp\) contains the vectors \(w\)
	satisfying \(G_{ab}w^ak^b=0\), including \(k\) itself. Adding a multiple
	of \(k\) to a displacement leaves its transverse part unchanged.
	The quotient \(k^\perp/\operatorname{span}\{k\}\) therefore gives the
	\((D-2)\)-dimensional screen space. For a unit timelike tangent, the
	orthogonal space already has \(D-1\) spacelike directions.
	
	Along either geodesic we parallel transport an orthonormal transverse
	frame \(E_A\) and write \(v\) for the tangent. A Jacobi field describes
	the separation between neighbouring geodesics to first order. If a
	nonzero transverse Jacobi field vanishes at the initial point and again
	at a later point, the geodesics refocus in that direction to first
	order. We call these two points conjugate. Let \(s\) denote an affine
	parameter along a null geodesic or proper time in \(G\) along a
	timelike geodesic. Using primes for derivatives with respect to \(s\),
	we write the geodesic-deviation equation for the components of the
	Jacobi field as
	\begin{equation}
		(J^A)''+\mathcal R^A{}_B J^B=0,\qquad
		\mathcal R_{AB}=R_{abcd}E_A^a v^bE_B^c v^d,\qquad
		\sum_A\mathcal R_{AA}=R_{ab}v^a v^b.
		\label{eq:index-tidal-matrix}
	\end{equation}
	
	The tidal matrix \(\mathcal R_{AB}\) determines the relative
	acceleration of neighbouring geodesics. To test for a conjugate point,
	we hold both endpoints fixed and vary the geodesic between them.
	For two transverse displacements \(V,W\) that vanish at the endpoints,
	we write the index form as
	\begin{equation}
		I[V,W]=\int\left[\delta_{AB}(V^A)'(W^B)'
		-\mathcal R_{AB}V^A W^B\right]\dd s.
		\label{eq:index-form-definition}
	\end{equation}
	The integral runs from \(s_1\) to \(s_2\). For \(W=V\), the first term
	measures how the displacement changes along the geodesic, while the
	second couples it to the tidal curvature. To test one transverse
	direction, we set \(V=f(s)E_A\) and vary the real function \(f\)
	without solving the Jacobi equation.
	Holding the endpoints fixed requires \(f(s_1)=f(s_2)=0\), and the
	derivative term requires a finite integral of \(|f'|^2\). These
	requirements give the space of test functions and its norm,
	\begin{equation}
		\begin{gathered}
			H_0^1([s_1,s_2];\mathbb R)
			=\{f\in H^1([s_1,s_2];\mathbb R):f(s_1)=f(s_2)=0\},\\
			\|f\|_0^2=\int_{s_1}^{s_2}|f'(s)|^2\,\dd s.
		\end{gathered}
		\label{eq:trial-profile-space}
	\end{equation}
	Here \(H^1\) consists of square-integrable functions with
	square-integrable weak derivatives. Defining the derivative by
	integration by parts admits continuous, piecewise-smooth profiles as
	well as smooth ones. On this finite interval each profile agrees almost
	everywhere with a continuous function. Its values at \(s_1\) and \(s_2\)
	fix its endpoint values. The sine functions
	\(\sin[n\pi(s-s_1)/(s_2-s_1)]\), with \(n=1,2,\ldots\), form a
	complete basis in this norm. We give the expansion and justify the
	choice of norm in Appendix~\ref{app:index}.
	When the curvature varies along the geodesic, the curvature term can
	couple different sine modes. The index form can then take a negative
	value on their superposition even when it is nonnegative on each mode
	separately.
	
	Between emission and reception, the path must have room to move slightly
	in each transverse direction. If a guide or a reflecting boundary restricts
	the signal's motion, each displacement must satisfy its boundary conditions.
	The reception events we compare must also lie in the propagation region.
	
	Consider a future-directed null geodesic \(\gamma\) from emission at \(p\)
	to reception at \(q\) in the smooth Lorentzian metric \(G_{ab}\), with
	\(D>2\). To test for focusing using the Ricci curvature alone, we use the
	same real profile \(f\in H_0^1([\lambda_1,\lambda_2])\) in every transverse
	direction. The profile weights the curvature by \(f^2\) in the functional
	\begin{equation}
		\mathcal F^{(n)}_{\gamma,f}
		=\int_{\lambda_1}^{\lambda_2}
		\left[f^2R_{kk}-(D-2)(f')^2\right]\dd\lambda.
		\label{eq:null-F}
	\end{equation}
	The displacements \(V_A=fE_A\) fix both endpoints. Summing the index form
	over the transverse directions gives
	\begin{equation}
		\sum_{A=1}^{D-2} I_\gamma[fE_A,fE_A]
		=-\mathcal F^{(n)}_{\gamma,f}.
		\label{eq:null-F-trace}
	\end{equation}
	If \(\mathcal F^{(n)}_{\gamma,f}>0\) for a profile allowed in all transverse directions,
	the sum is negative. At least one transverse displacement therefore gives
	a negative index form. The index theorem then places a point conjugate to \(p\) strictly
	before \(q\) \cite{Witten2020,FewsterKontou2020}. A timelike path
	then connects \(p\) to \(q\). Since the timelike future of \(p\) is open, events sufficiently close to
	\(q\) can also be reached from \(p\). In particular, if the receiver follows
	a timelike path in \(G\) through \(q\) inside the propagation region, the
	signal can reach it slightly earlier.
	If the null signal arrives first, then
	\begin{equation}
		\mathcal F^{(n)}_{\gamma,f}\leq0
		\quad\hbox{for every }f\in H_0^1.
		\label{eq:achronal-F}
	\end{equation}
	The same inequality follows from the Raychaudhuri equation after a conformal rescaling \cite{LeichenauerLevine2019}. A conjugate point at reception alone gives a zero mode of the index form.
	In the trace, positive contributions from other directions can hide a
	negative value of the index form in one direction. To find the first arrival, we
	must compare all paths the signal can follow. Beyond the cut point another
	path allows an earlier arrival, even if the geodesic has yet to reach a
	conjugate point.
	
	For a unit timelike geodesic \(\Gamma\) of duration \(T\), the same
	construction gives
	\begin{equation}
		\mathcal F^{(t)}_{\Gamma,f}
		=\int_{\tau_1}^{\tau_2}
		\left[f^2R_{uu}-(D-1)\dot f^{\,2}\right]\dd\tau.
		\label{eq:timelike-F}
	\end{equation}
	Here \(f\) vanishes at \(\tau_1\) and \(\tau_2\). Summing the index
	form over the \(D-1\) transverse directions gives \(-\mathcal F^{(t)}\).
	If \(\mathcal F^{(t)}>0\), some transverse field has \(I[V,V]<0\).
	The second variation of proper time is \(\delta^2\tau=-I[V,V]\), so a
	nearby timelike path between the same events gives greater proper time.
	When \(G\ne g\), the propagation metric defines this proper time
	and a matter clock generally records a different interval.
	
	For uniform bounds \(R_{kk}\geq\kappa\) and \(R_{uu}\geq\kappa_t\),
	inserting the lowest sine profile on the affine interval
	\(L_\lambda=\lambda_2-\lambda_1\) or proper duration \(T\) gives
	\begin{align}
		\mathcal F^{(n)}_{\gamma,\sin}
		&\geq \frac{\kappa L_\lambda}{2}
		-\frac{(D-2)\pi^2}{2L_\lambda},
		\label{eq:null-sine}\\
		\mathcal F^{(t)}_{\Gamma,\sin}
		&\geq \frac{\kappa_t T}{2}-\frac{(D-1)\pi^2}{2T}.
		\label{eq:time-sine}
	\end{align}
	A strictly positive lower bound in either expression places a conjugate
	point in the interior. A zero lower bound leaves that question open.
	The lowest sine mode minimises \(\int|f'|^2\) at fixed \(\int f^2\),
	so it gives the strongest test available from a constant lower bound
	on the Ricci contraction alone. If the curvature varies along the
	geodesic, a different profile can give a stronger result. The
	directional Jacobi equations can also reveal focusing that the trace
	misses. Appendix~\ref{app:index} derives the bounds and the weighted
	optical identities.
	
	A constant rescaling of \(f\) multiplies \(\mathcal F\) by the square
	of the rescaling factor. If we keep the same weight at each point of
	the geodesic and change the affine parameter to
	\(\widetilde\lambda=a\lambda+b\), with \(a>0\), we obtain
	\(\widetilde{\mathcal F}^{(n)}=\mathcal F^{(n)}/a\). Both its sign and
	\(\kappa L_\lambda^2\) are invariant. Even for a fixed experiment, varying
	an EFT coefficient can change the metric, the geodesic and its affine
	interval. We account for these changes in Section~\ref{sec:wilson}.
	
	\subsection{Signal reception}
	\label{sec:focusing-to-delay}
	
	Let \(p\) be the emission event. The sets \(I_G^+(p)\) and \(J_G^+(p)\)
	contain the events that future-directed timelike and causal curves,
	respectively, can reach from \(p\) within the propagation domain.
	The difference \(E_G^+(p)=J_G^+(p)\setminus I_G^+(p)\) consists of
	events that admit a causal connection from \(p\) but no timelike one.
	Suppose the receiver follows a worldline \(x_R(\tau)\) timelike in
	\(G\), where its matter clock measures \(\tau\). The lower limit of
	the possible arrival times is
	\begin{equation}
		\tau_*^{(G)}(p;x_R)
		=\inf\{\tau:x_R(\tau)\in J_G^+(p)\}.
		\label{eq:first-arrival-time}
	\end{equation}
	The receiver records a first arrival only if some signal reaches it at
	\(\tau_*^{(G)}\). Suppose the receiver's worldline extends through this event
	inside the propagation region. The event must then lie in \(E_G^+(p)\). If it lay
	in \(I_G^+(p)\), earlier events on that worldline would also be reachable
	because \(I_G^+(p)\) is open. To establish which signal arrives first, we must compare
	paths throughout the propagation region, even when the field equations
	are locally hyperbolic and the Ricci curvature along the path is positive.
	
	Let \(q=x_R(\tau_q)\) be the event where a null signal from \(p\) reaches the
	receiver along \(\gamma\). The focusing criterion in
	Section~\ref{sec:conjugate-criteria} gives
	\begin{equation}
		\mathcal F^{(n)}_{\gamma,f}>0
		\ \Longrightarrow\ q\in I_G^+(p)
		\ \Longrightarrow\ \tau_q>\tau_*^{(G)}.
		\label{eq:focusing-first-arrival}
	\end{equation}
	Even if several signals arrive at \(q\), a positive value of the test on
	one path means that the receiver can be reached earlier. A nonpositive
	value leaves open which signal arrives first. If we use
	an approximation \(\mathcal F_{\rm app}\) with
	\(|\mathcal F-\mathcal F_{\rm app}|\leq\Delta_F\), the inequality
	\(\mathcal F_{\rm app}>\Delta_F\) ensures that the exact test also rules
	out first arrival at \(q\). Rescaling the weight must scale
	\(\Delta_F\) quadratically, just as it scales \(\mathcal F\).
	
	Suppose two modes leave the same emission event and the receiver
	records a first arrival for each. Using the same clock zero and unit
	for both readings gives the arrival difference
	\begin{equation}
		\Delta T_{s|r}=\tau_*^{(G_s)}-\tau_*^{(G_r)}.
		\label{eq:mode-first-arrival-delay}
	\end{equation}
	A positive \(\Delta T_{s|r}\) means that mode \(s\) arrives later than
	the reference mode \(r\). To determine the sign and magnitude of this
	difference we need both arrival times. If the reference experiment
	takes place in a different spacetime, we must also specify how we
	match the apparatus and the physical conditions of the two experiments.
	
	In a stationary experiment, we can find the travel time along each
	path from the null condition \cite{GibbonsEtAl2009Optical}. Let
	\(\partial_t\) be future-directed and timelike, with \(G_{tt}<0\) and
	\(G^{tt}<0\). Solving for the positive time interval gives
	\begin{equation}
		\begin{split}
			\dd t&=\beta_i\dd x^i+
			\sqrt{a_{ij}\dd x^i\dd x^j},\\
			\beta_i&=-\frac{G_{ti}}{G_{tt}},\qquad
			a_{ij}=\frac{G_{ti}G_{tj}-G_{tt}G_{ij}}{G_{tt}^{\,2}}.
		\end{split}
		\label{eq:stationary-fermat}
	\end{equation}
	Here the indices are spatial and \(a_{ij}\) is positive definite.
	The condition \(G^{tt}<0\) makes the square-root term larger than the
	magnitude of the \(\beta_i\) term, so \(\dd t>0\) for every nonzero
	displacement. Reversing a path changes only the sign of the \(\beta_i\)
	term, allowing different travel times in opposite directions.
	
	Between fixed spatial endpoints, a null geodesic makes the travel
	time \(\int\dd t\) stationary. Earliest reception requires the minimum
	over all paths the signal can follow, including paths with different
	windings and those that leave the coordinate chart. A receiver at fixed
	spatial coordinates in a stationary matter metric records the proper time
	\begin{equation}
		\Delta\tau_R=\sqrt{-g_{tt}(x_R)}\,\Delta t.
		\label{eq:stationary-receiver-clock}
	\end{equation}
	The receiver's clock measures proper time in the matter metric even when
	the arriving signal is acoustic. In both experiments, we use the same scale
	for the time coordinate \(t\) and the same zero on the receiver's clock.
	In the plane-symmetric example \(\beta_i=0\). In the rotating cylinder,
	the \(\beta_i\) term gives different travel times in opposite directions
	around the same circle.
	For a guided signal we integrate the null condition along the guide.
	For a moving receiver we determine where the signal path intersects
	the receiver's worldline.
	
	\subsection{Closed causal curves}
	
	To determine whether a causal curve can close, we must consider the
	whole domain through which the signal can travel, including any
	spacetime identifications. A contractible CTC can close without
	following a periodic coordinate. For an axial Killing coordinate \(\phi\)
	of period \(2\pi\), consider a circle away from the axis with the other
	coordinates fixed. One revolution brings us back to the same event.
	The circle is timelike where \(G_{\phi\phi}<0\) and null where
	\(G_{\phi\phi}=0\). A null circle can have nonzero acceleration, and
	the spacetime need not have a horizon at that radius.
	
	A smooth, single-valued time function \(t\) rules out closed causal
	curves throughout a domain if its gradient satisfies
	\begin{equation}
		(G^{-1})^{ab}\nabla_a t\nabla_b t<0.
		\label{eq:temporal}
	\end{equation}
	The value of \(t\) then changes strictly monotonically along every
	future-directed causal curve, which prevents the curve from returning
	to its initial event. For paths that enter an exterior, the same
	argument requires the time function to extend there with timelike
	gradient.
	
	If the emission event \(p\) lies on a CTC, then \(p\ll_G p\). We can
	join the timelike loop to any causal curve leaving \(p\) and deform the
	join to obtain
	\begin{equation}
		J_G^+(p)=I_G^+(p),\qquad E_G^+(p)=\varnothing.
		\label{eq:chronology-prompt-empty}
	\end{equation}
	If a signal from \(p\) reaches the receiver at time \(\tau\), another path
	can reach it slightly earlier, provided the receiver's worldline extends back
	that far. Each signal that follows a finite path still has a well-defined
	travel time. This distinction matters in the rotating cylinder.
	In Appendix~\ref{app:periodic-optics}, we derive further
	identities for closed geodesics when the neighbouring curves also
	satisfy the required optical conditions.
	
	\section{Characteristic geometry}
	\label{sec:general-eft}
	\label{sec:eft}
	
	An interaction can change both the spacetime geometry and the cone within
	which a mode propagates. We obtain the cone from the field equations for
	the physical modes. When a Lorentzian metric describes it, we can apply
	the focusing test of Section~\ref{sec:raychaudhuri} along a null geodesic
	of that metric. As the coupling varies, the geodesic can move through
	regions of different curvature. To calculate the arrival time we must
	also determine where it meets the receiver.
	
	\subsection{Response of the EFT background}
	
	We work in four dimensions with a fixed operator basis and renormalisation
	scale. In the focusing formulas we keep $D$ explicit to show how the result
	depends on the number of transverse directions. We set $D=4$ in the
	applications. Writing $\Phi^A$ for the metric, scalar and matter fields, with
	$A$ also labelling their components, we take the Einstein-frame action\footnote{Here \(S_{\rm m}[g,\psi]\) denotes the action for matter fields \(\psi\)
minimally coupled to \(g_{\mu\nu}\), the metric that defines the proper
time measured by matter clocks.} to be
	\begin{equation}
		\begin{split}
			S[\Phi;\bm u]
			&=S_0[\Phi]+\sum_i u_i\int\dd^4x\sqrt{-g}\,\mathcal O_i[\Phi],
		\end{split}
		\label{eq:general-eft-action}
	\end{equation}
	where
	\begin{equation}
		S_0=\int\dd^4x\sqrt{-g}
		\left[\frac{\mpl^2}{2}R
		-\frac12 Z(\phi)(\nabla\phi)^2-V(\phi)\right]+S_{\rm m}[g,\psi].
	\end{equation}
	For an operator $\mathcal O_i$ of mass dimension $4+p_i$, with $p_i>0$,
	we write the coupling as $u_i=c_i/\Lambda_i^{p_i}$. Here $c_i$ is
	dimensionless and $\Lambda_i$ is a fixed suppression scale. The potential may include vacuum energy. We
	require $Z(\bar\phi)>0$ on the reference solution. Integration by parts and
	field redefinitions remove redundant operators
	\cite{Donoghue1994,Burgess2004,CriadoPerezVictoria2019}. When we redefine fields, we transform the
	matter action and the description of the apparatus as well, so that both
	descriptions refer to the same experiment~\cite{GrojeanJiangVuong2026}. In Section~\ref{sec:wilson} we
	write $\epsilon_i=u_i$.
	
	After fixing the gauge, we write the field equations as $\mathcal E_A=0$.
	As we vary the couplings, we keep the physical initial or boundary
	conditions fixed, $\mathcal B[\Phi;\bm u]=\mathcal B_{\rm fixed}$.
	The coordinates at which we impose these conditions can still change.
	If the solution varies smoothly with the couplings, we can expand about
	$\bm u=0$,
	\begin{equation}
		\begin{aligned}
			\Phi^A(\bm u)&=\overline\Phi^A+\sum_i u_i\Phi_i^A+O(u^2),\\
			\mathcal E_A[\Phi;\bm u]
			&=\mathcal E_A^{(0)}[\Phi]
			+\sum_i u_i\mathcal E_A^{(i)}[\Phi]+O(u^2).
		\end{aligned}
		\label{eq:general-background-expansion}
	\end{equation}
	At zero coupling the background satisfies
	$\mathcal E_A^{(0)}[\overline\Phi]=0$. To find the coefficient
	$\Phi_i^A$ of $u_i$, we insert Eq.~\eqref{eq:general-background-expansion} into
	the field equations and collect the terms linear in $u_i$. We also
	differentiate the initial or boundary conditions with respect to $u_i$.
	Together these steps give
	\begin{equation}
		\begin{aligned}
			\overline{\mathcal D}_{AB}\Phi_i^B
			&=-\mathcal E_A^{(i)}[\overline\Phi],
			&\overline{\mathcal D}_{AB}
			&=\left.\frac{\delta\mathcal E_A^{(0)}}{\delta\Phi^B}\right|_{\overline\Phi},\\
			\overline{\mathcal B}_{,A}\Phi_i^A
			&=-\left.\partial_{u_i}\mathcal B\right|_{0,\overline\Phi},
			&\overline{\mathcal B}_{,A}
			&=\left.\frac{\delta\mathcal B}{\delta\Phi^A}\right|_{0,\overline\Phi}.
		\end{aligned}
		\label{eq:general-background-response}
	\end{equation}
	The interaction supplies the source $-\mathcal E_A^{(i)}[\overline\Phi]$
	for the change in the fields. The initial or boundary conditions on
	that change must respect the gauge and satisfy the constraints. A boundary at fixed physical distance,
	for example, can move in coordinates as the metric changes.
	
	For interactions with higher derivatives, we use the leading field equations
	to eliminate those derivatives to the order of the EFT expansion. We apply
	the same order reduction to the constraints and boundary conditions. This
	procedure follows the modes that approach those of the leading theory and
	must account for every physical mode within the EFT range~\cite{Glavan2018}. Modes at the
	cutoff, as well as roots whose frequencies diverge when a correction
	vanishes, require further input. If the leading operator is degenerate,
	we must examine the equations directly.
	
	\subsection{Propagation metrics from the principal symbol}
	\label{sec:general-principal}
	
	We linearise the field equations about the corrected solution and fix the
	gauge to separate the variables that evolve from those that the constraints
	determine. We then freeze the coefficients at a point and Fourier transform.
	In terms of the dynamical variables $q$ and the constraint variables $n$, we
	obtain	
	\begin{equation}
		\begin{pmatrix}
			\mathbb L_{qq}&\mathbb L_{qn}\\
			\mathbb L_{nq}&\mathbb L_{nn}
		\end{pmatrix}
		\begin{pmatrix}q\\n\end{pmatrix}=0.
		\label{eq:general-constraint-block}
	\end{equation}
	The blocks depend on position and the Fourier covector, which specifies
	frequency and wavevector. If $\mathbb L_{nn}$ is invertible, solving
	the second row for $n$ and substituting into the first gives
	\begin{equation}
		n=-\mathbb L_{nn}^{-1}\mathbb L_{nq}q,
		\qquad
		\mathbb L_{\rm phys}q=0,
		\qquad
		\mathbb L_{\rm phys}
		=\mathbb L_{qq}-\mathbb L_{qn}\mathbb L_{nn}^{-1}\mathbb L_{nq}.
		\label{eq:general-constraint-reduction}
	\end{equation}
	The second term in $\mathbb L_{\rm phys}$ gives the effect of the constraint
	variables on the dynamical equations. At a zero of $\det\mathbb L_{nn}$,
	the inverse in this Schur complement does not exist. We return to the
	original equations there, since clearing the denominator can introduce
	false roots. Eliminating $n$ can also produce an operator that is nonlocal
	in space. In that case the reduced equations may have no local
	second-order form.
	
	When a local second-order operator $\mathcal L_{\mathrm{phys}}$ exists, we
	write its highest derivatives as $K^{ab}_{IJ}\nabla_a\nabla_b q^J$, where
	$I,J$ label physical components. To isolate these terms, we separate the
	rapidly varying phase $S/\eta$ from the slowly varying amplitudes $a^I$ by
	writing $q^I=a^I(x)e^{iS(x)/\eta}$ and $\xi_a=\nabla_aS$. Expanding in the
	ratio $\eta$ of the wavelength to the scale of background variation gives	
	\begin{equation}
		e^{-iS/\eta}\mathcal L_{{\rm phys},IJ}q^J
		=-\eta^{-2}\mathbb P_{IJ}(x,\xi)a^J+O(\eta^{-1}),
		\qquad
		\mathbb P_{IJ}=K^{ab}_{IJ}\xi_a\xi_b.
		\label{eq:general-wkb-symbol}
	\end{equation}
	
	The matrix $\mathbb P$ is the principal symbol. A nonzero amplitude requires
	$\det\mathbb P=0$, which relates the frequency of the mode to its wavevector.
	Because the symbol is homogeneous in $\xi_a$, the physical wave covector
	$\xi_a/\eta$ satisfies the same condition. Geometric optics requires $L_{\rm
		bg}^{-1}\ll\omega,|\bm k|\ll\Lambda_{\rm EFT}$ in a local orthonormal frame
	of the matter metric. Here $L_{\rm bg}$ is the scale on which the background
	varies, and $\Lambda_{\rm EFT}$ includes any lower scale of strong coupling.
	We include masses and terms with fewer derivatives whenever they affect the
	timing accuracy.
	The coupling enters the principal symbol directly and through the solution
	about which we linearise. Differentiating with respect to $u_i$ gives
	\begin{equation}
		\left.\frac{\dd\mathbb P}{\dd u_i}\right|_0
		=\left.\frac{\partial\mathbb P}{\partial u_i}
		\right|_{0,\overline\Phi}
		+\delta_\Phi\overline{\mathbb P}[\Phi_i].
		\label{eq:general-symbol-response}
	\end{equation}
	The first term varies the coupling at fixed fields. For the second, we
	insert $\Phi_i$ from Eq.~\eqref{eq:general-background-response} into the
	variation of the symbol. If we eliminate constraints before taking this
	derivative, the variables that describe the physical modes must vary
	smoothly with the coupling.
	
	To use the geodesic focusing criterion, we require a propagation metric for
	the mode of interest. Such a metric can arise when the corresponding
	characteristic factor is quadratic in the wave covector. For modes of this
	type, the factorisation takes the form
	\begin{equation}
		\det\mathbb P\propto
		\prod_s\left[\mathcal G_{(s)}^{ab}\xi_a\xi_b\right]^{m_s},
		\qquad
		G^{(s)}_{ac}\mathcal G_{(s)}^{cb}=\delta_a{}^b.
		\label{eq:general-quadratic-factors}
	\end{equation}
	Here $s$ labels a mode and $m_s$ gives its multiplicity. Each $\mathcal
	G_{(s)}$ must be invertible and Lorentzian, and the proportionality factor
	must remain nonzero. Where cones coincide, following a mode also requires the
	mode and its metric representative to vary smoothly. Some scalar--tensor EFTs
	have characteristic factors of higher degree \cite{Reall2021,PapalloReall2015}. For a
	quadratic factor, $\mathcal G_{(s)}^{ab}$ determines the dispersion relation
	and its inverse $G^{(s)}_{ab}$ determines the path of a wave packet in
	geometric optics. On an anisotropic background the group velocity can point
	in a different direction from the wavevector
	\cite{SawickiTrenklerVikman2025}.
	
	The symbol gives us the variation of $\mathcal G_{(s)}^{ab}$. To calculate
	geodesics and curvature we need the corresponding variation of its inverse,
	$G^{(s)}_{ab}$. Writing
	$Q_{(s,i)}^{ab}=\partial_{u_i}\mathcal G_{(s)}^{ab}|_0$ and
	$H^{(s,i)}_{ab}=\partial_{u_i}G^{(s)}_{ab}|_0$, we differentiate the inverse
	relation to obtain
	\begin{equation}
		H^{(s,i)}_{ac}\overline{\mathcal G}_{(s)}^{cb}
		+\overline G^{(s)}_{ac}Q_{(s,i)}^{cb}=0,
		\qquad
		H^{(s,i)}_{ab}
		=-\overline G^{(s)}_{ac}Q_{(s,i)}^{cd}\overline G^{(s)}_{db}.
		\label{eq:general-inverse-response}
	\end{equation}
	
	The cone fixes the metric up to a conformal factor. We specify this factor
	before calculating curvature or assigning an affine parameter. To establish
	the sign of the kinetic energy we return to the action. For example, the
	action
	\begin{equation}
		S^{(2)}_\sigma=-\frac{\sigma}{2}
		\int\dd^4x\sqrt{-G}\,G^{ab}\partial_a\psi\partial_b\psi,
		\qquad \sigma=\pm1,
		\label{eq:general-kinetic-sign}
	\end{equation}
	gives the same equation of motion for either sign of $\sigma$. The sign does
	enter the momentum and Hamiltonian, which we evaluate in a local orthonormal
	frame of $G$
	\begin{equation}
		\begin{aligned}
			p_\psi&=\frac{\partial\mathcal L_\sigma}
			{\partial(\partial_{\hat0}\psi)}
			=\sigma\partial_{\hat0}\psi,\\
			\mathcal H_\sigma&=p_\psi\partial_{\hat0}\psi-\mathcal L_\sigma
			=\frac{\sigma}{2}\left[
			(\partial_{\hat0}\psi)^2+
			\sum_{j=1}^3(\partial_{\hat j}\psi)^2\right].
		\end{aligned}
		\label{eq:general-kinetic-energy}
	\end{equation}
	With a healthy matter sector, $\sigma=+1$ gives positive energy and
	$\sigma=-1$ gives negative energy. We also require a well-posed evolution, so
	that the initial conditions determine a solution that depends continuously on
	them. This requires strong hyperbolicity. In a first-order formulation the
	propagation speeds must be real and the principal symbol must admit a
	complete eigenbasis with uniform bounds on the change of basis and its
	inverse. Equivalently, a symmetriser with the corresponding bounds defines
	a positive quadratic form that controls the size of the perturbations
	during evolution \cite{ReallTanahashiWay2014,PapalloReall2017}.
	
	To evolve all the modes from the same surface, we require it to be
	spacelike for matter and for each mode. Its normal $n_a$ then satisfies
	\begin{equation}
		g^{ab}n_an_b<0,\qquad
		\mathcal G_{(s)}^{ab}n_an_b<0
		\quad\text{for all }s,
		\label{eq:common-cauchy-normal}
	\end{equation}
	where $g^{ab}$ is the inverse matter metric
	\cite{SawickiTrenklerVikman2025}. Suppose that $n_a=\nabla_a t$ satisfies
	Eq.~\eqref{eq:common-cauchy-normal} throughout the region for a smooth,
	single-valued $t$. With compatible time orientations we can take $t$ to
	increase along every future-directed causal curve. A signal that changes
	modes still moves towards larger $t$, so its path cannot close. To use the level surfaces of $t$ as
	global Cauchy surfaces, we must also show that each inextendible causal
	curve in the domain meets each surface exactly once. This depends on the
	global geometry and its boundaries.
	
	For each quadratic factor, the Hamiltonian $\mathcal H_s=\tfrac12\mathcal
	G_{(s)}^{ab}\xi_a\xi_b$ determines the path of a wave packet. Its zero set
	consists of characteristic wave covectors. Hamilton's equations give the
	position and wave covector along the path as
	\begin{equation}
		\dot x^a=\frac{\partial\mathcal H_s}{\partial\xi_a}
		=\mathcal G_{(s)}^{ab}\xi_b,
		\qquad
		\dot\xi_a=-\frac{\partial\mathcal H_s}{\partial x^a}
		=-\frac12\partial_a\mathcal G_{(s)}^{bc}\xi_b\xi_c.
		\label{eq:general-hamilton-rays}
	\end{equation}
	Here the dot denotes a derivative with respect to the Hamilton parameter
	$\lambda$. To express the equations in terms of the spacetime trajectory, we
	substitute $\xi_a=G^{(s)}_{ab}\dot x^b$ into the Legendre transform and obtain
	\begin{equation}
		L_s=\xi_a\dot x^a-\mathcal H_s
		=\frac12G^{(s)}_{ab}\dot x^a\dot x^b.
		\label{eq:general-ray-lagrangian}
	\end{equation}
	Varying this Lagrangian with respect to the trajectory gives
	\begin{equation}
		\frac{\dd}{\dd\lambda}(G^{(s)}_{ab}\dot x^b)
		-\frac12\partial_aG^{(s)}_{bc}\dot x^b\dot x^c
		=G^{(s)}_{ad}
		\left(\ddot x^d+\Gamma[G^{(s)}]^d{}_{bc}\dot x^b\dot x^c\right)=0,
		\qquad G^{(s)}_{ab}\dot x^a\dot x^b=0.
		\label{eq:general-null-geodesics}
	\end{equation}
	
	On $\mathcal H_s=0$, the wave packet thus follows a null geodesic of
	$G^{(s)}_{ab}$ with affine parameter $\lambda$. We can therefore apply the
	 index theorem to this trajectory.
	
	\subsection{Response of the focusing functional}
	\label{sec:wilson}
	
	To find how an interaction changes focusing, we follow a null geodesic
	of $G_{ab}(\bm\epsilon)$ as the couplings vary about $\bm\epsilon=0$.
	We require the trajectory to vary smoothly at fixed physical boundary
	and endpoint conditions. We fix the conformal
	representative and normalise the affine parameter, for example by
	specifying the energy of the signal at emission. The derivative
	$H_{i\,ab}=\partial_{\epsilon_i}G_{ab}|_0$ then includes both the change in
	the background and the direct effect of the interaction on the cone.
	
	The affine interval $L_\lambda=\lambda_R-\lambda_E$ can change between
	emission and reception. We compare the same trial profile $f(x)\in
	H_0^1([0,1])$ at the same fractional position
	$x=(\lambda-\lambda_E)/L_\lambda$ along each path.
	Section~\ref{sec:conjugate-criteria} gives the endpoint and regularity
	conditions on $f$. In terms of the tangent
	$k^a=L_\lambda^{-1}\partial_x\gamma^a$ and the curvature contraction
	$C(x;\bm\epsilon)=R_{ab}[G](\gamma(x;\bm\epsilon))k^ak^b$, the focusing
	functional becomes
	\begin{equation}
		\mathcal F[\bm\epsilon;f]
		=\int_0^1\left[L_\lambda f^2 C
		-\frac{D-2}{L_\lambda}(\partial_xf)^2\right]\dd x,
		\label{eq:F-fixed-interval}
	\end{equation}
	where bars denote values at $\bm\epsilon=0$. Let
	$L_i=\partial_{\epsilon_i}L_\lambda|_0$ denote the change in affine interval
	and $C_i=\partial_{\epsilon_i}C|_{0,x}$ the change in curvature contraction
	at a given $x$. Differentiating at fixed $f$ gives
	\begin{align}
		\mathcal F&=\overline{\mathcal F}
		+\sum_i\epsilon_i\mathcal K_i+r_F,
		\qquad \mathcal K_i=\left.\partial_{\epsilon_i}\mathcal F\right|_0,
		\label{eq:kernel-def}\\
		\mathcal K_i&=\int_0^1\left[
		\overline L_\lambda f^2C_i+L_i f^2\overline C
		+\frac{(D-2)L_i}{\overline L_\lambda^2}(\partial_xf)^2
		\right]\dd x.
		\label{eq:complete-focusing-kernel}
	\end{align}
	The first term in $\mathcal K_i$ describes how the curvature contraction
	changes along the geodesic. The other two arise because the affine interval
	changes. To assess the sign of the functional for a finite coupling, we also
	need a bound on the remainder $r_F$. It includes nonlinear corrections, terms
	beyond the order of the EFT calculation and errors in the background solution
	and trajectory.
	
	To calculate $C_i$, we first vary the Ricci tensor at a fixed point and then
	account for the displacement of the geodesic. Writing
	$\delta_i=\partial_{\epsilon_i}|_0$, we find
	\begin{equation}
		\begin{aligned}
			\delta_i\Gamma^a{}_{bc}
			&=\frac12\overline G^{ad}
			\left(\overline\nabla_bH_{i\,cd}
			+\overline\nabla_cH_{i\,bd}
			-\overline\nabla_dH_{i\,bc}\right),\\
			\delta_iR_{ab}
			&=\overline\nabla_c\delta_i\Gamma^c{}_{ab}
			-\overline\nabla_b\delta_i\Gamma^c{}_{ac}.
		\end{aligned}
		\label{eq:connection-ricci-response}
	\end{equation}
	The reference metric $\overline G$ defines the covariant derivatives, and the
	connection variation $\delta_i\Gamma$ transforms as a tensor. Let
	$\eta_i^a=\partial_{\epsilon_i}\gamma^a|_{0,x}$ denote the displacement at
	fixed $x$, and let $q_i^a$ denote the covariant variation of the tangent.
	Varying the tangent, the geodesic equation and the null condition gives
	\begin{equation}
		\begin{aligned}
			q_i^a&=\frac{\overline D\eta_i^a}{\dd\bar\lambda}
			-\frac{L_i}{\overline L_\lambda}\bar k^a,\\
			\frac{\overline D^2\eta_i^a}{\dd\bar\lambda^2}
			+\overline R^a{}_{bcd}\bar k^b\eta_i^c\bar k^d
			&=-\delta_i\Gamma^a{}_{bc}\bar k^b\bar k^c,\\
			H_{i\,ab}\bar k^a\bar k^b
			+2\overline G_{ab}\bar k^a q_i^b&=0.
		\end{aligned}
		\label{eq:ray-response}
	\end{equation}
	The term proportional to $L_i$ in the first line accounts for the affine
	normalisation of the tangent. The second line determines the displacement of
	the path, and the last line requires its tangent to remain null to first
	order. At reception the path meets the worldline $z_R(\tau;\bm\epsilon)$.
	With $u_R^a=\partial_\tau z_R^a|_0$ its velocity and
	$\zeta_{R,i}^a=\partial_{\epsilon_i}z_R^a|_{0,\tau}$ its displacement at
	fixed clock reading, the endpoint satisfies
	$\eta_i^a|_R=\zeta_{R,i}^a+u_R^a\partial_{\epsilon_i}\tau_R$. The affine
	normalisation fixes the remaining scale. The chain rule along this path gives
	\begin{equation}
		C_i=\left(\delta_iR_{ab}
		+\eta_i^c\overline\nabla_c\overline R_{ab}\right)
		\bar k^a\bar k^b
		+2\overline R_{ab}\bar k^a q_i^b.
		\label{eq:sampled-ricci-response}
	\end{equation}
	The term proportional to $\eta_i^c$ accounts for the displacement of the
	point at which we evaluate the curvature. The last term accounts for the
	change in tangent. Substitution into Eq.~\eqref{eq:complete-focusing-kernel}
	combines these effects with the change in affine interval. When we vary the
	arrival time below, stationarity of the geodesic action cancels the interior
	variation of the path. The focusing functional generally depends on that
	variation.
	
	An orientation-preserving affine reparametrisation leaves the sign of the
	test unchanged. The transformation
	$\widetilde\lambda=a(\bm\epsilon)\lambda+b(\bm\epsilon)$ gives
	$\widetilde{\mathcal F}=\mathcal F/a$. Differentiating at $a(0)=1$ yields
	$\widetilde{\mathcal K}_i=\mathcal
	K_i-(\partial_{\epsilon_i}a)_0\overline{\mathcal F}$, which shows why the
	response requires an affine normalisation. Once we fix the normalisation,
	weight and conformal representative, a change of coefficient basis preserves
	$\sum_i\epsilon_i\mathcal K_i$.
	
	\subsection{Conditional constraints on the EFT coefficients}
	\label{sec:avg-gw-wilson}
	
	Suppose the signal must arrive first along a particular geodesic.
	We can then exclude any coefficients for which another path allows an
	earlier arrival. Along this geodesic the linear approximation is
	$\mathcal F_{\rm lin}=\overline{\mathcal F}+\sum_i u_i\mathcal K_i$,
	with error $|r_F|\leq\Delta_F$. Multiplying the trial profile $f$ by $c$
	multiplies the functional by $c^2$, so we require
	$\Delta_F[cf]=c^2\Delta_F[f]$. The exact functional is positive if its
	linear approximation exceeds this error bound. By the focusing criterion
	in Section~\ref{sec:conjugate-criteria}, a conjugate point therefore lies
	before reception whenever
	\begin{equation}
		\mathcal F_{\rm lin}>\Delta_F
		\quad\Longleftrightarrow\quad
		\sum_i\frac{c_i}{\Lambda_i^{p_i}}\mathcal K_i
		>\Delta_F-\overline{\mathcal F}.
		\label{eq:focusing-halfspace}
	\end{equation}
	A signal can then reach the receiver earlier by another path. To establish
	the same conclusion for every geodesic in a set $\mathcal C_s$ for mode $s$,
	the condition becomes
	\begin{equation}
		\text{for every }\gamma\in\mathcal C_s,
		\quad\text{there exists }f\in H_0^1:
		\quad\mathcal F_{\rm lin}^{(s)}[\gamma,f]>\Delta_F[\gamma,f].
		\label{eq:quantifiers}
	\end{equation}
	
	We apply this test to each mode in turn. Within a given mode, the profile
	can differ from one geodesic to the next. Conversely, if the signal arrives
	first along a geodesic, every profile allowed by
	Section~\ref{sec:conjugate-criteria} must satisfy
	\begin{equation}
		\mathcal F_{\rm lin}\leq\Delta_F
		\qquad\text{for every allowed }f.
		\label{eq:achronal-halfspace-family}
	\end{equation}
	Even when $\mathcal F_{\rm
		lin}\leq-\Delta_F$ for every profile, the trace can hide focusing in
	one transverse direction. Establishing earliest reception therefore
	requires examining the individual directions and comparing paths to the
	receiver. The same necessary condition
	holds on each smooth segment of a horizon generator for as long as the
	segment remains achronal.
	Suppose that $\overline R_{kk}=0$ along the reference geodesic. Each nonzero
	profile that vanishes at both endpoints gives $\overline{\mathcal
		F}=-(D-2)\int(f')^2\dd\lambda<0$. To show that the path contains a conjugate
	point, the trace test therefore requires a curvature contribution large
	enough to overcome this derivative term. If
	$R_{kk}\geq\kappa_1-\delta\kappa>0$ along the perturbed geodesic, where
	$\delta\kappa$ bounds the curvature terms beyond the order of the
	calculation, the sine profile suffices when
	\begin{equation}
		(\kappa_1-\delta\kappa)L_\lambda^2>(D-2)\pi^2.
		\label{eq:accumulation-certificate}
	\end{equation}
	This estimate requires control of the background and the curvature over the
	full geodesic, since local errors can accumulate along the path.
	
	To combine several requirements, let $m_A\geq0$ express the condition for
	test $A$. For example, $m_A$ can measure how far a focusing functional or a
	clock reading lies from its allowed threshold. Expanding about the reference
	solution gives
	\begin{equation}
		m_A(\bm u)=m_{A,\rm lin}(\bm u)+r_A,
		\qquad
		m_{A,\rm lin}=m_A^{(0)}+\sum_iN_{Ai}u_i,
		\qquad |r_A|\leq\Delta_A.
		\label{eq:generic-causal-margin}
	\end{equation}
	Here $N_{Ai}$ gives the change in $m_A$ per unit change in $u_i$. The
	requirement holds for every remainder within the error bound if the
	coefficients lie in
	\begin{equation}
		\mathcal S_A^{\rm sufficient}
		=\left\{\bm u:m_A^{(0)}+\sum_iN_{Ai}u_i\geq\Delta_A\right\}.
		\label{eq:generic-eft-halfspace}
	\end{equation}
	If $m_{A,\rm lin}<-\Delta_A$, the requirement fails for every remainder
	within the bound. Inside the intervening band the linear calculation cannot
	decide the sign. For a fixed reference solution and coefficient-independent
	error bounds, each nontrivial inequality selects a half-space in coefficient
	space. If all the requirements must hold, we take the intersection of their
	allowed regions. If any one of several trial profiles suffices, we take their
	union, as in Eq.~\eqref{eq:quantifiers}. These regions depend on the
	background, the signal paths the experiment permits, its boundary conditions
	and the error bounds.
	When we combine a timing measurement with the focusing test, both must
	refer to the same solutions as the couplings vary. The timing tolerance
	specifies the shift the experiment can resolve, and the curvature integral
	can establish a conjugate point. A bound on the coefficients then requires
	the derivatives $N_{Ai}$ and an error estimate for each test in that
	experiment.
	
	\subsection{Comparison with a receiver clock}
	\label{sec:general-clock-response}
	The receiver's clock reads $\tau_R$ when the signal arrives. Suppose that
	in the reference metric $\bar g_{ab}$ the signal arrives first along an
	isolated null geodesic $\gamma$. We assume that the reception event is
	not conjugate to emission along $\gamma$. As the coupling varies, the
	geodesic must vary smoothly and continue to give the first arrival. We
	write its tangent as $k^a=dx^a/d\lambda$, with $\lambda$ affine. The receiver has velocity $u_R^a=dz_R^a/d\tau_R$, with
	$\bar g_{ab}u_R^au_R^b=-1$. Dots between vectors denote contraction with
	$\bar g$. Subscripts E and R outside parentheses indicate evaluation at
	emission and reception, respectively. For example
	\begin{equation}
		(k\cdot u_R)_R
		\equiv \left.\bar g_{ab}k^a u_R^b\right|_{x_R}.
	\end{equation}
	For future-directed $k$ and $u_R$, we have $(k\cdot u_R)_R<0$. We use
	the same interval of affine parameter for all the trajectories. Since
	the action vanishes along each null geodesic, its variation with the
	coupling also vanishes. Expanding about $G_{ab}|_0=\bar g_{ab}$ and
	integrating by parts gives
	\begin{equation}
		\begin{split}
			I&=\frac12\int_{\lambda_E}^{\lambda_R}
			G_{ab}\dot x^a\dot x^b\,\dd\lambda=0,\\
			0=\delta I
			&=\frac12\int_\gamma H_{ab}k^ak^b\,\dd\lambda
			+[k_a\delta x^a]_E^R
			-\int_\gamma(\bar\nabla_k k)_a\delta x^a\,\dd\lambda.
		\end{split}
		\label{eq:null-action-first-variation}
	\end{equation}
	Here $\delta=\partial_{u_i}|_0$ varies one coupling, $H_{ab}=\delta G_{ab}$,
	and overdots denote affine derivatives. The geodesic equation cancels the
	interior variation of the path, leaving the metric variation and the shifts
	of the endpoints.
	
	The reception event moves if the receiver's worldline changes or if the
	signal reaches it at a different proper time. Let
	$\zeta_R^a=(\partial_{u_i}z_R^a)_{0,\tau}$ denote the displacement of the
	receiver at fixed clock reading and $\zeta_E^a=\partial_{u_i}p^a|_0$ the
	shift of the emission event. The resulting endpoint variations are $\delta
	x_R^a=u_R^a\delta\tau_R+\zeta_R^a$ and $\delta x_E^a=\zeta_E^a$. Substituting
	into Eq.~\eqref{eq:null-action-first-variation} and solving for the change in
	arrival time of mode $s$ gives
	\begin{equation}
		\boxed{
			\delta\tau_R^{(s)}=
			\frac{1}{(k\cdot u_R)_R}\left[-\displaystyle\frac12\int_\gamma
			H^{(s)}_{ab}k^ak^b\,\dd\lambda
			-(k\cdot\zeta_R)_R+(k\cdot\zeta_E)_E\right].}
		\label{eq:arrival}
	\end{equation}
	The displacement at fixed matter proper time already accounts for the change
	in the receiver's clock rate. Suppose two modes have $\overline
	G^{(s)}=\overline G^{(r)}=\bar g$ and share the same earliest geodesic at
	zero coupling. If we compare the signals from the same emission event at the
	same receiver, the common emission shift and receiver displacement
	cancel from the difference between the clock readings. The first-order
	result depends on how the two propagation metrics change along the
	common path as
	\begin{equation}
		\left.\partial_{u_i}(\tau_s-\tau_r)\right|_0
		=\frac{\displaystyle\frac12\int_\gamma
			\bigl(H^{(s,i)}_{ab}-H^{(r,i)}_{ab}\bigr)k^ak^b\,\dd\lambda}
		{[-k\cdot u_R]_R}.
		\label{eq:general-common-clock-response}
	\end{equation}
	The factor $-(k\cdot u_R)_R$ is the positive energy of the signal at
	reception. Dividing by it expresses the result in the receiver's proper time.
	The sign depends on the difference between the two metric variations along
	the common path. Any change in the background that enters both propagation
	metrics equally cancels from this difference.
	
	If the reference metrics or paths differ, we vary the action for each
	mode using its own metric. We include the endpoint shifts for each mode
	when comparing the two readings on the receiver's matter clock. If several
	paths give the same first arrival at zero coupling, the first path for
	increasing coupling can differ from the first path for decreasing
	coupling. We compare the arrival times on each side of zero in
	Section~\ref{sec:response}. For finite pulses we also need the bounds on
	propagation and apparatus errors in Section~\ref{sec:resolution}.

	\section{Applications}
	\label{sec:applications}
	In the Van Stockum cylinder, the rotating dust contributes to focusing
	along every null geodesic through the matter. Whether a causal path can
	close also depends on where it can travel. Time can increase along every
	future causal curve inside the dust even when the exterior contains closed
	timelike curves. In
	quadratic $k$-essence, the scalar can also change the geometry through
	which signals travel. Light follows the matter metric, which determines
	the receiver's proper time, while scalar perturbations can follow a
	different cone. We construct the solutions here and compare arrival times
	in Section~\ref{sec:timedelay-synthesis}.
	
	\subsection{The Van Stockum cylinder}
	\label{sec:vanstockum}
	When the Van Stockum cylinder rotates sufficiently rapidly, its vacuum
	exterior contains CTCs\footnote{We note that a rotating ball of dust in three-dimensional AdS space also develops CTCs once its radius exceeds a critical value \cite{RaeymaekersEtAl2010}.} \cite{Tipler1974}. Inside the cylinder, the rotating
	dust sources the stationary metric \cite{vanStockum1937,CostaEtAl2021}
	\begin{equation}
		ds^2=-\dd t^2+2ar^2\dd t\,\dd\phi
		+r^2(1-a^2r^2)\dd\phi^2
		+e^{-a^2r^2}(\dd r^2+\dd z^2),\qquad 0\leq r\leq R,
		\label{eq:vsmetric}
	\end{equation}
	where \(a\geq0\) sets the rotation, \(R\) is the radius of the dust
	boundary, \(t,z\in\mathbb R\) and \(\phi\sim\phi+2\pi\). Observers at rest in these coordinates
	move with the dust. The metric gives their four-velocity \(u^a\) and the
	squared norm \(g^{tt}\) of the time gradient, while Einstein's equation
	fixes the dust density \(\rho\). We obtain
	\begin{align}
		u^a=(\partial_t)^a,\qquad
		\rho=\frac{a^2}{2\pi G}e^{a^2r^2},\qquad
		g^{tt}=a^2r^2-1.
		\label{eq:vs-components}
	\end{align}
	Cartesian coordinates show that the axis is regular. For \(aR<1\), the
	gradient of \(t\) is timelike throughout the dust. With the future
	orientation along the dust velocity, \(t\) increases along every future
	causal curve, so none can close inside the cylinder. For \(0<aR\leq1/2\),
	the gradient remains timelike throughout the matched exterior.
	Appendix~\ref{app:vs} gives the critical limit. At a zero of \(F=-g_{tt}\),
	the stationary vector becomes null while the gradient of \(t\) remains
	timelike.
	
	For \(1/2<aR<1\), \(t\) still defines a time function inside the dust. In
	the exterior, \(g_{\phi\phi}\) becomes negative, so the periodic coordinate
	\(\phi\) describes closed timelike circles. Starting at the dust boundary
	and moving outwards, we reach the first zero of \(g_{\phi\phi}\) at
	\begin{equation}
		\frac{r_{\rm CTC}}R
		=\exp\!\left(\frac{\pi-3\beta}{q}\right),
		\qquad q=\sqrt{4a^2R^2-1},\quad \beta=\arctan q.
		\label{eq:first-zero}
	\end{equation}
	At \(r=r_{\rm CTC}\), the azimuthal circles are null and the cylinder of
	constant radius is timelike. Just beyond this radius the circles become
	timelike. In the infinite extension a CTC passes through any two events
	\cite{Tipler1974}. A signal that can enter this exterior can therefore
	reach the receiver before any proposed arrival time
	(Section~\ref{sec:raychaudhuri}). If the signal stays inside the dust,
	there can be a first return. A cylinder of finite length would require
	a different exterior and boundary conditions at its ends.
	
	To determine which curvature enters the focusing test inside the dust, we
	evaluate the Ricci tensor from Einstein's equation and contract it with the
	null tangent \(k^a\). A comoving observer measures the signal energy
	\(E=-u\cdot k\), giving
	\begin{align}
		R_{ab}=8\pi G\rho\left(u_au_b+\tfrac12g_{ab}\right),
		\label{eq:vs-Rab}\\
		R_{kk}=4a^2e^{a^2r^2}E^2>0,\qquad E=-u\cdot k>0.
		\label{eq:Rkk-vs}
	\end{align}
	For \(a>0\), \(R_{kk}\) is positive along every null geodesic in the dust,
	including both legs of the radar experiment. The dust has zero expansion,
	shear and acceleration. Its vorticity satisfies
	\(\Omega_{ab}\Omega^{ab}=R_{uu}=2a^2e^{a^2r^2}\) and balances the Ricci term
	in the stationary Raychaudhuri equation.
	
	Along the axis \(r=0\), we can locate the first conjugate point explicitly.
	Let \(k=E(\partial_t+\partial_z)\) and set \(\lambda=0\) at emission.
	Rotation about the axis makes the two transverse directions equivalent, so
	the trace \(R_{kk}=4a^2E^2\) fixes both eigenvalues of the tidal matrix. The
	Jacobi equation then gives
	\begin{equation}
		\mathcal R_{AB}=2a^2E^2\delta_{AB},\qquad
		J^A(\lambda)=\frac{\sin(\sqrt2\,aE\lambda)}{\sqrt2\,aE}\,v^A,
		\qquad J^A(0)=0,\quad (J^A)'(0)=v^A.
		\label{eq:vs-axial-jacobi}
	\end{equation}
	Here \(J^A\) describes the separation of null geodesics that leave the same
	event with an initial difference \(v^A\) in direction. In the flat limit,
	\(J^A=\lambda v^A\) grows linearly. For \(a>0\), the geodesics refocus to
	first order when the sine first vanishes after emission. The first conjugate
	point thus occurs at the threshold
	\begin{equation}
		aE L_\lambda=\frac\pi{\sqrt2};
		\qquad aE L_\lambda>\frac\pi{\sqrt2}
		\quad\hbox{places it strictly before reception}.
		\label{eq:vs-axial-threshold}
	\end{equation}
	For comparison, the Ricci-trace test with a sine weight gives
	\begin{equation}
		\mathcal F^{(n)}_{\rm axis}
		=2a^2E^2L_\lambda-\frac{\pi^2}{L_\lambda}.
		\label{eq:vs-common-focus}
	\end{equation}
	On the axis, the trace test and the Jacobi field give the same threshold.
	Along any null geodesic in the dust that stays at \(r\geq r_{\min}\),
	Eq.~\eqref{eq:Rkk-vs} bounds the curvature from below. The resulting
	sufficient condition for a conjugate point before reception is
	\begin{equation}
		aE L_\lambda e^{a^2r_{\min}^2/2}>\frac\pi{\sqrt2}
		\label{eq:vs-focus}
	\end{equation}
	The equality in Eq.~\eqref{eq:vs-axial-threshold} locates the first
	conjugate point on the axis. The radar signal follows a different null geodesic, so a focusing test applied to that signal should be
	evaluated separately on its outgoing and returning legs. We instead use the axial geodesic to illustrate the focusing criterion.

	\subsection{Quadratic \texorpdfstring{$k$-essence}{k-essence}}
	\label{sec:kess-application}
	\label{sec:principal-symbol}
	In quadratic $k$-essence, the metric $g_{ab}$ governs light propagation and
	the receiver's clock. To find the metric that governs scalar perturbations,
	we expand the four-dimensional action
	\begin{equation}
		S=\int\dd^4x\sqrt{-g}\left[
		\frac{\mpl^2}{2}(R-2\Lambda_0)+P(X_c)\right]+S_{\rm m}[g,\psi],
		\label{eq:canonical-action}
	\end{equation}
	where $S_{\rm m}[g,\psi]$ describes the matter and $\Lambda_0$ is the bare
	cosmological constant. We set $\Lambda_0=0$ in the planar solution below.
	To compare with the variables used to study CTCs, we start from
	$P=\alpha X+\beta X^2$, where $X=-\tfrac12(\nabla\phi)^2$ and
	$\beta=b/\Lambda^4$ \cite{LeeNilssonThakur2026}. Expanding about a
	constant scalar gives
	$\alpha[(\partial_t\delta\phi)^2-|\boldsymbol\nabla\delta\phi|^2]/2$ for the
	quadratic Lagrangian. We require positive kinetic energy in this vacuum,
	so $\alpha>0$ throughout. Canonical normalisation then gives
	\begin{equation}
		P=X_c+\frac{c_4}{\Lambda^4}X_c^2,
		\qquad \phi_c=\sqrt\alpha\,\phi,
		\quad X_c=-\frac12(\nabla\phi_c)^2,
		\quad c_4=\frac b{\alpha^2},\qquad\alpha>0.
		\label{eq:canonical-quartic}
	\end{equation}
	We keep this normalisation and $\Lambda$ fixed and write
	$\phi_c=\bar\phi_c+\pi$, with $w_a=\nabla_a\bar\phi_c$. At fixed metric the
	first variation gives $\delta X_c=-w^a\nabla_a\pi$. The terms quadratic in
	derivatives of $\pi$ determine the characteristic cone. They contribute
	\begin{equation}
		\begin{split}
			S^{(2)}_{\pi,\rm pr}
			&=-\frac12\int\dd^4x\sqrt{-g}\,
			\mathcal A^{ab}\partial_a\pi\partial_b\pi
		\end{split}
		\label{eq:scalar-principal-derivation}
	\end{equation}
	where the principal tensor is $\mathcal
	A^{ab}=P_{X_c}g^{ab}-P_{X_cX_c}w^aw^b$. Linearising the current
	$J^a=P_{X_c}\nabla^a\phi_c$ in $\nabla_aJ^a=0$ gives the same tensor. In
	this model the terms that mix scalar and metric perturbations contain fewer
	derivatives, so $\mathcal A^{ab}$ determines the scalar cone. For curvature
	couplings we must also examine the coupled equations, as in
	Section~\ref{sec:general-eft}.
	
	To determine the signs of the kinetic and gradient energies, we use a local
	orthonormal frame aligned with the scalar gradient. For a timelike gradient,
	$w^{\hat a}=(\sqrt{2X_c},0,0,0)$ up to orientation, and we obtain
	\begin{equation}
		\mathcal A^{\hat a\hat b}
		=\operatorname{diag}\bigl[-(P_{X_c}+2X_cP_{X_cX_c}),
		P_{X_c},P_{X_c},P_{X_c}\bigr].
	\end{equation}
	For a spacelike gradient along the first spatial axis, we use
	$w^{\hat a}=(0,\sqrt{-2X_c},0,0)$ and find
	\begin{equation}
		\mathcal A^{\hat a\hat b}
		=\operatorname{diag}\bigl[-P_{X_c},
		P_{X_c}+2X_cP_{X_cX_c},P_{X_c},P_{X_c}\bigr].
	\end{equation}
	In both frames, positive kinetic and gradient energies require $P_{X_c}>0$
	and $P_{X_c}+2X_cP_{X_cX_c}>0$. The principal tensor is then invertible and
	has Lorentzian signature. Since $P_X=\alpha P_{X_c}$ and
	$P_X+2XP_{XX}=\alpha(P_{X_c}+2X_cP_{X_cX_c})$, these inequalities become
	\begin{equation}
		\alpha+2\beta X>0,\qquad \alpha+6\beta X>0,
		\qquad\hbox{or, for $\alpha>0$,}\qquad
		\beta X>-\frac{\alpha}{6}.
	\end{equation}
	At fixed $X$, either sign of $\beta$ satisfies these inequalities
	sufficiently close to the canonical theory. For a spacelike gradient they
	reduce to $\beta(\nabla\phi)^2<\alpha/3$. We call scalar perturbations healthy when both energies are positive.
	We check the EFT expansion and the existence of a time function
	separately.
	
	On this branch we can invert $\mathcal A^{ab}/P_{X_c}$ to obtain a metric
	for scalar propagation,
	\begin{equation}
		G^{\rm ac}_{ab}
		=g_{ab}+\frac{P_{X_cX_c}}{P_{X_c}+2X_cP_{X_cX_c}}w_aw_b
		=g_{ab}+\frac{2c_4/\Lambda^4}{1+6c_4X_c/\Lambda^4}w_aw_b.
		\label{eq:scalar-characteristic-representative}
	\end{equation}
	Scalar perturbations follow the null geodesics of this acoustic metric in
	geometric optics \cite{BabichevEtAl2008,SawickiTrenklerVikman2025}.
	The two energy inequalities ensure that $P_{X_c}$ and
	$P_{X_c}+2X_cP_{X_cX_c}$ are nonzero, as the inverse requires. Another
	convention fixes the normalisation of the acoustic metric by writing the
	quadratic action in the form of a scalar action for
	$\widetilde G^{\rm ac}_{ab}$ \cite{SawickiTrenklerVikman2025}. The two
	metrics obey
	\begin{equation}
		\widetilde G^{\rm ac}_{ab}
		=\sqrt{P_{X_c}(P_{X_c}+2X_cP_{X_cX_c})}
		\,G^{\rm ac}_{ab}.
	\end{equation}
	The positive conformal factor preserves the null trajectories, so matter
	clocks record the same arrival times for either convention. The Ricci tensor
	and the affine parameter along each null geodesic depend on the conformal
	factor. We use Eq.~\eqref{eq:scalar-characteristic-representative} in all
	focusing calculations.
	
	To find how the quartic interaction changes the acoustic Ricci tensor, we
	first vary the acoustic metric about $c_4=0$. We write
	$g_{ab}=\bar g_{ab}+c_4h_{ab}+O(c_4^2)$ and evaluate $w_a$ on the
	reference solution. Differentiating
	Eq.~\eqref{eq:scalar-characteristic-representative} gives
	\begin{equation}
		H^{\rm ac}_{ab}
		\equiv\left.\partial_{c_4}G^{\rm ac}_{ab}\right|_0
		=h_{ab}+\frac{2}{\Lambda^4}w_aw_b,
		\qquad H^g_{ab}=h_{ab}.
		\label{eq:quartic-cone-response}
	\end{equation}
	The coefficient of $w_aw_b$ in the acoustic metric vanishes at $c_4=0$,
	so varying the gradient in this term makes no first-order contribution.
	To isolate the direct effect of the interaction, we insert
	$2w_aw_b/\Lambda^4$ into Eq.~\eqref{eq:connection-ricci-response}.
	Since $S_{ab}=\bar\nabla_a w_b$ is the Hessian of $\bar\phi_c$ and
	hence symmetric, the direct variations of the acoustic connection
	and Ricci tensor reduce to
	\begin{equation}
		\begin{aligned}
			\left.\partial_{c_4}\Gamma^a{}_{bc}\right|_{0,\rm dir}
			&=\frac{2}{\Lambda^4}w^aS_{bc},\\
			\left.\partial_{c_4}R_{ab}\right|_{0,\rm dir}
			&=\frac{2}{\Lambda^4}\left[
			\overline\nabla_c(w^cS_{ab})
			-\overline\nabla_b(w^cS_{ac})\right].
		\end{aligned}
		\label{eq:quartic-direct-curvature}
	\end{equation}
	The full acoustic Ricci response also includes the variation due to $h_{ab}$.
	For light, Einstein's equation relates the null Ricci contraction to the
	total stress tensor. For either signal, evaluating the contraction along
	the perturbed ray also requires the changes in its position and tangent
	in Eq.~\eqref{eq:sampled-ricci-response}.
	
	For the spacelike gradient in Section~\ref{sec:kessence}, we align one
	spatial axis of a stationary receiver with $\nabla\phi_c$. Writing
	$x=c_4(\nabla\phi_c)^2/\Lambda^4=bY/\alpha$ and
	$Y=(\nabla\phi)^2/\Lambda^4$, the conditions for positive energies reduce to
	\begin{equation}
		P_{X_c}=1-x>0,\qquad
		P_{X_c}+2X_cP_{X_cX_c}=1-3x>0
		\quad\Longleftrightarrow\quad x<\frac13.
		\label{eq:kess-hyper}
	\end{equation}
	A plane wave with wavevector components parallel and perpendicular to the
	scalar gradient then has dispersion relation
	$\omega^2=k_\perp^2+(1-3x)k_\parallel^2/(1-x)$ in the principal
	approximation; For a similar discussion, see~\cite{Babichev2016}.
	
	\subsection{A plane-symmetric background}
	\label{sec:kessence}
	To compare scalar and light arrival times while accounting for the scalar's
	gravitational backreaction, we solve the coupled equations on the branch
	with positive kinetic and gradient energies. We set $\Lambda_0=0$ and
	consider a static configuration in which the fields depend only on $z$,
	\begin{equation}
		ds^2=\dd z^2+e^{2A(z)}(-\dd t^2+\dd x_1^2+\dd x_2^2),
		\qquad s(z)=\phi_c'(z),\qquad 0\leq z\leq L.
		\label{eq:kess-planar-ansatz}
	\end{equation}
	Since $g_{zz}=1$, $L$ measures the proper separation of emitter and
	receiver. A stationary clock measures $e^A\dd t$, and a prime denotes
	$\dd/\dd z$. We set \(A(0)=0\), so \(t\) measures the emitter's proper time.
	As we vary \(c_4\), we keep the scalar gradient \(s(0)=q>0\) at the emitter,
	the separation \(L\) and \(\alpha,\Lambda,\mpl\) fixed. On the solution with
	\(A'>0\), both \(A'(0)\) and the scalar flux depend on \(c_4\).
	
	For this ansatz, \(X_c=-s^2/2\),
	\(T_{zz}=s^2/2-3c_4s^4/(4\Lambda^4)\), and
	\(T_{\mu\nu}=Pg_{\mu\nu}\) for \(\mu,\nu=t,x_1,x_2\).
	Using \(G_{zz}=3A'^2\) and
	\(G_{\mu\nu}=(2A''+3A'^2)g_{\mu\nu}\) in the Einstein equations,
	together with scalar current conservation, gives
	\begin{equation}
		\begin{aligned}
			3\mpl^2A'^2&=\frac{s^2}{2}-\frac{3c_4s^4}{4\Lambda^4},\qquad
			&A''=-\frac{s^2}{2\mpl^2}(1-x),\\
			&\bigl[e^{3A}(1-x)s\bigr]'=0,\qquad
			&x(z)=\frac{c_4s(z)^2}{\Lambda^4}.
		\end{aligned}
		\label{eq:kess-planar-equations}
	\end{equation}
	The variable $x$ measures the quartic correction at each point. Evaluating
	the scalar flux at the emitter gives \(q(1-c_4q^2/\Lambda^4)\), and the
	first Einstein equation fixes
	\(A'(0)=q\sqrt{1-3c_4q^2/(2\Lambda^4)}/(\sqrt6\mpl)\).
	
	Let \(\delta=c_4q^2/\Lambda^4\), and take \(|\delta|\leq\eta<1/3\).
	Differentiating the conserved flux gives \(s'=-3A's(1-x)/(1-3x)<0\). It
	follows that \(0<s\leq q\) and \(|x|\leq\eta\). The equations remain smooth
	and \(A'\) stays bounded. As \(s\) tends to zero, the distance integral
	diverges, so the scalar gradient stays positive at every finite \(z\). This
	gives a regular solution for any finite \(L\). In
	Appendix~\ref{app:kess-planar} we derive the integral solution and expand it
	to first order in \(c_4\).
	
	The bound on \(|x|\) keeps \(1-x\) and \(1-3x\) positive throughout
	\(0\leq z\leq L\). We can now check whether \(t\) defines a time function
	for both modes. Substituting the planar solution in
	Eq.~\eqref{eq:scalar-characteristic-representative} gives
	\begin{equation}
		g^{tt}=(G_{\rm ac}^{-1})^{tt}=-e^{-2A}<0,
		\qquad
		g_{tt}=G^{\rm ac}_{tt}=-e^{2A}<0.
	\end{equation}
	The first equality makes each surface of constant \(t\) spacelike for both
	metrics, as in Eq.~\eqref{eq:common-cauchy-normal}. Even for \(c_4<0\),
	when the scalar cone extends outside the matter light cone, \(t\)
	increases along every future causal path of either mode. Its value at an
	event is unique, so such a path cannot close. The second equality makes
	the Killing vector \((\partial_t)^a\) timelike for both metrics. We can
	therefore use time translations to define the scalar perturbation energy
	\cite{SawickiTrenklerVikman2025}. Substituting the solution into the
	principal part of the scalar action in
	Eq.~\eqref{eq:scalar-principal-derivation} gives the momentum conjugate
	to \(\pi\),
	\begin{equation}
		p_\pi=e^A(1-x)\dot\pi,
	\end{equation}
	where a dot denotes a derivative with respect to $t$.
	The corresponding Hamiltonian reads
	\begin{equation}
		\begin{split}
			H^{(2)}_{\pi,\rm pr}
			=\frac12\int\dd z\,\dd^2x\,e^{3A}
			\bigg[
			(1-x)e^{-2A}
			\left(\dot\pi^2+
			\sum_{i=1}^2(\partial_{x_i}\pi)^2\right)
			+(1-3x)(\partial_z\pi)^2
			\bigg].
		\end{split}
		\label{eq:planar-scalar-hamiltonian}
	\end{equation}
	Both coefficients are positive, so the Hamiltonian for the principal
	part of the scalar action is nonnegative for either sign of \(c_4\).
	Time translation symmetry conserves this energy when the flux through
	the boundaries vanishes. A stability test for the coupled scalar and
	metric perturbations also requires the remaining terms in the quadratic
	action.
	
	At \(c_4=0\), we integrate the equations from the emitter to obtain
	\begin{equation}
		h=\frac{q}{\sqrt6\mpl},\qquad u(z)=1+3hz,\qquad
		A_0=\frac13\log u,\qquad s_0=\frac q{u}.
		\label{eq:kess-planar-seed}
	\end{equation}
	Here \(h=A_0'(0)\). Substitution gives \(A_0''=-s_0^2/(2\mpl^2)\) and
	\(e^{3A_0}s_0=q\). The scalar therefore sources curvature even in the
	reference solution with vanishing quartic coupling.
	
	\subsection{Geometries with vanishing scalar current}
	\label{sec:kess-metric-region}
	\label{sec:counterexample}
	\label{sec:kess-root-obstruction}
	\label{sec:kess-positive-alpha-ctc}
	\label{sec:kess-spherical-comparison}
	We next examine the causal structure of the metric when the scalar gradient
	is nonzero and the scalar current vanishes. On this branch the principal
	tensor becomes degenerate, so the examples concern light and matter clocks\footnote{These solutions are exact solutions at quartic order, and since the quartic interaction is comparable to the canonical term on this branch, their extension to a general EFT requires control over the higher powers of $X$.}.
	In the original variables, \(P=\alpha X+bX^2/\Lambda^4\) gives
	\(J^a=P_X\nabla^a\phi\). For \(b\ne0\) and \(\nabla_a\phi\ne0\), imposing
	\(J^a=0\) at every point requires \(P_X=0\), with
	\begin{equation}
		X_\star=-\frac{\alpha\Lambda^4}{2b},\qquad
		P_\star=-\frac{\alpha^2\Lambda^4}{4b},\qquad
		\Leff=\Lambda_0+\frac{\alpha^2\Lambda^4}{4b\mpl^2}.
		\label{eq:kess-root}
	\end{equation}
	The vanishing current satisfies the scalar equation, and the stress tensor
	\(T_{ab}=P_\star g_{ab}\) shifts the cosmological constant to \(\Leff\). If
	we fix the other metric parameters, clock measurements determine only this
	combination of \(b\) and \(\Lambda_0\). For scalar perturbations the same
	solution gives the principal tensor
	\begin{equation}
		\mathcal G_\star^{ab}
		=-\frac{2b}{\Lambda^4}\partial^a\phi\partial^b\phi.
		\label{eq:rankone}
	\end{equation}
	This tensor has rank one and admits no inverse acoustic metric. The ratio of
	the quartic and canonical terms is \(\lvert (bX_\star^2/\Lambda^4)/(\alpha
	X_\star)\rvert=1/2\). For a timelike gradient, the coefficient of the time
	kinetic term is \((P_X+2XP_{XX})_\star=-2\alpha<0\). A spacelike gradient
	gives no ordinary time kinetic term. We therefore use these solutions to
	test the metric alone. Including higher derivatives would require a separate
	stability analysis \cite{GhostCondensate2004}.

	The norm of the scalar gradient can restrict which causal curves the
	metric admits. To see how, consider a smooth, single-valued real field
	\(\phi\) on a connected domain. For
	\(\alpha>0\) and \(b<0\), Eq.~\eqref{eq:kess-root} requires
	\begin{equation}
		g^{ab}\partial_a\phi\partial_b\phi
		=\frac{\alpha\Lambda^4}{b}<0.
		\label{eq:kess-root-temporal}
	\end{equation}
	The field \(\phi\) therefore defines a time function up to an overall sign
	\cite{HawkingEllis1973,Minguzzi2019}. Along a future causal curve its
	derivative has a fixed, nonzero sign. A return to the starting event
	would instead give \(\oint\dd\phi=0\) because the field is single-valued.
	This excludes closed causal curves for any rotation and any value of
	\(\Lambda_0\), including on this branch with a kinetic instability.
	The argument applies as far as we can extend the scalar with a timelike
	gradient. Circle-valued fields and fields with monodromy require a
	separate global analysis. For \(b>0\), the gradient is spacelike, so the scalar no longer
	supplies a time function.

	For \(b>0\), we seek both a CTC and a scalar with the required spacelike
	gradient throughout the same domain. We start from the Kerr--Einstein
	solution \(R_{ab}=\Leff g_{ab}\) \cite{GibbonsEtAl2005}. Its metric takes
	the form
	\begin{equation}
			ds^2=-\frac{\Delta_r}{\rho^2}
			\left(\dd t-\frac{a\sin^2\theta}{\Xi}\dd\varphi\right)^2
			+\frac{\rho^2}{\Delta_r}\dd r^2+\frac{\rho^2}{\Delta_\theta}\dd\theta^2
			+\frac{\Delta_\theta\sin^2\theta}{\rho^2}
			\left(a\dd t-\frac{r^2+a^2}{\Xi}\dd\varphi\right)^2,
		\label{eq:kess-rotating-root-metric}
	\end{equation}
	where $m=GM>0$, $a\ne0$, $t\in\mathbb R$, $\varphi\sim\varphi+2\pi$, and
	\begin{equation}
		\begin{gathered}
			\rho^2=r^2+a^2\cos^2\theta,\qquad
			\Delta_r=(r^2+a^2)\left(1-\frac{\Leff r^2}{3}\right)-2mr,\\
			\Delta_\theta=1+\frac{\Leff a^2}{3}\cos^2\theta,
			\qquad \Xi=1+\frac{\Leff a^2}{3}.
		\end{gathered}
		\label{eq:kess-rotating-root-functions}
	\end{equation}
	At fixed \(t,r,\theta\), increasing \(\varphi\) by \(2\pi\) brings us
	back to the same event. The squared norm of the tangent
	\(\partial_\varphi\) tells us where these circles are timelike. To check
	whether \(t\) defines a time function, we also need the sign of \(g^{tt}\),
	which follows from \(g_{\varphi\varphi}\) and the determinant of the
	\((t,\varphi)\) block. The metric gives
	\begin{equation}
		\begin{aligned}
			g_{\varphi\varphi}
			=\frac{\sin^2\theta}{\rho^2\Xi^2}
			\left[(r^2+a^2)\rho^2\Xi+2mra^2\sin^2\theta\right], \qquad
			g_{tt}g_{\varphi\varphi}-g_{t\varphi}^2
			=-\frac{\Delta_r\Delta_\theta\sin^2\theta}{\Xi^2}.
		\end{aligned}
		\label{eq:kess-rotating-root-causality}
	\end{equation}
	For \(r>0\) and \(\Xi>0\), the azimuthal orbits are spacelike away from the
	axis. Where \(\Delta_r,\Delta_\theta>0\), the determinant gives
	\(g^{tt}<0\), so \(t\) defines a time function and rules out closed causal
	curves. We turn to the extension with \(\Xi<0\) \cite{LeeNilssonThakur2026}
	and impose
	\begin{equation}
		\alpha>0,\qquad b>0,\qquad
		\Lambda_0< -\frac{3}{a^2}
		-\frac{\alpha^2\Lambda^4}{4b\mpl^2},
		\qquad\hbox{hence}\qquad \Leff< -\frac{3}{a^2}.
		\label{eq:kess-positive-alpha-ctc-parameters}
	\end{equation}
	There is a unique positive $r_{\rm c}$ satisfying
	\begin{equation}
		\Xi r_{\rm c}(r_{\rm c}^2+a^2)+2ma^2=0.
		\label{eq:kess-positive-alpha-ctc-radius}
	\end{equation}
	The left-hand side starts positive at \(r=0\) and decreases strictly to
	minus infinity. Beyond \(r_{\rm c}\), the expression in square brackets in
	\(g_{\varphi\varphi}\) is negative at the equator. It can only decrease away
	from the equator because \(\Xi<0\), \(\rho^2\geq r^2\) and
	\(\sin^2\theta\leq1\). We consider the domain
	\begin{equation}
		\mathcal U_{\rm CTC}:\qquad
		t\in\mathbb R,\quad r>r_{\rm c},\quad
		0<\theta<\pi,\quad
		|\cos\theta|<\sqrt{-\frac{3}{\Leff a^2}},\quad
		\varphi\in S^1.
		\label{eq:kess-positive-alpha-ctc-domain}
	\end{equation}
	On this domain \(\Delta_\theta>0\). The identity
	\(a^2\Delta_r=(r^2+a^2)^2-r[\Xi r(r^2+a^2)+2ma^2]\) gives
	\(\Delta_r>(r^2+a^2)^2/a^2>0\), so the metric is smooth and Lorentzian.
	Equation~\eqref{eq:kess-rotating-root-causality} gives
	\(g_{\varphi\varphi}<0\) for every azimuthal circle at fixed
	\((t,r,\theta)\). Orienting the circles along \(\partial_\varphi\) makes
	them future-directed CTCs. At the equator the azimuthal circle becomes null
	at \(r=r_{\rm c}\), at the boundary of our open domain. At other angles the
	radius of the null circle differs.
	
	A scalar profile with the required norm is
	\begin{equation}
		\phi(r,\theta)=\phi_0+\sqrt{\frac{\alpha\Lambda^4}{b}}
		\left[
		\int_{r_{\rm c}}^r\frac{\tilde r\,\dd\tilde r}{\sqrt{\Delta_r(\tilde r)}}
		+a\int_{\pi/2}^{\theta}
		\frac{\cos\vartheta\,\dd\vartheta}{\sqrt{\Delta_\theta(\vartheta)}}
		\right].
		\label{eq:kess-positive-alpha-ctc-profile}
	\end{equation}
	Both integrals are real and smooth on \(\mathcal U_{\rm CTC}\). Since
	neither depends on the periodic coordinate \(\varphi\), the scalar is
	single-valued. Its gradient satisfies
	\begin{equation}
		(\nabla\phi)^2
		=\frac{\Delta_r(\partial_r\phi)^2
			+\Delta_\theta(\partial_\theta\phi)^2}{\rho^2}
		=\frac{\alpha\Lambda^4}{b},
		\qquad X=X_\star,
		\qquad J^a=0.
		\label{eq:kess-positive-alpha-ctc-norm}
	\end{equation}
	The scalar equation therefore holds identically. Substituting
	\(T_{ab}=P_\star g_{ab}\) and Eq.~\eqref{eq:kess-root} into Einstein's
	equation shows that the metric and scalar solve the quadratic model
	throughout \(\mathcal U_{\rm CTC}\).
	
	The domain excludes the axes and the boundaries at \(\Delta_\theta=0\). This
	construction gives no extension to the usual Kerr--AdS angular sector, and
	the scalar principal tensor has rank one as in Eq.~\eqref{eq:rankone}. To
	identify the role of the quartic interaction, we compare with the metric at
	the same \(m,a\) and a constant scalar. That metric has
	\(\Xi_0=1+\Lambda_0a^2/3<\Xi<0\) and already contains CTCs. Both metrics are
	Lorentzian in the belt \(|\cos\theta|<\sqrt{-3/(\Lambda_0a^2)}\) for
	\(r>r_{\rm c}\). There the expression in square brackets in
	\(g_{\varphi\varphi}\) is even more negative in the reference metric. The
	scalar thus supports a geometry with CTCs in a region where the reference
	spacetime already admits them. Their existence here gives no further bound
	on the coefficients of the healthy EFT.

	To ask whether a conjugate point imposes a minimum radar advance, we return
	to \(b<0\) and use a spherically symmetric region free of closed causal
	curves. For \(m=GM>0\), the Einstein metric takes the form
	\begin{equation}
		ds^2=-F(r)\,\dd t^2+\frac{\dd r^2}{F(r)}+r^2\dd\Omega_2^2,
		\qquad F(r)=1-\frac{2m}{r}-\frac{\Leff r^2}{3},
		\qquad \mu=\Leff m^2.
		\label{eq:kess-static-metric}
	\end{equation}
	We work between areal radii $r_{\rm e}>3m$ and $r_{\rm m}>r_{\rm e}$,
	with $\mu<0$. Here $F(r)\geq1-2m/r_{\rm e}>0$ and $F'>0$.
	The timelike root has \(X_\star>0\). Any positive \(q_\phi\) of mass
	dimension two satisfying \(q_\phi^2>2X_\star\max_{[r_{\rm e},r_{\rm m}]}F\)
	defines the required profile
	\begin{equation}
		\begin{gathered}
			\phi(t,r)=\phi_0+q_\phi t+
			\int_{r_{\rm e}}^{r}\frac{\sqrt{q_\phi^2-2X_\star F(\rho)}}{F(\rho)}\,\dd\rho,\\
			(\nabla\phi)^2=-\frac{q_\phi^2}{F}+F(\partial_r\phi)^2=-2X_\star.
		\end{gathered}
		\label{eq:kess-root-profile}
	\end{equation}
	The bound keeps the square root positive in an open neighbourhood of the
	interval. The profile satisfies \(P_X=0\) there and has stress tensor
	\(P_\star g_{ab}\). Both the circular orbit and the radar paths lie within this region,
	so neither calculation requires an extension to a horizon. To compare solutions at fixed bare
	cosmological constant, we write
	\begin{equation}
		\mu_0=\Lambda_0m^2<0,\qquad
		B_m=\frac{4b\mpl^2}{\alpha^2\Lambda^4m^2},\qquad
		\mu=\mu_0+\frac1{B_m},\qquad B_m<0.
		\label{eq:kess-metric-region-map}
	\end{equation}
	The reference has \(\mu=\mu_0\) and a constant scalar with kinetic
	coefficient \(\alpha>0\). We seek a timelike geodesic with an interior conjugate point that the
	trace test misses. We therefore follow a matter particle on a circular
	orbit. On the solutions with a scalar gradient the instability in
	Eq.~\eqref{eq:rankone} still applies.
	
	Spherical symmetry lets us construct nearby geodesics by tilting the plane
	of a circular orbit. Consider a particle that follows a circular geodesic in
	the equatorial plane at \(r=r_{\rm e}\), starting at \(\varphi=0\) when its
	proper time is \(\tau=0\). The radial geodesic equation and the unit
	timelike normalisation give
	\begin{equation}
		\begin{gathered}
			\Omega^2=\left(\frac{\dd\varphi}{\dd t}\right)^2
			=\frac{F'}{2r}=\frac{m}{r^3}-\frac{\Leff}{3},\qquad
			\left(\frac{\dd t}{\dd\tau}\right)^2=\frac1{1-3m/r},\\
			w^2\equiv\left(\frac{\dd\varphi}{\dd\tau}\right)^2
			=\frac{m/r^3-\Leff/3}{1-3m/r}.
		\end{gathered}
		\label{eq:kess-circular-normalisation}
	\end{equation}
	The denominator is positive because $r_{\rm e}>3m$. Rotating the orbital
	plane by \(\epsilon\) about its initial radial line produces a geodesic
	with the same \(t(\tau),r\). Its angular unit vector changes from
	\((\cos w\tau,\sin w\tau,0)\) to
	\((\cos w\tau,\cos\epsilon\sin w\tau,\sin\epsilon\sin w\tau)\).
	Differentiating at \(\epsilon=0\) gives the transverse Jacobi field
	\(J=-\sin(w\tau)\partial_\theta\), which measures the separation to first
	order in the tilt. It vanishes at \(\tau=0\) and again after half an orbit,
	at \(\tau=\pi/w\). The two events are therefore conjugate. The linearised
	polar equation \(\delta\ddot\theta+w^2\delta\theta=0\) gives the same result
	\cite{SokolowskiGolda2015}. The elapsed proper time is
	\begin{equation}
		\boxed{T_{\rm tilt}
			=\pi\sqrt{\frac{1-3m/r_{\rm e}}{m/r_{\rm e}^3-\mu/(3m^2)}}.}
		\label{eq:kess-tilt-conjugate}
	\end{equation}
	An orbit of duration \(T>T_{\rm tilt}\) therefore contains a conjugate
	point before its endpoint. Other transverse directions could refocus
	earlier. Finding the first conjugate point would require the Jacobi
	equations for all three directions. To see when the trace test detects
	focusing on an orbit of duration \(T>0\), we insert \(R_{uu}=-\Leff\)
	and the sine weight to obtain
	\begin{equation}
		\mathcal F^{(t)}_{\Gamma,\sin(\pi\tau/T)}
		=-\frac{\mu T}{2m^2}-\frac{3\pi^2}{2T}.
		\label{eq:kess-metric-region-focus}
	\end{equation}
	The focusing functional is negative for \(\mu>-3\pi^2m^2/T^2\). Imposing
	this inequality and \(T_{\rm tilt}(\mu_0)<T\) on the reference solution
	gives
	\begin{equation}
		-\frac{3\pi^2m^2}{T^2}<\mu_0
		<\min\left\{0,\,
		\frac{3m^3}{r_{\rm e}^3}
		-\frac{3\pi^2m^2}{T^2}\left(1-\frac{3m}{r_{\rm e}}\right)
		\right\}.
		\label{eq:kess-reference-window}
	\end{equation}
	This interval is nonempty. Its lower bound is negative and lies below the
	second upper bound by \(3m^3/r_{\rm e}^3+9\pi^2m^3/(r_{\rm e}T^2)>0\).
	Decreasing \(\mu\) shortens \(T_{\rm tilt}\), so the conjugate point lies
	inside the segment for every \(\mu<\mu_0\). For \(\mu\) close to \(\mu_0\),
	the trace test still gives a negative value and misses this refocusing.

	\section{Proper-time measurements}
	\label{sec:timedelay-synthesis}
	\label{sec:time-delay-bounds}
	\label{sec:measurement-protocol}
	
	In each geometry of Section~\ref{sec:applications}, we compare the
	receiver's proper time at arrival with the corresponding reading in
	a reference experiment. To interpret a shift as an effect of curvature
	or an EFT interaction, we need to know which lengths and clock settings
	we hold fixed.

	Section~\ref{sec:general-clock-response} accounts for changes in the
	apparatus coordinates and the clock rate. When both modes travel along
	the same reference path from a common emission event to the receiver,
	Eq.~\eqref{eq:general-common-clock-response} gives the first-order
	change in their arrival difference. Otherwise we vary each arrival
	separately. To compare earliest arrivals, each mode must attain the
	minimum in Eq.~\eqref{eq:first-arrival-time}. When the focusing test
	shows that another path allows earlier reception, we can drop the
	tested path from the comparison. We then compare the remaining paths.
	
	In the cylinder we compare experiments at equal radial rod length,
	whereas in the spherical geometry we keep the areal radii fixed.
	Section~\ref{sec:avg-gw-wilson} relates the clock response and its
	uncertainty to the interaction coefficient.
	
	\subsection{Van Stockum timing}
	\label{sec:vs-time}
	\label{sec:vs-sagnac}
	\label{sec:vs-common-tests}
	
	We compare a radar round trip through the rotating dust with a
	flat-space experiment of equal radial rod length. At $t=0,r=z=0$, a
	central clock emits light towards a transponder moving with the dust
	at $r=R,z=0$. We choose the emission direction so that the light
	meets the transponder, which immediately sends it back towards the
	axis. Both legs, which must be different from the axial geodesic path, have zero conserved
	angular and axial momenta. Frame dragging makes them follow different
	spatial paths, which meet on the axis where the azimuth is undefined.
	We set the central clock to zero at emission. It measures
	$\dd\tau=\dd t$.
	
	For $0\leq aR<1$, we integrate the null condition to find the one-way
	travel time $T_{\rm in}$ and use rods orthogonal to the dust velocity
	to determine the radial length $\ell_{\rm in}$. This gives
	\begin{align}
		T_{\rm in}(R)&=\int_0^R e^{-a^2r^2/2}\sqrt{1-a^2r^2}\,\dd r,
		\label{eq:vs-radar-time}\\
		\ell_{\rm in}(R)&=\int_0^R e^{-a^2r^2/2}\,\dd r.
		\label{eq:vs-rod}
	\end{align}
	The light returns after $2T_{\rm in}$ in the dust and after
	$2\ell_{\rm in}$ in flat space. Subtracting the flat-space time gives
	the shift, which we also expand for $aR\ll1$,
	\begin{equation}
		\delta\tau_{\rm rod}^{\rm in}
		=2[T_{\rm in}(R)-\ell_{\rm in}(R)]<0
		\quad(0<aR<1),\qquad
		\delta\tau_{\rm rod}^{\rm in}=-\frac{a^2R^3}{3}+O(a^4R^5).
		\label{eq:vs-radar-shift}
	\end{equation}
	For $a>0$, the factor $\sqrt{1-a^2r^2}$ in
	Eq.~\eqref{eq:vs-radar-time} is less than one away from the axis.
	The radar signal therefore returns earlier than in flat space at the
	same rod length. The Ricci contraction $R_{kk}$ is positive on both
	legs of this trip.
	
	To see whether light can return sooner through the vacuum exterior,
	we compare all paths in the matched spacetime. For
	$0<aR\leq1/2$, we can bound its travel time both inside and outside
	the dust by writing the metric as
	\begin{equation}
		ds^2=-\frac{\mathcal D}{L}\dd t^2
		+L\left(\dd\phi+\frac K L\dd t\right)^2
		+H(\dd r^2+\dd z^2),\qquad \mathcal D=FL+K^2,
		\label{eq:vs-completed-square}
	\end{equation}
	where $L=g_{\phi\phi}$ denotes the azimuthal metric coefficient.
	Both the interior and the matched exterior have $H>0$, $L>0$ away
	from the axis and $\mathcal D=r^2$. Future causal paths have $\dd t>0$.
	Dropping the nonnegative angular and axial terms gives
	\begin{equation}
		\dd t\geq\sqrt{\frac{HL}{\mathcal D}}\,|\dd r|.
		\label{eq:vs-causal-bound}
	\end{equation}
	The radial coefficient tends to one on the axis. Every outward path
	must cross each intermediate radius. Retracing part of the path or
	entering the exterior takes additional time. Light following
	$\dd z=0$ and $\dd\phi=-K\dd t/L$ attains the bound on each leg.
	Stationarity makes the lower bound for the inward journey independent
	of when the light reaches the transponder. These signals therefore
	give the earliest return in the full matched spacetime, which admits
	a global time function.
	
	For $1/2<aR<1$, the same argument establishes earliest reception
	among paths confined to the dust. Equation~\eqref{eq:vs-radar-shift}
	gives their return time relative to flat space. Paths through the
	exterior, where CTCs occur, may arrive earlier. In the region with a
	global time function, the radial bound also applies to a stationary
	transponder at $r_o>R$ provided $F_+(r_o)>0$, so its worldline is
	timelike. Appendix~\ref{app:vs} gives $T_{\rm cyl}$ and $\ell_{\rm cyl}$
	for this experiment.

	A circular guide allows a comoving emitter to compare light travelling
	in opposite directions around the dust. At fixed $r,z$, with
	$0<r\leq R$ and $ar<1$, the emitter sends light both ways and records
	the two returns after one circuit. We assume the guide introduces no
	dispersion or dwell time. Along the guide,
	Eq.~\eqref{eq:stationary-fermat} gives
	$\dd t=ar^2\dd\phi+r|\dd\phi|$, and the emitter measures
	$\dd\tau=\dd t$. Integrating around the circle gives
	\begin{equation}
		T_\pm=2\pi r(1\pm ar),\qquad
		T_+-T_-=4\pi ar^2,\qquad
		\frac{T_++T_-}{2}=2\pi r.
		\label{eq:sagnac}
	\end{equation}
	The signs correspond to increasing and decreasing $\phi$, and both
	circuits end at a later event on the emitter's worldline. To interpret
	the mean, we use the dust-frame metric $h_{ab}=g_{ab}+u_au_b$.
	Since $u_\phi=ar^2$, we have $h_{\phi\phi}=r^2$, so the mean return
	time equals the circumference in comoving rod units with $c=1$.
	Reversing the rotation interchanges the two return times and leaves
	their mean unchanged. For nonzero rotation, one lies above the mean
	and the other below.
	
\begin{figure}[!t]
		\centering
		\includegraphics[width=0.6\linewidth]{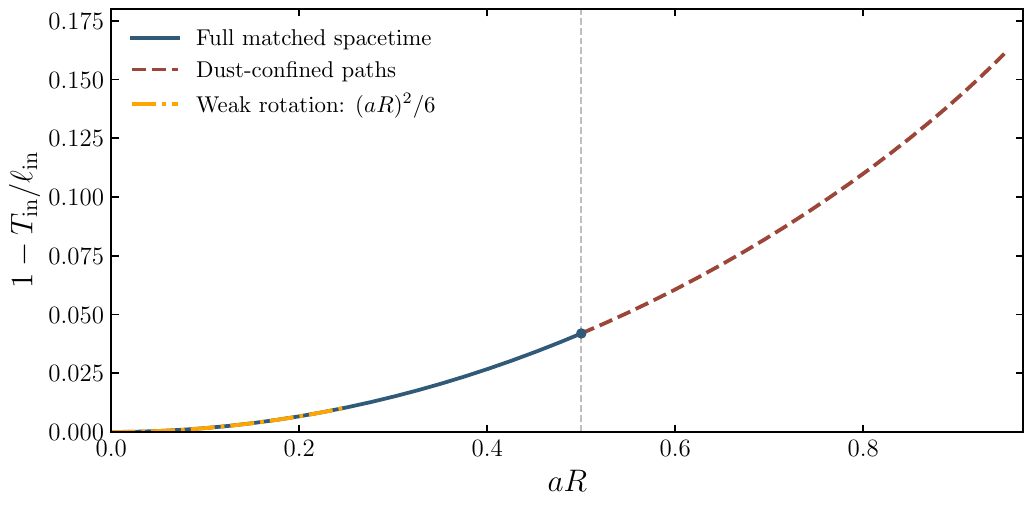}
		\caption{\textbf{Radar and Sagnac return times in the Van Stockum cylinder.}
			The left panel shows the radar advance $1-T_{\rm in}/\ell_{\rm in}$
			relative to flat space at equal rod length. The solid blue curve
			gives the earliest return in the full matched spacetime, including
			the filled endpoint at $aR=1/2$ on the grey vertical line.
			The dashed red continuation gives the earliest return among paths
			within the dust for faster rotation, when the exterior contains CTCs. The orange dash-dotted curve
			shows the weak-rotation approximation $(aR)^2/6$.
			In the right panel, the solid blue and dashed red curves give
			the guided Sagnac times $T_\pm/(2\pi r)=1\pm ar$, respectively.
			The grey dash-dotted line at unity gives their mean. The open
			endpoints exclude $ar=1$. The guide generally deflects the light
			from a geodesic.}
		\label{fig:van-stockum-timing-numerical}
	\end{figure}

	The guide generally deflects the light from a geodesic, so the
	geodesic focusing test applies only in a special case. In the
	counterrotating direction, the null condition gives
	$\dot t/\dot\phi=ar^2-r$. The radial geodesic equation then requires
	$\partial_r g_{ab}\dot x^a\dot x^b=2r\dot\phi^2(1-2ar)=0$.
	For $r>0$ inside the dust and $\dot\phi\ne0$, the light follows a
	geodesic at $ar=1/2$. Here dots denote derivatives with respect to
	the affine parameter. Other paths may still reach the emitter earlier.
	Figure~\ref{fig:van-stockum-timing-numerical} compares the radar and
	Sagnac measurements.
	To extend the comparison to an EFT, we must solve for the corrected
	exterior and its junction to the matter while keeping the same source
	properties in both experiments. For example, fixing
	$a_{\rm phys}=\sqrt{\Omega_{ab}\Omega^{ab}/2}$ and the boundary
	circumference $2\pi R_{\rm phys}=2\pi R$ defines a different comparison
	from fixing the radial rod length. We also keep the normalisation of the
	focusing functional fixed. Multiplication by a positive factor preserves
	its sign, although a coupling-dependent factor changes its derivative
	where the functional is nonzero.

	We test focusing along the axis. The radar signal travels from the
	axis to the cylinder wall and back. Along the
	axis $\Delta z=E L_\lambda$, so Eq.~\eqref{eq:vs-axial-threshold}
	places the first conjugate point before reception when
	$a\Delta z>\pi/\sqrt2$. We require a global time function
	($0<aR\leq1/2$) and impose an upper limit $\varepsilon_{\rm rad}>0$
	on the fractional radar advance at equal rod length. Together these
	conditions give the region
	\begin{equation}
		\mathcal C_{\rm VS}(\varepsilon_{\rm rad})=
		\left\{\left(aR,\frac{\Delta z}{R}\right):
		0<aR\leq\frac12,\quad
		\frac{\Delta z}{R}>\frac{\pi}{\sqrt2\,aR},\quad
		0<1-\frac{T_{\rm in}}{\ell_{\rm in}}\leq\varepsilon_{\rm rad}
		\right\}.
		\label{eq:vs-common-region-corrected}
	\end{equation}
	In this region, neighbouring axial geodesics refocus and the radial
	radar advance stays within the allowance. To locate a conjugate point
	on a radar path we would have to test that path itself. To exclude an
	EFT coefficient we would also need the corrections to the experiment
	described in Section~\ref{sec:vs-time}.
	
	\subsection{Timing in quadratic \texorpdfstring{$k$-essence}{k-essence}}
	\label{sec:response}
	
	In quadratic $k$-essence, a single receiver clock can compare a
	scalar signal with light. The emitter sends both signals at the same
	event $p$, and the receiver follows $z_R(\tau;c_4)$. When we vary
	$c_4$, we keep the physical emission procedure, the receiver's motion
	or support, the clock setting and units, and the boundary conditions
	for the background fixed. Their coordinate descriptions can change,
	as in Section~\ref{sec:general-clock-response}. We consider paths
	within $\mathcal U$ for which each mode has an earliest arrival.
	The difference between the clock readings is
	\begin{equation}
		\Delta\tau=\tau_{\rm ac}-\tau_g,
		\qquad \Delta\tau>0\quad\hbox{for a scalar delay}.
		\label{eq:operational-delay}
	\end{equation}
	The comparison on one clock requires no synchronisation between the
	emitter and receiver. We assume that the apparatus can emit and detect
	the scalar and describe its response to a pulse in
	Section~\ref{sec:resolution}. In the planar example we keep the proper
	separation and the scalar gradient normal to the boundary fixed.
	The metric slope, flux and receiver redshift can then vary.
	
	At $c_4=0$, scalar signals and light share a cone even when the scalar
	curves the reference spacetime. Suppose the two modes share an isolated
	earliest path at $c_4=0$. As the coupling varies, we require each
	mode's path to remain earliest and its arrival time to vary
	differentiably, as in Section~\ref{sec:general-clock-response}.
	Equation~\eqref{eq:quartic-cone-response} shows that the change $h_{ab}$
	in the matter metric enters both propagation metrics equally. It therefore
	cancels from the difference in arrival times, as do the shifts at emission
	and reception. Substituting the remaining term $2w_aw_b/\Lambda^4$ into
	Eq.~\eqref{eq:general-common-clock-response} gives
	\begin{equation}
		\boxed{
			\left.\frac{\partial\Delta\tau}{\partial c_4}\right|_0
			=\frac{1}{\displaystyle\Lambda^4[-k\cdot u_R]_R}\displaystyle\int_\gamma
			(k^a\nabla_a\bar\phi_c)^2\,\dd\lambda
			\equiv\mathcal T_\gamma\geq0.}
		\label{eq:same-clock-response}
	\end{equation}
	The receiver measures a positive signal energy $[-k\cdot u_R]_R$.
	Along the path, $k^a\nabla_a\bar\phi_c=\dd\bar\phi_c/\dd\lambda$,
	so the integral is positive whenever the reference scalar varies
	along the path. In that case a small positive $c_4$ delays the scalar
	signal relative to light, and a small negative $c_4$ advances it. The individual arrival
	times still depend on $h_{ab}$. If
	$k^a\nabla_a\bar\phi_c=0$ throughout the path, the first-order
	response in Eq.~\eqref{eq:same-clock-response} vanishes.
	
	An affine reparametrisation $\widetilde\lambda=a\lambda+b$ with $a>0$
	rescales the numerator and the receiver energy by the same factor
	$a^{-1}$. Their ratio has mass dimension $-1$, as required for the
	derivative of a time with respect to the dimensionless coupling $c_4$.
	At fixed $\alpha,\Lambda$, the derivatives with respect to the original
	coupling follow from
	\begin{equation}
		\partial_b\Delta\tau|_0=\frac{\mathcal T_\gamma}{\alpha^2},
		\qquad
		\partial_{(b/\Lambda^4)}\Delta\tau|_0
		=\frac{\Lambda^4}{\alpha^2}\mathcal T_\gamma.
		\label{eq:coefficient-normalisations}
	\end{equation}
	To use this response to exclude a coupling, we must specify which
	arrival differences the experiment can resolve and which differences
	our causality criterion permits.
	
	For a stationary receiver, both arrivals obey $\tau_s=N_R(t_s-t_0)$
	with the same lapse $N_R$ and clock-zero event $t_0$. At the common
	reference reception, the $\delta N_R$ and $\delta t_0$ terms cancel
	on subtraction, giving
	$\delta\Delta\tau=\bar N_R(\delta t_{\rm ac}-\delta t_g)$.
	The reference lapse converts the coordinate difference into proper
	time. Equation~\eqref{eq:arrival} also accounts for shifts in the
	endpoint positions. For a coordinate change
	$H_{ab}=2\bar\nabla_{(a}\xi_{b)}$ and $\zeta^a=-\xi^a$, the metric
	integral becomes
	\[
	\frac12\int_\gamma H_{ab}k^ak^b\,\dd\lambda=[k\cdot\xi]_E^R,
	\]
	which cancels the contributions from emission and reception. With the
	matter clocks fixed, adding $2\chi\bar g_{ab}$ to $H_{ab}$ contributes
	zero because the reference geodesic is null. The curvature along an
	affinely parametrised geodesic, and hence the focusing functional,
	can still depend on the conformal representative.
	
	Several distinct paths can give the same earliest arrival at $c_4=0$.
	Suppose finitely many isolated paths give that arrival and a gap in
	arrival time separates them from all other stationary paths. We must
	then follow each of the tied paths as the coupling varies and take
	the earliest arrival for each mode. The minimum can have different
	one-sided derivatives. The right derivative of $\Delta\tau$ is
	$\min_i(a_i+\mathcal T_i)-\min_i a_i\geq0$, where
	$a_i=\partial_{c_4}\tau_{g,i}|_0$ and $\mathcal T_i\geq0$ gives
	the response along path $i$. For decreasing coupling, the paths with
	the largest slopes arrive first, so the left derivative uses the
	corresponding maxima. It too is nonnegative since
	$a_i+\mathcal T_i\geq a_i$ on every path. Accumulating paths or an infimum that no path
	attains require a separate analysis.
	
	At finite coupling, the nesting of the cones determines which mode
	can arrive first. When the scalar has positive kinetic and gradient
	energies and the two metrics agree on the future direction,
	Eq.~\eqref{eq:scalar-characteristic-representative} gives
	$G^{\rm ac}(v,v)\leq0\Rightarrow g(v,v)\leq0$ for $c_4\geq0$.
	Every future causal path for the scalar then also lies inside or on
	the matter cone. For the same receiver and domain this gives
	$\tau_{*,\rm ac}\geq\tau_{*,g}$ whenever both modes attain a first
	arrival. For $c_4<0$ on the same branch, the scalar cone contains the
	matter cone, so the scalar arrives no later than light.
	The existence of closed causal curves depends on the global geometry,
	and the ultraviolet theory determines the signal front. Superluminal scalar perturbations
	can admit a well-posed evolution \cite{SawickiTrenklerVikman2025}.
	In the plane-symmetric solution of Section~\ref{sec:kessence}, both
	metrics admit a common time function even when the scalar arrives
	before light. Requiring $\Delta\tau\geq0$ thus places a condition
	on the quartic coupling beyond the absence of closed causal curves. Note that on other backgrounds of the same quartic scalar theory, quantum backreaction can invalidate the EFT description when a closed signal path forms~\cite{KaplanRajendranSerra2025}
	
	To isolate the effect of the scalar cone on the travel time, we take the
	matter metric to be flat and neglect the gravitational field sourced by the
	scalar. Setting $\bar\phi_c=qx_1$ in inertial coordinates gives a uniform
	spacelike gradient and $S_{ab}=0$ in Eq.~\eqref{eq:quartic-direct-curvature}.
	Both metrics have constant components in these coordinates, so their tidal
	curvatures vanish. For either metric, Eq.~\eqref{eq:null-F} gives
	$\mathcal F^{(n)}_{\gamma,f}=-(D-2)\int_{\lambda_E}^{\lambda_R}(f')^2\dd\lambda<0$
	for every nonzero admissible $f$. If we hold the profile fixed as a function
	of fractional position along the affine interval, the magnitude of
	$\mathcal F^{(n)}_{\gamma,f}$ still scales as $1/L_\lambda$, as in
	Eq.~\eqref{eq:F-fixed-interval}.
	
	The two signals can still arrive at different times. Let the emitter and
	receiver be at rest a proper distance $\ell$ apart,
	with their line of separation at angle $\vartheta$ to the gradient.
	With $x=c_4q^2/\Lambda^4$, the acoustic null condition gives
	\begin{equation}
		\frac{\Delta\tau_{\rm ac|g}}{\ell}
		=\sqrt{1+\frac{2x}{1-3x}\cos^2\vartheta}-1,
		\qquad x<\frac13.
		\label{eq:kess-acoustic-delay}
	\end{equation}
	The group velocity points from the emitter towards the receiver, so
	$\vartheta$ in Eq.~\eqref{eq:kess-acoustic-delay} measures its angle
	to the scalar gradient. The wavevector can point in a different
	direction because the propagation speed depends on angle.%
	\footnote{If $\vartheta_k$ denotes the angle between the wavevector
		and the scalar gradient, the dispersion relation gives
		$\tan\vartheta=(1-x)(1-3x)^{-1}\tan\vartheta_k$.
		The two directions coincide along the principal axes.}
	
	On the straight reference path, take $k^a=(1,\bm n)$ with $|\bm n|=1$
	and $n_1=\cos\vartheta$. The receiver energy is then one and the affine
	interval is $\ell$. Equation~\eqref{eq:same-clock-response} gives
	$\mathcal T_\gamma/\ell=q^2\cos^2\vartheta/\Lambda^4$, which agrees
	with the derivative of Eq.~\eqref{eq:kess-acoustic-delay} at $c_4=0$.
	The response vanishes for propagation transverse to the gradient and is
	largest along it. The plane-symmetric solution in Section~\ref{sec:kessence} includes the scalar's backreaction and the
	response of the apparatus. This extends timing tests on
	acoustic backgrounds
	\cite{BabichevEtAl2008,CarrilloGonzalezEtAl2022,CarrilloGonzalez2024}.
	Finite-distance and asymptotic comparisons require different reference
	measurements \cite{BucciottiEtAl2026, BellazziniEtAl2022}.
	
	In the plane-symmetric solution we can compare the direct path with
	every path that moves transversely or reverses direction. Both signals
	leave $(t,z,\bm x)=(0,0,\bm0)$ and reach the receiver at
	$(z,\bm x)=(L,\bm0)$, whose clock reads $\tau=e^{A(L)}t$. Writing
	$n(z)=\sqrt{(1-x)/(1-3x)}>0$ for the inverse scalar speed normal to
	the planes, the two cones require
	\begin{equation}
		\dd t_g\geq\sqrt{|\dd\bm x|^2+e^{-2A}\dd z^2}
		\geq e^{-A}|\dd z|,
		\qquad
		\dd t_{\rm ac}\geq
		\sqrt{|\dd\bm x|^2+e^{-2A}n^2\dd z^2}
		\geq e^{-A}n|\dd z|.
		\label{eq:slab-optical-minimum}
	\end{equation}
	Within $0\leq z\leq L$, each signal arrives first when it travels
	directly along $z$. Moving transversely or reversing direction takes
	additional time. To compare with paths that leave this region, we
	would need an exterior solution. For the direct paths, the coordinate
	travel times and the difference on the receiver's clock are
	\begin{equation}
		t_g=\int_0^L e^{-A}\dd z,\qquad
		t_{\rm ac}=\int_0^L e^{-A}n\dd z,
		\qquad
		\Delta\tau_{\rm pl}=e^{A(L)}\int_0^L e^{-A}(n-1)\dd z.
		\label{eq:kess-planar-delay}
	\end{equation}
	The last expression is exact within the quadratic model. Its sign
	equals the sign of $c_4$.
	
\begin{figure}[t]
		\centering
		\includegraphics[width=\linewidth]{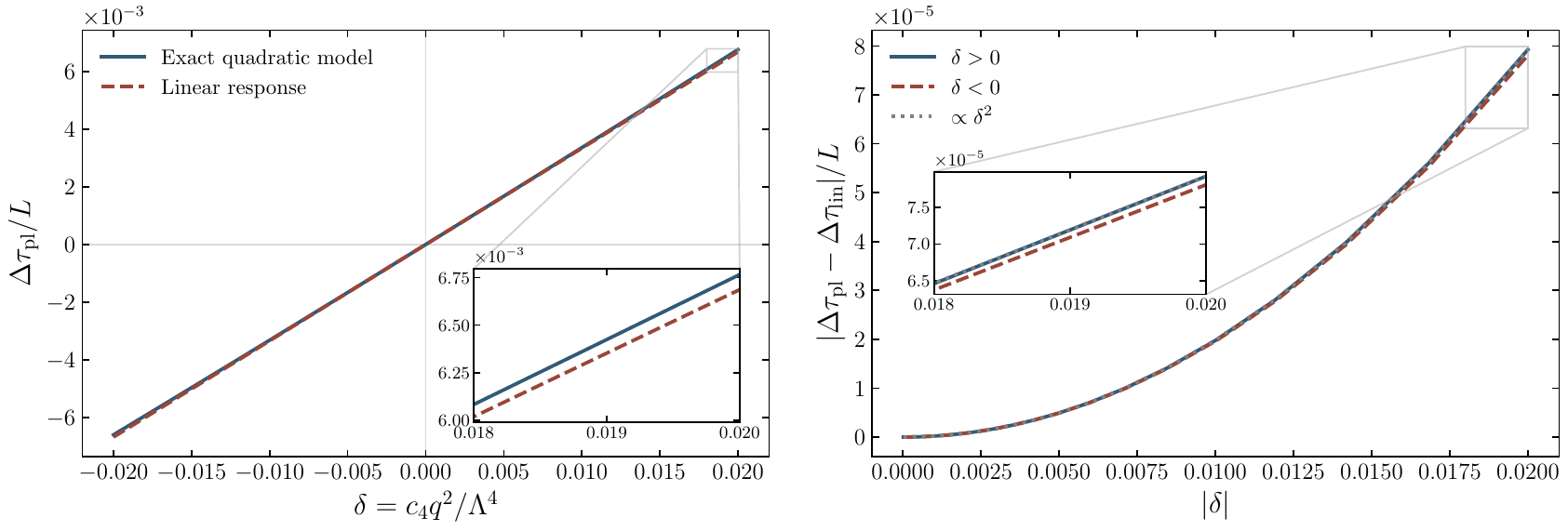}
		\caption{\textbf{Scalar and light arrival times on the planar solution.}
			We set $hL=1$ and vary $\delta=c_4q^2/\Lambda^4$ over
			$|\delta|\leq0.02$. In the left panel the solid blue curve shows
			the exact arrival difference $\Delta\tau_{\rm pl}/L$ from
			Eq.~\eqref{eq:kess-planar-delay}. The dashed red curve gives
			its linear approximation from Eq.~\eqref{eq:kess-planar-response}.
			The right panel shows $|\Delta\tau_{\rm pl}-\Delta\tau_{\rm lin}|/L$
			against $|\delta|$ on logarithmic axes, where
			$\Delta\tau_{\rm lin}=c_4\mathcal T_{\rm pl}$. The solid blue
			and dashed red curves correspond to positive and negative
			$\delta$, respectively. The dotted guide shows that this difference grows
			as $\delta^2$ for either sign. A pulse measurement also depends
			on higher EFT operators, changes in pulse shape during
			propagation and delays in the apparatus.}
		\label{fig:planar-timing-numerical}
	\end{figure}

	To find how the receiver's clock difference changes with $c_4$, we
	differentiate Eq.~\eqref{eq:kess-planar-delay}. At zero coupling the
	two signals travel at the same speed, so $n-1=0$. This factor
	multiplies both the change in the receiver lapse $e^{A(L)}$ and the
	change in $e^{-A(z)}$ along the path. Only the change in the inverse
	scalar speed $n$ contributes at first order. Since $x$ is proportional
	to $c_4$, its derivative $\partial_{c_4}x|_0=s_0^2/\Lambda^4$ depends
	only on the reference scalar profile. Integrating along the path gives
	\begin{equation}
			\Delta\tau_{\rm pl}=c_4\mathcal T_{\rm pl}+\order(c_4^2),
	\end{equation}
	where
	\begin{equation}
			\boxed{\mathcal T_{\rm pl}
				=\frac{q^2}{4h\Lambda^4}
				\left(u_L^{1/3}-u_L^{-1}\right)>0},
		\label{eq:kess-planar-response}
	\end{equation}
	and where we have defined $u_L=1+3hL$.
	Here the reference profile contributes
	$\int_0^L u^{-7/3}\dd z=(1-u_L^{-4/3})/(4h)$.
	Thus $\mathcal T_{\rm pl}$ gives the change in the clock difference
	per unit $c_4$ at zero coupling. Its positive sign means that a small
	negative coupling advances the scalar and a small positive coupling
	delays it. Both signals share the emitter, the receiver and the change
	in the metric that the scalar stress produces through Einstein's
	equation.
	Figure~\ref{fig:planar-timing-numerical} compares the linear prediction
	with the nonlinear solution. For either sign of
	$\delta=c_4q^2/\Lambda^4$, the difference scales as $\delta^2$.
	As an independent check, we evaluate Eq.~\eqref{eq:same-clock-response}
	along the reference geodesic. Its Killing energy is
	$E=e^{2A_0}k^t>0$, so $k^z=Ee^{-A_0}$ and
	$\dd\lambda=e^{A_0}\dd z/E$. The receiver measures energy
	$Ee^{-A_0(L)}$, while the numerator gives
	\begin{equation}
		\int_\gamma(k^a\nabla_a\bar\phi_c)^2\dd\lambda
		=E\int_0^L e^{-A_0}s_0^2\dd z.
		\label{eq:slab-covariant-specialisation}
	\end{equation}
	Dividing by the receiver energy and $\Lambda^4$ cancels $E$ and
	reproduces Eq.~\eqref{eq:kess-planar-response} for any affine
	normalisation. The delay vanishes at $c_4=0$. At short distance its
	response reduces to $\mathcal T_{\rm pl}=q^2L/\Lambda^4[1+\order(hL)]$.
	Equation~\eqref{eq:coefficient-normalisations} gives the corresponding
	derivatives with respect to $b$. Appendix~\ref{app:kess-planar} gives
	two numerical checks of the nonlinear solution.
	
	\subsection{Conjugate points with small radar advances}
	\label{sec:kess-timing-conditions}
	\label{sec:geometric-overlap}
	
	Does a conjugate point on a timelike geodesic imply a minimum advance
	in a radar measurement? For each metric in the spherical comparison,
	we follow two paths. Tilting an equatorial circular orbit gives a
	conjugate point on the timelike geodesic. A light signal travels
	radially from a stationary emitter at $r_{\rm e}$ to a stationary
	mirror at $r_{\rm m}$ and back. We compare the time on the emitter's
	clock with its reading in the reference metric at $\mu_0$ in
	Eq.~\eqref{eq:kess-reference-window}. We keep $m$ and the areal
	radii fixed, so the rod length can change. Since $F>0$, the emitter
	and mirror follow timelike worldlines. With $\varrho=r/m$,
	$\varrho_{\rm e}=r_{\rm e}/m$ and $\varrho_{\rm m}=r_{\rm m}/m$,
	the radial null condition gives the duration and fractional advance
	\begin{equation}
		\begin{aligned}
			f(\varrho;\mu)=1-\frac2\varrho-\frac{\mu\varrho^2}{3},\qquad
			\widehat\tau(\mu)\equiv\frac{\tau_{\rm rad}}m
			=2\sqrt{f(\varrho_{\rm e};\mu)}
			\int_{\varrho_{\rm e}}^{\varrho_{\rm m}}
			\frac{\dd\varrho}{f(\varrho;\mu)}, \quad
		\end{aligned}
		\label{eq:kess-metric-region-radar}
	\end{equation}
	and we define $\mathcal A(\mu)=1-\widehat\tau(\mu)/
	\widehat\tau(\mu_0)$. Angular motion and radial backtracking increase the optical length, so
	this radial return is earliest within the static region. The increasing
	time coordinate excludes CTCs there, and confining the experiment to
	the region removes the need for a boundary condition at AdS infinity.
	
\begin{figure}[t]
		\centering
		\includegraphics[width=0.94\linewidth]{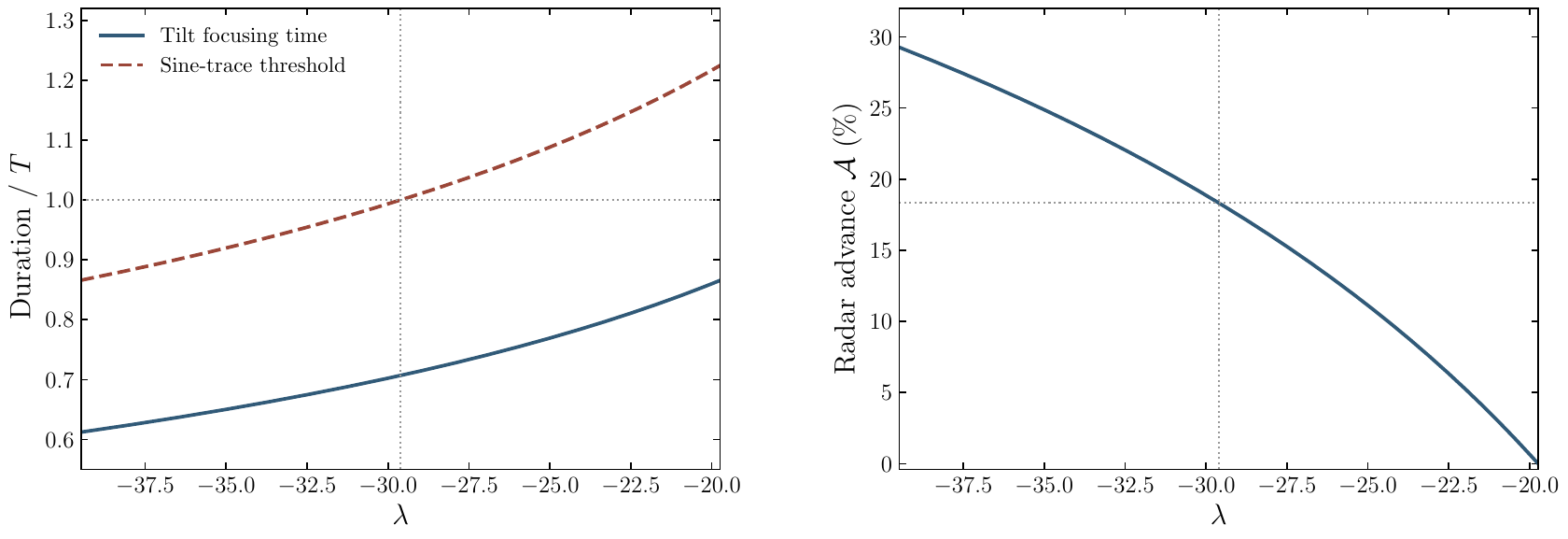}
		\caption{\textbf{Conjugate points with small radar advances.}
			We use $r_{\rm e}=6m$, $r_{\rm m}=10m$, $T=m$ and
			$\mu_0=-2\pi^2$. The left panel shows the focusing time
			$T_{\rm tilt}$ from tilting the orbit (solid blue) and the
			threshold $T_{\rm tr}=\pi m\sqrt{3/(-\mu)}$ from the trace
			test with the sine profile (dashed red), both in units of $T$.
			The tilt locates one conjugate point. It lies inside the segment
			for $T_{\rm tilt}/T<1$, and other conjugate points may occur
			earlier. The right panel shows the percentage radar advance
			$\mathcal A$. The dotted vertical lines mark $\mu_{\rm tr}=-3\pi^2$,
			where $T_{\rm tr}=T$. The horizontal lines mark unity on the left
			and the corresponding radar advance on the right. As
			$\mu\to\mu_0^-$, $\mathcal A\to0^+$ while $T_{\rm tilt}<T$.
			At fixed $T$, the trace test detects focusing only above the
			marked radar advance. We follow metric geodesics because the
			scalar on the $P_X=0$ solution has a negative coefficient for
			its time kinetic term.}
		\label{fig:metric-conjugacy-numerical}
	\end{figure}

	To find how small the advance can be, we vary $\mu$ at fixed radii.
	We use $\langle\cdot\rangle$ for the average over the annulus with
	normalised weight proportional to $1/f$. Differentiating the time
	on the emitter's clock gives
	\[
	\partial_\mu\log\widehat\tau
	=-\frac{\varrho_{\rm e}^2}{6f(\varrho_{\rm e};\mu)}
	+\left\langle\frac{\varrho^2}{3f(\varrho;\mu)}\right\rangle
	>\frac{\varrho_{\rm e}^2}{6f(\varrho_{\rm e};\mu)}>0.
	\]
	The strict inequality follows from
	$\partial_\varrho(\varrho^2/f)=2(\varrho-3)/f^2>0$ throughout the
	annulus. Thus $\mathcal A>0$ for finite $B_m<0$, and the radar advance
	tends continuously to zero as $\mu$ approaches the reference value. The interval in
	Eq.~\eqref{eq:kess-reference-window} keeps the conjugate point inside
	the circular orbit segment throughout this limit, so we have that
	\begin{equation}
		\begin{gathered}
			\inf_{\mu<\mu_0}\mathcal A=0,\qquad
			\mathcal A\rightarrow0^+,
		\end{gathered}
		\label{eq:kess-conjugacy-infimum}
	\end{equation}
	and $T_{\rm tilt}(\mu)\rightarrow T_{\rm tilt}(\mu_0)<T$ as $\mu\rightarrow\mu_0^-$. So we see that as $B_m\to-\infty$, the radar advance becomes arbitrarily small
	while the orbit still contains a conjugate point before time $T$.
	If we require the Ricci-trace test with the sine profile to establish
	focusing by that time, we need
	$\mu<\mu_{\rm tr}=-3\pi^2m^2/T^2<\mu_0$.
	Since $\widehat\tau$ increases with $\mu$, this stronger condition
	gives a positive lower bound on the radar advance,
	\begin{equation}
		\mathcal A(\mu)>
		\inf_{\mu<\mu_{\rm tr}}\mathcal A
		=1-\frac{\widehat\tau(\mu_{\rm tr})}
		{\widehat\tau(\mu_0)}>0.
		\label{eq:kess-trace-advance-threshold}
	\end{equation}
	At fixed duration, radii and reference metric, the Jacobi field
	locates a conjugate point even as the radar advance tends to zero in
	Eq.~\eqref{eq:kess-conjugacy-infimum}. The positive threshold arises
	when we require the trace test to detect focusing on that same orbit.
	Figure~\ref{fig:metric-conjugacy-numerical} compares the two focusing
	times with $T$ and shows the corresponding radar advance. The dotted
	guides identify the threshold.

\begin{figure}[t]
		\centering
		\includegraphics[width=0.94\linewidth]{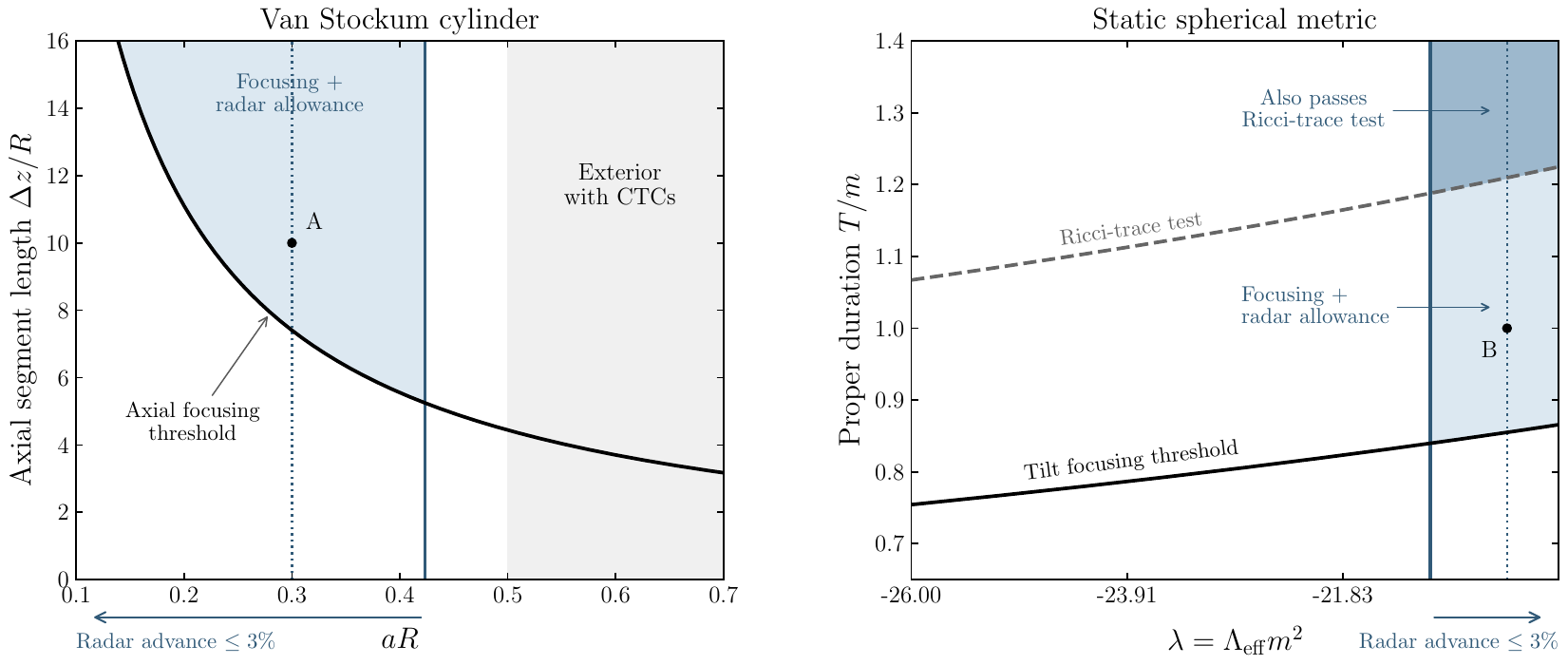}
		\caption{\textbf{Where the focusing and radar conditions hold together.}
			The blue regions satisfy Eqs.~\eqref{eq:vs-common-region-corrected}
			and \eqref{eq:metric-common-tilt} for a maximum radar advance of
			$3\%$. Solid blue vertical lines mark this allowance. The arrows
			below the axes indicate which side satisfies the radar condition.
			Dotted blue lines through A and B mark the allowances these points
			require, approximately $1.5\%$ and $1.2\%$, respectively.
			At those allowances the radar condition includes A and the points
			to its left, or B and the points to its right.
			Appendix~\ref{app:radar-optimisation} compares A and B with the
			constrained minima and infima at fixed axial length or duration.
			Above the solid black curve in the left panel, the axial geodesic
			reaches a conjugate point strictly before its endpoint. The full
			matched geometry admits a time function up to and including
			$aR=1/2$. The grey region marks $1/2<aR<1$, where the exterior
			contains CTCs. The $3\%$ allowance gives $aR\lesssim0.423$.
			In the right panel, the solid black curve marks the conjugate
			point found by tilting the orbit. Other conjugate points may
			occur earlier. The dashed grey curve gives the sufficient
			Ricci-trace threshold, which the darker blue region also
			satisfies. The region excludes $\mu=\mu_0$. At B the orbit
			contains a conjugate point at duration $T=m$, while the trace
			test fails. In both panels we test focusing along a different path from the
			radar signal. In the spherical example, the scalar time kinetic
			term has a negative coefficient.}
		\label{fig:geometric-overlap}
	\end{figure}

	Figure~\ref{fig:geometric-overlap} shows which parameters satisfy
	both the focusing and radar conditions. The left panel shows
	$\mathcal C_{\rm VS}(\varepsilon_{\rm rad})$ for the cylinder. In
	the right panel we fix $r_{\rm e}=6m$, $r_{\rm m}=10m$ and
	$\mu_0=-2\pi^2$ and vary $\mu$ and the circular-orbit duration $T$.
	For the same radar measurement, the two focusing conditions select
	\begin{align}
		\mathcal C_{\rm tilt}(\varepsilon_{\rm rad})
		&=\left\{(\mu,T/m):\mu<\mu_0,\quad
		T>T_{\rm tilt}(\mu),\quad
		0<\mathcal A(\mu)\leq\varepsilon_{\rm rad}\right\},
		\label{eq:metric-common-tilt}\\
		\mathcal C_{\rm tr}(\varepsilon_{\rm rad})
		&=\mathcal C_{\rm tilt}(\varepsilon_{\rm rad})\cap
		\left\{T>\pi m\sqrt{3/(-\mu)}\right\}.
		\label{eq:metric-common-trace}
	\end{align}
	Requiring the trace test further restricts the allowed region. Below
	$T_{\rm tilt}$, the tilt field has yet to refocus. Other Jacobi fields
	may vanish earlier, so the orbit can still contain a conjugate point.
	At $T=m$ near $\mu_0$, the advance approaches zero and the tilt
	locates a conjugate point even though the trace test fails. The
	positive threshold in Eq.~\eqref{eq:kess-trace-advance-threshold}
	depends on the interval of Eq.~\eqref{eq:kess-reference-window}.
	If we allow $T$ to vary, the trace test too permits an arbitrarily
	small advance for $T\geq\pi m\sqrt{3/(-\mu_0)}=\sqrt{3/2}\,m$.
	Thus a lower bound on the advance must specify the duration. We use
	metric geodesics here because the scalar time kinetic term has a
	negative coefficient for $\alpha>0$. Appendix~\ref{app:radar-optimisation} derives the radar
	allowances for points A and B and compares them with the minima and
	infima at their respective axial length or duration.
	
	\subsection{From measured delays to coefficient tests}
	\label{sec:resolution}
	\label{sec:interaction-scales}
	
	To determine whether a finite pulse can resolve the arrival difference
	from geometric optics, we compare the shift of its envelope peak with
	its width. Changes in pulse shape and the response of the apparatus
	can also move that peak. We estimate the leading shift for frequencies
	within the EFT and identify the errors that the measurement must bound.
	
	A source at $z=0$ emits weak scalar and electromagnetic packets along
	$z$. Their envelope peaks coincide at $p=(t,z)=(0,0)$, and the
	receiver at $z=L$ records the arrival of each peak. We assume that the
	source and detector in $S_{\rm m}[g,\psi]$ respond linearly and that
	packet backreaction is negligible. The comparison requires calibration
	of the relative delays at emission and detection.
	
	To define the pulse width, we use a positive-frequency analytic signal
	with constant spectral amplitude for $\omega_-\leq\omega\leq\omega_+$,
	where $\omega_\pm=\omega_0\pm\Delta\omega_0$ and
	$0<\Delta\omega_0\ll\omega_0$. Its envelope is proportional to
	$\sin(\Delta\omega_0t)/(\Delta\omega_0t)$. We take the interval
	from the central maximum to the first zero as its width,
	$w_0=\pi/\Delta\omega_0$. Other pulse shapes replace $\pi$ with a
	factor set by calibration. The tails of a band-limited packet extend
	to times before $p$, so this experiment times the peak. Measuring
	a front would require a different emission procedure.
	
	Because the background is stationary, the frequency with respect to
	$t$ stays constant along the path. The redshift between the source
	and receiver gives the carrier frequency, bandwidth and pulse width
	in the receiver's proper time,
	\begin{equation}
		\omega_{0R}=e^{-A(L)}\omega_0,
		\qquad \Delta\omega_R=e^{-A(L)}\Delta\omega_0,
		\qquad w_R=\frac\pi{\Delta\omega_R}.
		\label{eq:receiver-bandwidth}
	\end{equation}
	The subscript $R$ denotes reception. In geometric optics the envelope
	travels without distortion in this nondispersive model. Multiplying
	the proper-time difference by the receiver bandwidth gives the
	dimensionless shift
	\begin{equation}
		\begin{split}
			S_{\rm lin}&\equiv c_4\Delta\omega_0 u_L^{-1/3}\mathcal T_{\rm pl}\\
			&=\frac{c_4q^2}{\Lambda^4}\frac{\Delta\omega_0}{4h}
			\left[1-(1+3hL)^{-4/3}\right],\\
			\Delta\omega_R\Delta\tau_{\rm pl}
			&=S_{\rm lin}+O(c_4^2).
		\end{split}
		\label{eq:packet-shift}
	\end{equation}
	In the exact product
	$S=\Delta\omega_0\int_0^L e^{-A}(n_\parallel-1)\dd z$, with
	$n_\parallel=n(z)$, the receiver lapse cancels the redshift of the
	bandwidth. The clock response grows as
	$\mathcal T_{\rm pl}\sim q^2(1+3hL)^{1/3}/(4h\Lambda^4)$, and the
	pulse width carries the same redshift factor. Their ratio therefore
	approaches a finite limit as $hL$ grows at this order.
	
	Since $w_R=\pi/\Delta\omega_R$, the predicted peak separation exceeds
	one width when $|S|>\pi$. Repeated measurements at low noise
	can locate a peak to a fraction of its width, and criteria based on
	the scattering phase use the carrier frequency
	\cite{CarrilloGonzalezEtAl2022,CarrilloGonzalez2024}.

	For geometric optics to describe the pulse within the EFT, every
	frequency in the packet must resolve changes in the background and
	lie below the cutoff. With $\epsilon_X=q^2/\Lambda^4$ and
	$\delta=c_4\epsilon_X$, the reference solution has $A_0'=h/u$,
	$|s_0'/s_0|=3h/u$ and curvature components of order $h^2/u^2$ in an
	orthonormal frame. These scales decrease faster with $u$ than the local
	frequency, which scales as $u^{-1/3}$. Thus it suffices to require
	\begin{equation}
		\begin{gathered}
			\epsilon_X\ll1,\qquad |\delta|\ll1,\qquad
			h\ll\Lambda_{\rm EFT},\\
			\max\{3h,L^{-1}\}\ll
			\omega_-e^{-A(L)}
			\leq\omega_{\rm local}(z)
			\leq\omega_+\ll\Lambda_{\rm EFT}.
		\end{gathered}
		\label{eq:packet-window}
	\end{equation}
	Here we bound the full band using the largest background scale and
	the smallest local frequency. Strict scale separation persists for
	small changes in the coupling. For a fixed emitted band, the receiver
	redshift eventually takes the pulse outside this range as $L$ grows.
	For $hL\gtrsim1$, the condition reads
	$(1+3hL)^{1/3}\ll\omega_-/(3h)$.
	
	The cutoff must also lie below the interaction scales. To check this,
	we expand
	$X_c=\bar X_c-w^a\partial_a\pi-(\nabla\pi)^2/2$ at fixed metric.
	The cubic and quartic derivative interactions are
	\begin{equation}
		\mathcal L_{\rm int}
		=\frac{c_4}{\Lambda^4}(w^a\partial_a\pi)(\nabla\pi)^2
		+\frac{c_4}{4\Lambda^4}\bigl[(\nabla\pi)^2\bigr]^2.
	\end{equation}
	For kinetic coefficients near one, we evaluate these terms at the
	largest reference gradient $q$. Up to factors of order one and loop
	factors, the cubic scale is $[\Lambda^4/(|c_4|q)]^{1/2}$ and the
	quartic scale is $\Lambda/|c_4|^{1/4}$. Both are of order $\Lambda$
	or larger when $|c_4|\sim1$ and $\epsilon_X\ll1$. Additional operators
	or degrees of freedom may lower the cutoff. We use exact shift
	symmetry in the bulk. If other interactions break that symmetry,
	large field excursions also require bounds on the potential and
	field-dependent coefficients.
	
	To locate the received peak more accurately, we need to know how
	propagation changes the amplitude and phase of each frequency in the
	packet. The transfer function gives both across the band. The
	frequency derivative of its phase gives the group delay, which locates
	the peak when the envelope changes little in shape. Reflection,
	resonances or substantial changes in shape can shift the peak further.
	
	Within the quadratic model,
	$E_{\rm nl}=|\Delta\omega_R\Delta\tau_{\rm pl}-S_{\rm lin}|$ measures
	the nonlinear correction. Let $\sigma_{\rm EFT}$ bound changes in
	the group delay and background from omitted operators. We use
	$\sigma_{\rm prop}$ for the effects of finite frequency, reshaping,
	reflection and excitation of other modes, and $\sigma_{\rm app}$ for
	apparatus lags. These bounds have units of receiver proper time.
	Multiplication by the bandwidth gives $E_i=\Delta\omega_R\sigma_i$.
	We count each effect once, including any EFT corrections that enter
	the propagation calculation. An advance exceeds one width if
	\begin{equation}
		-S_{\rm lin}>
		\pi+E_{\rm nl}+E_{\rm EFT}+E_{\rm prop}+E_{\rm app}.
		\label{eq:resolved-peak-condition}
	\end{equation}
	We include numerical integration errors in $E_{\rm nl}$. The other
	terms require bounds for the physical experiment.
	
	A higher power of $X_c$ illustrates how an omitted operator changes the
	timing. Adding $c_6X_c^3/\Lambda^8$ and writing
	$\epsilon(z)=s_0^2/\Lambda^4$ gives the following refractive index
	normal to the planes,
	\begin{equation}
		n_\parallel=1+c_4\epsilon+
		\left(\frac52c_4^2-\frac32c_6\right)\epsilon^2
		+O(\epsilon^3),
		\label{eq:omitted-X3-index}
	\end{equation}
	so the leading $c_6$ term, integrated along the reference path,
	changes the shift by
	\begin{equation}
		\delta S_{X_c^3}=
		-\frac{3c_6\epsilon_X^2\Delta\omega_0}{20h}
		\left(1-u_L^{-10/3}\right).
		\label{eq:omitted-X3-shift}
	\end{equation}
	At this order the common metric response cancels between the two
	signals. Cross terms with $c_4$ carry higher powers of $\epsilon_X$.
	Estimating this timing correction therefore requires a bound on $c_6$.
	
	More generally, let $r(z,\omega)$ be the correction to the difference
	in inverse group speeds after order reduction, including the changes
	in the background due to omitted operators. Suppose
	$|r(z,\omega)|\leq r_{\max}$ throughout the frequency band and the
	region of propagation. Integrating over the reference optical path
	then gives
	\begin{equation}
		E_{\rm EFT,group}\equiv E_{\rm EFT}\leq
		\Delta\omega_0\int_0^L e^{-A_0}\,\dd z\,r_{\max}
		=\frac{\Delta\omega_0}{2h}
		(u_L^{2/3}-1)r_{\max},
		\label{eq:slowness-error-budget}
	\end{equation}
	which bounds the EFT contribution to the group delay. We include
	further EFT corrections to propagation in $E_{\rm prop}$. Power
	counting suggests suppression by $(\omega_+/\Lambda_{\rm EFT})^2$,
	$(h/\Lambda_{\rm EFT})^2$ and powers of $\epsilon_X$. To quantify
	the error, we must count the operators that contribute at each order
	and bound their coefficients.
	
	To bound $E_{\rm prop}$, we would need to solve the coupled
	scalar--metric equations in Fourier space, including terms with
	fewer derivatives, boundary conditions and the EFT corrections
	outside the group-delay estimate. We would subtract the geometric-optics
	phase from the phase of the transfer function. The first frequency
	derivative of this difference gives the correction to the group delay.
	The second gives its variation with frequency. To bound the peak shift
	by $\sigma_{\rm prop}$, we must also include changes in amplitude
	across the band, including reflection or resonances. The principal
	tensor and the local WKB estimate $O[(h/\omega_{\rm local})^2]$
	alone give no bound on that shift. Calibration gives the
	independent apparatus bound $\sigma_{\rm app}$.
	
	To see when the leading advance can exceed one width within the EFT,
	take $c_4<0$, $|c_4|=O(1)$ and a cutoff of order $\Lambda$. For $hL$ in a fixed positive interval
	of order one, the bracket in Eq.~\eqref{eq:packet-shift} is positive
	and of order one. Using $h=q/(\sqrt6\mpl)$, we impose
	\begin{equation}
		\epsilon_X\ll1,\qquad
		\frac{\Lambda/\mpl}{|c_4|\sqrt{\epsilon_X}}
		\ll\frac{\Delta\omega_0}{\Lambda}
		\ll\frac{\omega_0}{\Lambda}\ll1.
		\label{eq:packet-example}
	\end{equation}
	The hierarchy admits a frequency band when
	$\Lambda/\mpl\ll|c_4|\sqrt{\epsilon_X}$. The leading shift and
	background scale then satisfy
	\begin{equation}
		|S_{\rm lin}|\sim
		|c_4|\sqrt{\epsilon_X}\frac{\mpl}{\Lambda}
		\frac{\Delta\omega_0}{\Lambda}\gg1,
		\qquad
		\frac{h}{\Lambda}
		=\frac{\sqrt{\epsilon_X}}{\sqrt6}\frac{\Lambda}{\mpl}
		\ll\frac{\Delta\omega_0}{\Lambda}.
		\label{eq:packet-example-results}
	\end{equation}
	Here $\sim$ omits only the factor $\sqrt6(1-u_L^{-4/3})/4$. For
	$|\delta|\ll1$, the lower bandwidth scale exceeds $h$. With a
	redshift of order one, this gives Eq.~\eqref{eq:packet-window} within
	the interaction scales estimated above. We also require the boundary
	and its support to introduce no additional degrees of freedom below
	the cutoff.
	
	We can also estimate the corrections to the leading shift. At fixed
	$hL$, Eq.~\eqref{eq:kess-planar-background-response} gives
	$A=A_0+O(\delta)$ and $s=s_0[1+O(\delta)]$. Expanding
	$n_\parallel-1=x+O(x^2)$ in the travel-time integral gives a leading
	term of order $\delta\Delta\omega_0/h$ and a correction of order
	$\delta^2\Delta\omega_0/h$. The relative error is therefore
	$E_{\rm nl}/|S_{\rm lin}|=O(|\delta|)$. To bound this error at
	finite coupling, we must evaluate the full integral. For the $X_c^3$
	operator and the error in the group delay, the estimates give
	\begin{equation}
		\begin{aligned}
			\frac{|\delta S_{X_c^3}|}{|S_{\rm lin}|}
			&=\frac35\left|\frac{c_6}{c_4}\right|\epsilon_X
			\frac{1-u_L^{-10/3}}{1-u_L^{-4/3}}
			\leq\frac32\left|\frac{c_6}{c_4}\right|\epsilon_X,\\
			\frac{E_{\rm EFT}}{|S_{\rm lin}|}
			&\leq\frac{2r_{\max}}{|c_4|\epsilon_X}
			\frac{u_L^{4/3}}{1+u_L^{2/3}}.
		\end{aligned}
	\end{equation}
	To obtain the first inequality, we express the numerator and denominator
	of the ratio of differences as integrals from $1$ to $u_L$. The
	extra factor $u^{-2}\leq1$ in the numerator bounds the ratio by
	$5/2$. In the second inequality the final factor is of order one for
	fixed $hL$. Thus $r_{\max}\ll|c_4|\epsilon_X$ suppresses the group-delay
	error relative to the leading shift. This controls the group-delay
	term in Eq.~\eqref{eq:resolved-peak-condition}.
	
	This frequency range permits a leading advance larger than one pulse
	width. The gravitational bound in the next section gives the scales at
	which scattering restricts the advance to less than one width. To
	compare either estimate with a received peak, we also need the
	propagation and apparatus errors in Eq.~\eqref{eq:resolved-peak-condition}.
	Within the planar region, both modes share a time function that
	excludes closed signal paths even when the scalar peak advances.
	The ultraviolet theory determines the front velocity. Extending the
	comparison to an asymptotic receiver requires the global geometry
	\cite{BabichevEtAl2008,BucciottiEtAl2026,HollowoodShore2008}. We next examine the
	scattering bound and its relation to quantum microcausality.
	
	\section{Quantum consistency}
	\label{sec:quantum-consistency}
	
	In the plane-symmetric solution, a negative quartic coupling can advance
	the scalar by more than one pulse width at leading order while its
	kinetic and gradient energies remain positive. Scattering amplitudes give
	an independent bound on the coupling and hence on the advance. A second
	question concerns the response to a local quantum source. We discuss how
	to determine whether such a response can extend outside the matter cone.
	
	\subsection{Bounds from scattering}
	\label{sec:amplitude-bounds}
	
	To obtain the scattering amplitude, we decouple gravity and expand
	Eq.~\eqref{eq:canonical-quartic} about a constant scalar in Minkowski
	spacetime. Each of the three pairings of momenta occurs eight times in
	the four-point vertex. For massless incoming momenta we use the
	Mandelstam variables $s=-(p_1+p_2)^2$, $t=-(p_1+p_3)^2$ and
	$u=-(p_1+p_4)^2$. The forward limit has zero momentum transfer
	($t=0$), so $s+t+u=0$ gives $u=-s$. At tree level we obtain
	\begin{equation}
		\mathcal M_{\rm tree}(s,t,u)
		=\frac{c_4}{2\Lambda^4}(s^2+t^2+u^2),
		\qquad
		\partial_s^2\mathcal M_{\rm tree}(s,0)=\frac{2c_4}{\Lambda^4}.
		\label{eq:quartic-scattering-amplitude}
	\end{equation}
	Each partial wave that contributes to the amplitude scales as
	$c_4s^2/\Lambda^4$. At a given energy, perturbative unitarity therefore
	bounds the magnitude of $c_4$ for either sign and gives the interaction
	scale in Section~\ref{sec:interaction-scales}.
	
	A dispersion relation for forward scattering can also fix the sign of the
	quartic interaction. For a Lorentz-invariant vacuum, unitarity,
	analyticity, crossing symmetry and a bound on the growth of the amplitude
	at high energy give $c_4\geq0$ at leading order
	\cite{AdamsEtAl2006,deRhamEtAl2017}. Since the scalar is massless, we
	introduce an infrared regulator and subtract the contributions from light
	states when matching to the EFT~\cite{deRhamMelvilleTolley2018}. These conditions on the ultraviolet (UV)
	completion restrict the sign of $c_4$ even though the classical solution
	in Section~\ref{sec:resolution} has positive kinetic and gradient
	energies for negative $c_4$ and admits a common time function.
	Equation~\eqref{eq:same-clock-response} shows that $c_4\geq0$ gives a
	nonnegative scalar delay relative to light at first order. On the
	plane-symmetric solution this implies $-S_{\rm lin}\leq0$ in
	Eq.~\eqref{eq:packet-shift}.
	
	At finite $\mpl$, graviton exchange introduces a pole proportional to
	$s^2/t$. After we subtract the pole, the finite part of the dispersion
	relation still depends on the high-energy amplitude~\cite{NoumiTokuda2023}. To estimate its
	contribution, we assume Regge behaviour, negligible graviton loops and
	$|\mathcal M(s,t)|/s^2\to0$ as $|s|\to\infty$ in the complex $s$
	plane at fixed $t<0$, as in Eqs.~(3.33)--(3.37) of
	Ref.~\cite{TokudaEtAl2020}. The resulting estimate allows a negative
	quartic coupling in the range
	\begin{equation}
		-\frac{C}{\mpl^2M_{\rm R}^2}
		\leq\frac{c_4}{\Lambda^4}<0,\qquad C>0.
		\label{eq:gravity-negativity-window}
	\end{equation}
	Here $M_{\rm R}=1/\sqrt{\alpha'}$ sets the Regge scale. We take $C=O(1)$
	when the normalisation and the Regge amplitude give no large factor.
	Other operators and loops can also contribute at the matching scale. The
	bound applies to $c_4$ when matching isolates the quartic interaction
	after we subtract the graviton pole and the contributions from light
	states. In that case the inequality gives a necessary condition for the
	assumed UV completion.
	
	To find the largest scalar advance that this bound permits, we use the
	fact that the bracket in Eq.~\eqref{eq:packet-shift} lies between zero
	and one for every $L>0$. Inserting the largest allowed magnitude of $c_4$
	from Eq.~\eqref{eq:gravity-negativity-window} and using
	Eq.~\eqref{eq:kess-planar-seed} gives
	\begin{equation}
		\begin{aligned}
			|S_{\rm lin}|
			&\leq\frac{Cq^2\Delta\omega_0}{4h\mpl^2M_{\rm R}^2}
			=\frac{\sqrt6 C}{4}\frac{q\Delta\omega_0}{\mpl M_{\rm R}^2}\\
			&=\frac{\sqrt6 C}{4}
			\frac{q}{\Lambda^2}\frac{\Delta\omega_0}{\Lambda}
			\frac{\Lambda}{\mpl}\left(\frac{\Lambda}{M_{\rm R}}\right)^2.
		\end{aligned}
		\label{eq:gravity-window-clock-bound}
	\end{equation}
	For $q\ll\Lambda^2$, $\Delta\omega_0\ll\Lambda$, $\Lambda\ll\mpl$,
	$M_{\rm R}\gtrsim\Lambda$ and $C=O(1)$, the product on the right is much
	smaller than one. The pulse-width criterion requires $-S_{\rm lin}>\pi$
	even before we include the timing errors in
	Eq.~\eqref{eq:resolved-peak-condition}. The bound therefore limits the
	leading quartic advance to much less than one width. A receiver's
	sensitivity to a smaller shift depends on how it measures the pulse.
	Section~\ref{sec:resolution} gives the propagation distances compatible
	with the frequency band and the error bounds needed when other operators
	contribute appreciably.
	
	A gravitational EFT can therefore admit advances too small to resolve
	within its frequency range \cite{deRhamTolley2020}. Infrared causality
	tests on externally sourced scalar backgrounds compare the advance with
	the inverse carrier frequency \cite{CarrilloGonzalezEtAl2022}. The
	envelope width in our experiment depends on the bandwidth. Using the
	carrier frequency $\omega_0\ll\Lambda$ in place of $\Delta\omega_0$ in
	Eq.~\eqref{eq:gravity-window-clock-bound} gives an advance much shorter
	than one carrier timescale as well. The scattering bound uses asymptotic
	states in Minkowski spacetime.
	
	\subsection{Quantum microcausality}
	\label{sec:microcausality}
	
	Quantum microcausality limits where a local source can produce a
	response. Two local bosonic observables must commute at spacelike
	separation,
	\begin{equation}
		[\widehat{\mathcal O}_1(x),\widehat{\mathcal O}_2(y)]=0
		\qquad\text{for spacelike-separated }x,y,
		\label{eq:microcausality}
	\end{equation}
	where the matter cone defines spacelike separation for our comparison
	between scalar and matter propagation. Microcausality requires this
	operator equation to hold in every state. Equivalently, the retarded
	correlator must vanish outside the cone in every state.
	In a homogeneous state that breaks Lorentz invariance, the support of
	the commutator constrains the analyticity and growth of the low-energy
	correlators as functions of complex momentum. The propagation speeds,
	weights and decay rates of the modes all enter this test
	\cite{HuiEtAl2025,CreminelliEtAl2026}.
	
	In the plane-symmetric solution, both the scalar and the metric vary
	with $z$ over a finite region. Applying the momentum-space test would require us to account
	for this variation and the boundaries of the experiment. In position
	space, we could quantise the physical perturbations, impose the
	canonical commutators and calculate the retarded Green function with
	the boundary conditions of the experiment. For interacting fields we
	would also need to specify the state and the renormalisation
	prescription; for example, for photons in curved spacetime, the optical metric and the photon commutator have been used to test causality in two black-hole geometries \cite{DebDesaiGhosh2026}. Metric fluctuations must remain small enough for the
	background cone to define spacelike separation \cite{HuiEtAl2025}.
	The Green function would then tell us where a local source can
	produce a response in that state.
	
	\section{Conclusions}
	\label{sec:discussion}\label{sec:conclusion}
	
	We used the gravitational index theorem to determine when a signal can reach
	the receiver earlier along another path. We vary a null geodesic in
	a transverse direction while keeping both endpoints fixed. If the
	displaced paths stay inside the propagation region and the index form
	is negative, the geodesic has a conjugate point before reception.
	Another path can then reach the receiver earlier. Summing over the
	transverse directions gives the sufficient condition on Ricci curvature
	in Section~\ref{sec:conjugate-criteria}. Terms of opposite signs can
	cancel in the sum, so an individual direction may reveal focusing that
	the sum misses. Establishing which signal arrives first still requires
	us to compare the available paths. An EFT interaction can change the
	propagation metric, the geodesic and its affine interval. We derived
	how each change enters the focusing condition at first order. If the
	signal must arrive first along this path, we can exclude coefficients
	for which the calculated focusing functional is positive by more than
	the estimated error.
	
	In the Van Stockum cylinder, the rotating dust gives $R_{ab}k^ak^b>0$ along every null geodesic through its interior. Light
	returns to the central clock earlier than in flat spacetime at equal
	radial rod length. For $0\leq aR\leq1/2$, the round trip gives the
	earliest return in the full matched spacetime. For $1/2<aR<1$, the
	exterior contains closed timelike curves, and the proof of earliest
	return applies to signals that stay inside the dust
	(Section~\ref{sec:vs-time}). In the spherical example, a Jacobi field
	locates a conjugate point on a circular timelike geodesic even as the
	radar advance in a separate experiment approaches zero. At fixed duration
	the test based on the Ricci trace requires a finite positive advance to
	detect focusing.
	
	In quadratic $k$-essence the scalar and light share a propagation cone at
	zero quartic coupling. Suppose they follow the same isolated path of
	earliest arrival there and each path continues to give earliest reception
	as the coupling varies. Gravitational backreaction and the motion of the
	apparatus then make equal contributions to their arrival times at first
	order. Subtracting the two readings on one receiver's clock leaves an
	integral of the squared scalar derivative along the common path. The
	exact plane-symmetric solution of the coupled Einstein--scalar equations
	confirms this result. The scalar has positive kinetic and gradient
	energies for either sign of a sufficiently small quartic coupling. For
	negative coupling it travels faster than light along the scalar gradient
	and arrives earlier, while both modes still admit a common time function.
	
	When the scalar current vanishes, the scalar profile can determine
	whether closed timelike curves are possible. A smooth, single-valued scalar with a
	timelike gradient defines a time function and rules out closed causal
	curves throughout its domain. For a spacelike gradient, the root of the
	current equation admits a rotating solution whose reference metric
	already contains closed timelike curves. The scalar principal tensor
	degenerates on this root. To constrain the coupling using scalar
	propagation, we need a branch with a nondegenerate principal tensor
	and healthy perturbations.
	
	With gravity decoupled, forward scattering requires $c_4\geq0$. At
	first order the scalar then arrives at the same time as light or
	later. When we include gravity, the bound depends on the Regge
	behaviour of the amplitude and on whether the matching isolates the
	quartic interaction. For $C=O(1)$ and $\Lambda\ll\mpl$, the leading
	advance is much smaller than one pulse width when $M_{\rm R}\gtrsim\Lambda$,
	$q\ll\Lambda^2$ and $\Delta\omega_0\ll\Lambda$.
	
	\section*{Acknowledgements}
	B.H.L. was supported by the National Research Foundation of Korea (NRF) grants RS-2020-NR049598 and RS-2026-25473640, and the Overseas Visiting Fellow Program of Shanghai University. N.A.N. was supported by the Institute for Basic Science under project code IBS-R018-D3 and acknowledges support from PSL/Observatoire de Paris. B.H.L. thanks the Asia Pacific Center for Theoretical Physics, Korea, for hospitality during the visit in which part of this project was carried out. S.T. thanks CQUeST for support during this work. OpenAI ChatGPT 6 Astra assisted with literature search and cross checks of some analytical derivations. All results have been independently verified by the authors who take full responsibility for the scientific content of the manuscript.

	\appendix
	\section{Derivation of the focusing tests}
	\label{app:index}
	
	The tests in Section~\ref{sec:conjugate-criteria} use the Ricci
	curvature along a geodesic. To see how it enters the index form, we
	sum over displacements transverse to the motion. For a null tangent
	\(k\), we parallel transport a second null vector \(\ell\) along the
	geodesic, with \(k\cdot\ell=-1\). The directions orthogonal to both
	vectors form the screen. For a unit timelike tangent \(u\), the
	transverse directions span its rest space. In each case a parallel
	orthonormal basis \(E_A\) gives the corresponding projector,
	\begin{equation}
		\sum_A E_A^a E_A^c=
		\begin{cases}
			G^{ac}+k^a\ell^c+\ell^a k^c,&\text{null},\\
			G^{ac}+u^a u^c,&\text{timelike}.
		\end{cases}
		\label{eq:index-transverse-projectors}
	\end{equation}
	When we contract the projector with the tidal tensor, antisymmetry of
	the curvature tensor makes every term containing the tangent vanish.
	The tidal trace therefore equals \(R_{ab}v^av^b\), as in
	Eq.~\eqref{eq:index-tidal-matrix}. Substituting \(V=fE_A\) into
	Eq.~\eqref{eq:index-form-definition} and summing over transverse
	directions gives
	\begin{equation}
		\sum_{A=1}^{D-2}I_\gamma[fE_A,fE_A]=-\mathcal F^{(n)}_{\gamma,f}, \qquad
		\sum_{A=1}^{D-1}I_\Gamma[fE_A,fE_A]=-\mathcal F^{(t)}_{\Gamma,f}.
		\label{eq:timelike-index-trace}
	\end{equation}

	For these tests we need profiles that vanish at both endpoints.
	Functions in \(H^1\) that agree almost everywhere represent the same
	profile in Eq.~\eqref{eq:trial-profile-space}. On a finite interval,
	each profile has a unique continuous representative, so its endpoint
	values have a definite meaning.
	The Poincar\'e inequality makes \(\|f\|_0\) equivalent to the usual
	\(H^1\) norm on \(H_0^1\), so this space is complete. For
	\(L=s_2-s_1>0\), its profiles have the expansion
	\begin{equation}
		f(s)=\sum_{n=1}^{\infty}a_n
		\sin\!\left[\frac{n\pi(s-s_1)}{L}\right],\qquad
		\sum_{n=1}^{\infty}n^2a_n^2<\infty.
		\label{eq:trial-profile-expansion}
	\end{equation}
	The sine modes vanish at both endpoints, and their finite sums
	approximate every profile in \(H_0^1\) in this norm. If the curvature is
	continuous, the index form is continuous in the same norm and extends
	from smooth transverse fields to \(H_0^1\) fields. Curvature that varies
	along the geodesic can couple different modes, so a superposition can
	satisfy the test even when the modes fail individually. The trace and
	directional tests each require their own optimisation.

	To identify the profile that contributes least to the derivative term
	at fixed \(\int |f|^2\,\dd s\), we use the expansion in
	Eq.~\eqref{eq:trial-profile-expansion}. Orthogonality removes the terms
	that mix different modes in both integrals, giving
	\[
	\frac{\int_{s_1}^{s_2}|f'|^2\,\dd s}
	{\int_{s_1}^{s_2}|f|^2\,\dd s}
	=\frac{\pi^2}{L^2}\frac{\sum_{n\geq1}n^2a_n^2}
	{\sum_{n\geq1}a_n^2}
	\geq\frac{\pi^2}{L^2}.
	\]
	For a nonzero profile, only a multiple of the first sine attains
	equality. This mode therefore gives the bounds in
	Eqs.~\eqref{eq:null-sine}--\eqref{eq:time-sine}.
	
	To relate the index test to the optical evolution, consider a regular
	null congruence with zero twist. Multiplying Eq.~\eqref{eq:null-ray}
	by \(f^2\), integrating by parts and completing the square gives
	\begin{equation}
		\begin{split}
			\mathcal F^{(n)}_{\gamma,f}
			={}&-[f^2\theta]_{\lambda_1}^{\lambda_2}
			-\int\left(\frac{f\theta}{\sqrt{D-2}}
			-\sqrt{D-2}\,f'\right)^2\dd\lambda
			-\int f^2\sigma^2\dd\lambda.
		\end{split}
		\label{eq:null-weighted-identity}
	\end{equation}
	When the expansion stays finite, a profile that vanishes at the endpoints
	removes the boundary term. Both remaining integrals are then
	nonpositive. A nonzero twist adds \(+\int f^2\omega^2\dd\lambda\). For a
	timelike congruence, we apply the same steps to
	Eq.~\eqref{eq:timelike-ray} and obtain
	\begin{equation}
		\begin{split}
			\mathcal F^{(t)}_{\Gamma,f}
			={}-[f^2\Theta]_{\tau_1}^{\tau_2}
			&-\int\left(\frac{f\Theta}{\sqrt{D-1}}
			-\sqrt{D-1}\,\dot f\right)^2\dd\tau\\
			&-\int f^2\Sigma^2\dd\tau
			+\int f^2\left(\Omega^2+\nabla_aA^a\right)\dd\tau.
		\end{split}
		\label{eq:timelike-weighted-identity}
	\end{equation}
	The square and the shear both contribute with a minus sign. Vorticity
	contributes with a plus sign, and the divergence of the acceleration can
	have either sign. If the expansion diverges at an endpoint, we can
	still drop the boundary term there provided \(f^2\theta\to0\) for
	the null congruence or \(f^2\Theta\to0\) for the timelike congruence.
	The index form itself also applies across caustics. For a periodic
	orbit with \(f=1\), the
	boundary terms cancel when the expansion returns to its initial value
	after one period. The divergence of the acceleration depends on how the
	flow varies near the orbit, even if the acceleration itself vanishes on
	it.
	
	\section{The matched cylinder}
	\label{app:vs}
For the cylinder in Sections~\ref{sec:vanstockum} and \ref{sec:vs-time},
we give the action for the dust, determine where closed causal curves
can occur, match the metric at the surface and calculate the travel
time along the null geodesics. To extend these results to further EFT
interactions, we would need the corrected Einstein--dust solution.

The Van Stockum cylinder contains pressureless dust. Each particle
follows a geodesic, and neighbouring particles form a rotating flow.
To describe this rotation we use the Brown--Kucha\v{r} dust action
\cite{BrownKuchar1995},
\begin{equation}
 \begin{aligned}
 S_{\rm VS}
 ={}&
 \frac{1}{16\pi G}\int\dd^4x\,\sqrt{-g}\,R
 -\frac12\int\dd^4x\,\sqrt{-g}\,\varrho
 \left(g^{ab}U_aU_b+1\right),
 \\
 U_a={}&-\nabla_aT+W_A\nabla_aZ^A .
 \end{aligned}
\label{eq:vs-action}
\end{equation}
Here \(\varrho\) is the rest-mass density, \(T\) measures proper time
along each dust worldline, and the comoving fields \(Z^A\) label the
particles. The terms proportional to \(W_A\) allow the dust to rotate.
Varying the action gives
\begin{equation}
 U^aU_a=-1,
 \qquad
 \nabla_a(\varrho U^a)=0,
 \qquad
 U^a\nabla_aZ^A=U^a\nabla_aW_A=0,
 \qquad
 T_{ab}^{\rm dust}=\varrho U_aU_b,
\label{eq:vs-dust-eom}
\end{equation}
together with the geodesic equation for the dust. A single velocity
potential \(U_a=-\nabla_aT\) gives a flow with zero vorticity. For
the rotating solution, we use particle labels that remain regular
on the axis. With \(x=r\cos\phi\) and \(y=r\sin\phi\), we set
\begin{equation}
 T=t,
 \qquad
 (Z^1,Z^2,Z^3)=(x,y,z),
 \qquad
 (W_1,W_2,W_3)=(-ay,ax,0),
\label{eq:vs-dust-potentials}
\end{equation}
which gives
\begin{equation}
\begin{gathered}
 U_a\dd x^a
 =-\dd t+a(x\,\dd y-y\,\dd x)
 =-\dd t+ar^2\dd\phi
 =u_a\dd x^a,
 \\
 \mathrm dU
 =2a\,\dd x\wedge\dd y
 =2ar\,\dd r\wedge\dd\phi\neq0,
 \qquad
 \varrho=\rho(r).
\end{gathered}
\label{eq:vs-action-solution}
\end{equation}
These potentials reproduce the dust velocity and its vorticity.
Together with the metric and density in
Eqs.~\eqref{eq:vsmetric}--\eqref{eq:vs-components}, they solve the
field equations obtained from the action in Eq.~\eqref{eq:vs-action}.

The dust potentials introduce no independent gravitational scalar. To
obtain this solution from Eq.~\eqref{eq:general-eft-action}, we use
the dust matter action and set \(\phi=\phi_0\),
\(V(\phi_0)=V'(\phi_0)=0\) and \(c_i=0\).
Section~\ref{sec:kessence} treats a dynamical scalar. Matching at
\(r=R\) fixes the outer radius of the dust, which still extends
indefinitely along \(z\) \cite{vanStockum1937,CostaEtAl2021}.
We can make the source spatially compact by identifying
\begin{equation}
 z\sim z+L_z
\label{eq:zquotient}
\end{equation}
since \(\partial_z\) is a spacelike Killing field. This makes the axial
direction periodic and preserves the local solution without introducing
endcaps. At fixed time, the dust occupies \(D^2\times S_z^1\) and its
boundary is a torus. The matching surface has topology
\(\mathbb R\times T^2\) and extends indefinitely in time. To obtain
a compact set for the Gao--Wald theorem, we also restrict the time
interval. One such set is
\begin{equation}
 K_{[t_1,t_2]}
 =
 \{t_1\leq t\leq t_2,\ 0\leq r\leq R,\
 \phi\in S^1,\ z\in S^1_{L_z}\}.
\label{eq:compact-K}
\end{equation}

The determinant of the \((t,\phi)\) block is \(-r^2\), so
Eq.~\eqref{eq:vs-components} gives \(g^{tt}=-(1-a^2r^2)\).  Thus
\(\nabla_a t\) is timelike throughout the dust interior when
\begin{equation}
 aR<1
\label{eq:interior-safe}
\end{equation}
Since \(t\) increases along every future-directed causal curve in the
interior, no such curve can close there. Making \(z\) periodic
preserves this time function. A curve that winds around \(\phi\) and
\(z\) has tangent \(X=n\partial_\phi+(mL_z/2\pi)\partial_z\) for
integers \(m,n\), with squared norm
\begin{equation}
 X^2
 =
 n^2r^2(1-a^2r^2)
 +\left(\frac{mL_z}{2\pi}\right)^2e^{-a^2r^2}.
\label{eq:winding}
\end{equation}
Winding around \(z\) adds a positive term whenever \(m\ne0\).
In the matched vacuum exterior, the critical rotation for the Lewis
solution is
\begin{equation}
aR=\frac12.
\label{eq:exterior-critical}
\end{equation}
Above this threshold, Eq.~\eqref{eq:first-zero} gives the first
exterior radius where \(g_{\phi\phi}=0\). The condition \(aR<1\)
applies inside the dust. Extending the interior metric to \(r=1/a\)
makes the azimuthal circle null. The radial component of its
acceleration is
\begin{equation}
 \left(\nabla_{\partial_\phi}\partial_\phi\right)^r
 =
 -\frac12g^{rr}\partial_rg_{\phi\phi}
 =
 \frac ea\neq0.
\label{eq:closed-null-acc}
\end{equation}
The null circle thus has nonzero acceleration. The cylinder at this
radius is timelike since \(g^{rr}>0\), and the circle cannot
generate a null horizon.

To evaluate the curvature term in the optical equation, we use the
trace of the dust stress tensor, \(-\rho\). Einstein's equations give
\begin{equation}
 R_{ab}
 =
 8\pi G\rho
 \left(u_au_b+\frac12g_{ab}\right).
\label{eq:vs-Rab-appendix}
\end{equation}
Where \(ar>1\) in the extended interior, a unit tangent to
the timelike azimuthal circle and its proper-time period are
\begin{equation}
 U^a=\frac{(\partial_\phi)^a}{r\sqrt{a^2r^2-1}},
 \qquad
 T_{\rm loop}=2\pi r\sqrt{a^2r^2-1}.
\label{eq:Ucircle}
\end{equation}
For \(a>0\), the dust velocity \(u=\partial_t\) is future-directed
and the tangent \(U\) is past-directed. Reversing its sign gives
the future-directed loop and leaves the following optical quantities
unchanged. With \(s=a^2r^2>1\), we have \((u\cdot U)^2=s/(s-1)\).
The normalised Killing flow has zero expansion and shear. Direct
differentiation gives
\begin{align}
 \frac{R_{ab}U^aU^b}{2a^2e^s}
 =\frac{s+1}{s-1},\qquad
 \frac{\Omega_{ab}\Omega^{ab}}{2a^2e^s}
 =\frac{s^2}{(s-1)^2},\qquad
 \frac{\nabla_aA^a}{2a^2e^s}
 =-\frac{1}{(s-1)^2}.
\label{eq:circle-budget}
\end{align}
In the stationary relation \(R_{UU}=\Omega^2+\nabla\cdot A\), rotation
gives a positive contribution and the divergence of the acceleration
is negative. The index form along a geodesic contains no acceleration
term. As \(s\to1^+\), the circle approaches a null
orbit. Normalising its tangent to unit length makes these quantities
diverge, even though the curvature remains finite at \(ar=1\).

A null geodesic in the dust interior has conserved energy \(E=-u\cdot k\).
For a path with \(r\geq r_{\min}\), substituting the lower bound from
Eq.~\eqref{eq:Rkk-vs} in the focusing test with a sine profile gives
\begin{equation}
 \mathcal F^{(n)}_{\gamma,f}
 \geq2a^2E^2e^{a^2r_{\min}^2}L_\lambda
 -\frac{\pi^2}{L_\lambda}.
\end{equation}
If the right-hand side is positive, Eq.~\eqref{eq:vs-focus} places a
conjugate point before reception. Rescaling the affine parameter by a
positive constant leaves \(EL_\lambda\) unchanged, so this condition
is independent of the normalisation of the null tangent.

On the axis, a future-directed null signal that travels \(N\geq1\)
times around the periodic \(z\) direction has \(EL_\lambda=NL_z\).
It returns to the same dust observer after \(\Delta t=NL_z>0\).
The observer's timelike worldline joins emission to reception, so
\(q\in I^+(p)\) and an earlier arrival is possible for any such path.
If \(aNL_z>\pi/\sqrt2\), the path also has a conjugate point before
the signal returns.

	A radar signal crosses the surface of the dust if the transponder lies
	outside the cylinder. To extend the clock comparison of
	Section~\ref{sec:vs-time} to that case, we match the dust solution
	of Section~\ref{sec:vanstockum} to the vacuum exterior and integrate
	the travel time through both regions.
	We write both metrics in the same cylindrical coordinates,
	\begin{equation}
		ds^2=-F(r)\dd t^2+2K(r)\dd t\,\dd\phi
		+L(r)\dd\phi^2+H(r)(\dd r^2+\dd z^2).
		\label{eq:cylinder-general-main}
	\end{equation}
	We use \(\mathcal D=FL+K^2\). In the dust interior, the metric
	functions are
	\begin{equation}
		F_-=1,\quad K_-=ar^2,\quad
		L_-=r^2(1-a^2r^2),\quad H_-=e^{-a^2r^2}.
		\label{eq:vs-interior-functions}
	\end{equation}
	To match the two regions, we use coordinates \((t,\phi,z)\) on the
	boundary \(\Sigma_R\) and orient the normal
	\(n^a=H^{-1/2}(\partial_r)^a\) towards increasing radius on both
	sides. The induced metric and extrinsic curvature are then
	\begin{equation}
		h_{ij}=g_{ij}|_R,\qquad
		K_{ij}=\frac1{2\sqrt H}\partial_rg_{ij}|_R.
		\label{eq:israel-data}
	\end{equation}
	For a match without surface stress, the induced metric and extrinsic
	curvature must agree across the boundary \cite{Israel1966}. Writing
	brackets for the exterior value minus the interior value, we express
	the junction conditions and surface stress tensor as
	\begin{align}
		[h_{ij}]_{\Sigma_R}=0,\qquad
		[K_{ij}]_{\Sigma_R}=0, \qquad
		S_{ij}=-\frac1{8\pi G}
		\left([K_{ij}]-h_{ij}[\mathfrak K]\right)=0.
	\end{align}
	The volume density can jump at the boundary while both conditions hold.
	
	For \(0<x=aR<1/2\), we parametrise the exterior by
	\begin{equation}
		q=\sqrt{1-4x^2}=\tanh\eta,\qquad
		\vartheta=q\log(r/R).
		\label{eq:vs-low-parameters}
	\end{equation}
	The exterior in this range belongs to the Lewis vacuum solutions
	\cite{Lewis1932,Tipler1974}. Its metric functions are
	\begin{align}
		F_+&=\frac rR\frac{\sinh(\eta-\vartheta)}{\sinh\eta},&
		K_+&=r\frac{\sinh(\eta+\vartheta)}{\sinh(2\eta)},
		\nonumber\\
		L_+&=Rr\frac{\sinh(3\eta+\vartheta)}
		{2\sinh(2\eta)\cosh\eta},&
		H_+&=e^{-x^2}(r/R)^{-2x^2}.
		\label{eq:vs-low-exterior-main}
	\end{align}
	Inverting the \((t,\phi)\) block gives the squared norm of the gradient
	of \(t\),
	\begin{equation}
		F_+L_++K_+^2=r^2,\qquad
		g^{tt}=-\frac{L_+}{r^2}<0\quad(r\geq R).
		\label{eq:vs-exterior-determinant}
	\end{equation}
	Since \(L_+>0\) at every finite exterior radius, the gradient of \(t\)
	stays timelike even where \(F_+<0\). To check the junction conditions, we
	evaluate the exterior metric functions at the dust boundary and find
	\begin{equation}
		\begin{array}{c|cccc}
			&F&K&L&H\\ \hline
			r=R&1&aR^2&R^2(1-a^2R^2)&e^{-a^2R^2}
		\end{array}
		\label{eq:vs-matching-values-main}
	\end{equation}
	Their radial derivatives are
	\begin{equation}
		\begin{array}{c|cccc}
			&F'&K'&L'&H'\\ \hline
			r=R&0&2aR&2R(1-2a^2R^2)&-2a^2R e^{-a^2R^2}.
		\end{array}
		\label{eq:vs-matching-derivatives}
	\end{equation}
	The functions and their derivatives agree with the interior values,
	which verifies the junction conditions. At \(a=0\), the functions
	\((F,K,L,H)=(1,0,r^2,1)\) recover flat spacetime.
	
	At critical rotation, \(x=1/2\), both \(q\) and \(\eta\) approach
	zero. Taking this limit in Eq.~\eqref{eq:vs-low-exterior-main}
	at fixed \(v=\log(r/R)\) gives
	\begin{equation}
		F_+=\frac rR(1-v),\quad
		K_+=\frac r2(1+v),\quad
		L_+=\frac{Rr}{4}(3+v),\quad
		H_+=e^{-1/4}(r/R)^{-1/2}.
		\label{eq:vs-critical-exterior}
	\end{equation}
	The relations \(L_+>0\) and \(\mathcal D=r^2\) again imply that
	\(t\) has a timelike gradient. The metric functions and their radial
	derivatives still agree at the boundary, so
	Eq.~\eqref{eq:vs-causal-bound} also holds at critical rotation.
	
	For \(1/2<x<1\), we set \(q=\sqrt{4x^2-1}\), \(\beta=\arctan q\) and
	\(\vartheta=q\log(r/R)\). The exterior functions then take the
	trigonometric form
	\begin{align}
		F_+&=\frac rR\frac{\sin(\beta-\vartheta)}{\sin\beta},&
		K_+&=r\frac{\sin(\beta+\vartheta)}{\sin(2\beta)},
		\nonumber\\
		L_+&=Rr\frac{\sin(3\beta+\vartheta)}
		{2\sin(2\beta)\cos\beta},&
		H_+&=e^{-x^2}(r/R)^{-2x^2}.
		\label{eq:vs-high-exterior}
	\end{align}
	The determinant still gives \(\mathcal D=r^2\), and the metric satisfies
	the same junction conditions. Since \(0<3\beta<\pi\), \(L_+\) first
	vanishes in the exterior at \(\vartheta=\pi-3\beta\). The corresponding
	radius in Eq.~\eqref{eq:first-zero} diverges as \(x\to1/2^+\) and
	approaches \(R\) as \(x\to1^-\). Section~\ref{sec:vanstockum} explains
	how the change in sign of \(L_+\) beyond this radius allows closed
	timelike curves.

	The metric depends only on \(r\), so each leg of the radar signal has
	conserved energy \(E=-p_t\), angular momentum \(p_\phi\) and axial
	momentum \(p_z\). Both momenta vanish for the paths in the radar
	experiment. Inverting the metric and imposing
	the null condition then gives
	\begin{equation}
		\dot t=\frac{EL}{\mathcal D},\qquad
		\dot\phi=-\frac{EK}{\mathcal D},\qquad
		\dot z=0,\qquad
		\dot r^{\,2}=\frac{E^2L}{H\mathcal D}.
		\label{eq:cylinder-first-integrals}
	\end{equation}
	A dot denotes differentiation with respect to the affine parameter. For
	\(E>0\) and \(L>0\), the signal follows a future-directed null geodesic
	that attains the lower bound in Eq.~\eqref{eq:vs-causal-bound}. On each
	leg where \(r\) changes monotonically and \(\dot r\ne0\), we divide by
	the radial speed and obtain
	\begin{equation}
		\dd t=\sqrt{\frac{HL}{\mathcal D}}|\dd r|,\qquad
		\dd\phi=-\frac{K\sqrt H}{\sqrt{\mathcal D L}}|\dd r|.
		\label{eq:vs-radar-quadrature}
	\end{equation}
	For a geodesic at constant radius, \(\dot r=0\) and we use the radial
	equation directly.
	
	In the dust, Eq.~\eqref{eq:cylinder-first-integrals} reduces to
	\begin{equation}
		\dot t=E(1-a^2r^2),\qquad \dot\phi=-aE,\qquad
		\dot r^{\,2}=E^2e^{a^2r^2}(1-a^2r^2).
		\label{eq:vs-radar-first}
	\end{equation}
	The outgoing signal changes azimuth as it crosses the dust. Integrating
	\(\dot\phi/\dot r\) gives its angular displacement at the surface,
	\begin{equation}
		\Phi_{\rm in}(R)=-\int_0^R
		\frac{a e^{-a^2r^2/2}}{\sqrt{1-a^2r^2}}\,\dd r.
		\label{eq:vs-radar-angle}
	\end{equation}
	We measure this angle from the launch direction in a Cartesian frame on
	the axis. To intercept the signal at the surface, the transponder must
	lie at this azimuth. On the return leg the signal takes the same time and
	\(\dot\phi\) keeps its sign. For the comparison with flat spacetime we
	match the rod lengths using Eq.~\eqref{eq:vs-rod}, which gives
	\begin{equation}
		\ell_{\rm in}(R)=\frac1a\sqrt{\frac\pi2}
		\operatorname{erf}\left(\frac{aR}{\sqrt2}\right)
		\quad(a>0),\qquad \ell_{\rm in}(R)|_{a=0}=R,
		\label{eq:vs-rod-erf}
	\end{equation}
	Expanding the resulting difference between the radar clock readings
	at weak rotation gives
	\begin{equation}
		\delta\tau_{\rm rod}^{\rm in}
		=-\frac{a^2R^3}{3}+\frac{a^4R^5}{20}
		-\frac{a^6R^7}{56}+O(a^8R^9).
		\label{eq:vs-radar-series}
	\end{equation}
	
	For a transponder outside the dust at low or critical rotation, we add
	the time and rod length in the exterior to their interior values,
	\begin{align}
		T_{\rm cyl}(r_o)=T_{\rm in}(R)
		+\int_R^{r_o}\frac{\sqrt{H(r)L(r)}}r\,\dd r,\qquad
		\ell_{\rm cyl}(r_o)=\ell_{\rm in}(R)
		+\int_R^{r_o}\sqrt{H(r)}\,\dd r.
	\end{align}
	We measure the rod length along a curve orthogonal to the worldlines of
	stationary observers. A stationary transponder follows a timelike
	worldline only if \(F_+(r_o)>0\), which requires
	\begin{equation}
		r_o/R<e^{\eta/q};\qquad
		r_o/R<e\quad\hbox{at }aR=1/2.
		\label{eq:vs-transponder-domain}
	\end{equation}
	For \(0<aR<1/2\), \(\eta/q>1\). At \(a=0\), the transponder can remain
	stationary at any radius. We place it where the outgoing signal reaches
	\(r_o\) and require it to send light back immediately with zero angular
	and axial momenta. The central clock then records a round-trip time of
	\(2T_{\rm cyl}\).
	
	The high-precision calculation and an independent adaptive quadrature
	in double precision gave consistent return times at the sampled points.
	Section~\ref{sec:resolution} discusses the errors that enter a timing
	measurement.
	\Needspace{9\baselineskip}

	\section{Derivation of the plane-symmetric solution}\label{app:kess}
	\label{app:kess-planar}
	
	To obtain the coupled background for the scalar--light comparison,
	we solve the Einstein constraint in
	Eq.~\eqref{eq:kess-planar-equations} for $A'>0$ and differentiate
	the conserved scalar flux. This gives the first-order system
	\begin{equation}
		A'=\frac{s}{\sqrt6\,\mpl}\sqrt{1-\frac32x},\qquad
		s'=-3A's\frac{1-x}{1-3x},\qquad x=\frac{c_4s^2}{\Lambda^4}.
		\label{eq:kess-planar-first-order-system}
	\end{equation}
	We choose \(A(0)=0\) so that \(t\) measures the emitter's proper time,
	and fix the scalar gradient \(s(0)=q>0\) there as in
	Section~\ref{sec:kessence}. With \(g=c_4/\Lambda^4\), the conserved flux
	determines \(A\) at each value of \(s\).
	Separating variables in the scalar equation then gives the distance \(z\)
	at which the gradient has value \(s(z)\),
	\begin{equation}
		\begin{aligned}
			e^{3A(s)}=\frac{q(1-gq^2)}{s(1-gs^2)},\qquad
			z=\sqrt{\frac23}\,\mpl\int_{s(z)}^q
			\frac{1-3g\sigma^2}
			{\sigma^2(1-g\sigma^2)\sqrt{1-\frac32g\sigma^2}}\,\dd\sigma.
		\end{aligned}
		\label{eq:kess-planar-quadrature}
	\end{equation}
	For $|g|q^2\leq\eta<1/3$, the integrand is positive and diverges as
	$\sigma^{-2}$ at zero. Each finite $z\geq0$ therefore determines a unique
	$0<s(z)\leq q$ and a finite $A$. On finite intervals both fields
	depend smoothly on the coupling, with $1-x,1-3x>0$ throughout.
	The scalar cone therefore stays Lorentzian up to the receiver in the
	planar region of Section~\ref{sec:kessence}.
	
	To find how the quartic interaction changes the solution, we keep the
	emitter conditions fixed and expand in \(\delta=c_4q^2/\Lambda^4\). With
	\(u=1+3hz\), the fields take the form
	\begin{equation}
		\begin{aligned}
			A&=\frac13\log u+
			\delta\left(-\frac13+\frac5{12u}-\frac1{12u^2}\right)
			+\order(\delta^2),\\
			s&=\frac q{u}\left[1+
			\delta\left(-\frac5{4u}+\frac5{4u^2}\right)
			+\order(\delta^2)\right].
		\end{aligned}
		\label{eq:kess-planar-background-response}
	\end{equation}
	To first order, these fields satisfy both Einstein equations, conserve
	the scalar current and obey both boundary conditions. The acoustic and
	matter metrics give
	\begin{equation}
		G^{\rm ac}_{zz}=\frac{1-x}{1-3x},\qquad
		g^{tt}=(G_{\rm ac}^{-1})^{tt}=-e^{-2A}<0.
		\label{eq:kess-planar-acoustic-metric}
	\end{equation}
	Writing \(n_\parallel=\sqrt{(1-x)/(1-3x)}\), we obtain \(\dd
	t_g=e^{-A}\dd z\) for light moving along \(z\) and \(\dd t_{\rm
		ac}=n_\parallel e^{-A}\dd z\) for the scalar. Each path gives the
	earliest reception for its mode within the planar region, by
	Eq.~\eqref{eq:slab-optical-minimum}. We integrate the two travel times
	and multiply their difference by \(e^{A(L)}\) to express the delay on the
	receiver's clock, as in Eq.~\eqref{eq:kess-planar-delay}.
	
	At \(c_4=0\), the travel times agree and \(n_\parallel=1\).
	The change in the receiver factor \(e^{A(L)}\) thus multiplies a
	vanishing travel-time difference, and the change in \(e^{-A(z)}\)
	inside the integral multiplies \(n_\parallel-1=0\). Only the change in
	\(n_\parallel\) contributes to the response in
	Eq.~\eqref{eq:kess-planar-response},
	\begin{equation}
		\left.\frac{\partial\Delta\tau_{\rm pl}}{\partial c_4}\right|_0
		=\frac{u_L^{1/3}}{\Lambda^4}
		\int_0^L\frac{q^2\,\dd z}{u^{7/3}}
		=\frac{q^2}{4h\Lambda^4}\left(u_L^{1/3}-u_L^{-1}\right).
		\label{eq:kess-planar-kernel-derivation}
	\end{equation}
	We can also evaluate Eq.~\eqref{eq:same-clock-response} using
	Eq.~\eqref{eq:slab-covariant-specialisation} and the energy at reception
	from Section~\ref{sec:time-delay-bounds}. The normalisation \(E\)
	cancels between numerator and denominator, giving the same integral.
	
	We checked the nonlinear solution at forty parameter combinations with
	\(10^{-2}\le hL\le10\) and \(10^{-4}\le|\delta|\le2\times10^{-2}\),
	including both signs of the coupling. We integrated
	Eq.~\eqref{eq:kess-planar-first-order-system} and the clock integral.
	
	\section{Optimisation of the radar advance}
	\label{app:radar-optimisation}
	In Fig.~\ref{fig:geometric-overlap}, the radar allowance sets an upper
	limit on the fractional advance relative to the reference. The
	table gives the allowance needed to include the cylinder at A and the
	spherical geometry at B. To find how small the advance can be in each
	geometry, we vary its parameters while requiring focusing.
	\begin{center}
		\begin{tabular}{ccl}
			\hline
			Point & Coordinates & Required allowance \\
			\hline
			A & $(aR,\Delta z/R)=(0.3,10)$ & $\varepsilon_A=\mathcal A_{\rm VS}(0.3)\simeq1.5\%$ \\
			B & $(\mu,T/m)=(-2\pi^2-0.5,1)$ & $\varepsilon_B=\mathcal A(\mu_0-0.5)\simeq1.2\%$ \\
			\hline
		\end{tabular}
	\end{center}
	The dotted blue contours through A and B mark the respective allowances,
	including equality. Both contours are vertical because the radial radar
	advance depends only on \(aR\) in the cylinder and on \(\mu\) in the
	spherical geometry. The vertical coordinate describes the separate axial
	or circular geodesic. The solid blue contours bound the larger common regions
	for an allowance of \(3\%\).
	
	For the cylinder, we first determine how the radar advance depends on
	rotation. We write $x=aR$ and $\eta=\Delta z/R$. Substituting
	$v=ar$ into Eqs.~\eqref{eq:vs-radar-time} and \eqref{eq:vs-rod} gives
	\begin{equation}
		\mathcal A_{\rm VS}(x)
		=1-\frac{\displaystyle\int_0^x e^{-v^2/2}\sqrt{1-v^2}\,\dd v}
		{\displaystyle\int_0^x e^{-v^2/2}\,\dd v},
		\qquad 0<x\leq\frac12.
		\label{eq:vs-advance-optimisation}
	\end{equation}
	The ratio averages the strictly decreasing function
	$\sqrt{1-v^2}$ with a positive weight. Increasing the upper endpoint
	adds values below the previous average, so the ratio decreases and
	$\mathcal A_{\rm VS}$ strictly increases. At A, the first axial
	conjugate point occurs at
	$\Delta z/R=\pi/(0.3\sqrt2)\simeq7.405<10$, and the matched geometry
	admits a global time function. Point A therefore belongs to
	$\mathcal C_{\rm VS}(\varepsilon_A)$.
	
	At fixed axial length \(\eta\), the conjugate point lies strictly before
	reception precisely when \(x>\pi/(\sqrt2\eta)\). The radar advance increases with
	rotation, so imposing this condition together with \(x\leq1/2\) gives
	\begin{equation}
		\inf_{\pi/(\sqrt2\eta)<x\leq1/2}\mathcal A_{\rm VS}(x)
		=\mathcal A_{\rm VS}\!\left(\frac{\pi}{\sqrt2\eta}\right),
		\qquad \eta>\sqrt2\pi.
		\label{eq:vs-fixed-length-infimum}
	\end{equation}
	At fixed \(\eta\), the radar advance approaches this value from above.
	At the limiting rotation the conjugate point coincides with reception.
	For \(\eta=10\), the limiting advance is about \(0.82\%\) as
	\(x\downarrow\pi/(10\sqrt2)\). If we allow arbitrarily large
	\(\eta\), we can take \(x\to0^+\) while keeping
	\(\eta>\pi/(\sqrt2x)\). The conjugate point then remains strictly
	before reception even as the radar advance approaches zero.
	
	For the spherical comparison, we keep $r_{\rm e}=6m$, $r_{\rm m}=10m$
	and \(\mu_0=-2\pi^2\) fixed. At B the tilt gives a conjugate point at
	\(T_{\rm tilt}/m\simeq0.85<1\). The sine profile first gives a
	vanishing trace at \(T_{\rm tr}/m\simeq1.21>1\), so at B the trace is
	still negative, with \(m\mathcal F^{(t)}\simeq-4.7\). The tilt
	therefore puts B in \(\mathcal C_{\rm tilt}(\varepsilon_B)\). At \(T=m\),
	Eq.~\eqref{eq:kess-conjugacy-infimum} shows that the advance can approach
	zero while the conjugate point from this tilt stays strictly inside the segment. No
	configuration in the comparison attains zero advance.
	
	We can instead require the trace to exceed zero by a given amount. For
	\(t=T/m>0\), we impose \(m\mathcal F^{(t)}\geq\delta_{\rm tr}>0\) and
	minimise the advance over the configurations that meet this condition.
	Combining Eq.~\eqref{eq:kess-metric-region-focus} with the monotonicity
	result in Section~\ref{sec:kess-timing-conditions} gives
	\begin{equation}
		\begin{gathered}
			\mu_*=-\frac{3\pi^2}{t^2}-\frac{2\delta_{\rm tr}}{t},\qquad
			\inf_{\substack{\mu<\mu_0\\m\mathcal F^{(t)}\geq\delta_{\rm tr}}}
			\mathcal A(\mu)
			=\begin{cases}
				\mathcal A(\mu_*),&\mu_*<\mu_0,\\
				0,&\mu_*\geq\mu_0.
			\end{cases}
		\end{gathered}
		\label{eq:metric-margin-optimisation}
	\end{equation}
	When \(\mu_*<\mu_0\), the configuration at \(\mu_*\) attains the minimum.
	When \(\mu_*\geq\mu_0\), the advance approaches zero as
	\(\mu\to\mu_0^-\). The comparison requires \(\mu<\mu_0\), so every
	configuration still has a positive advance. Requiring only \(m\mathcal
	F^{(t)}>0\) gives the infimum
	\begin{equation}
		\inf_{\substack{\mu<\mu_0\\m\mathcal F^{(t)}>0}}\mathcal A(\mu)
		=1-\frac{\widehat\tau\!\left(\min\{\mu_0,-3\pi^2/t^2\}\right)}
		{\widehat\tau(\mu_0)}.
		\label{eq:metric-strict-trace-infimum}
	\end{equation}
	No configuration attains this infimum. At \(T=m\), it is about
	\(18\%\), so a \(3\%\) allowance excludes all configurations that
	meet the trace condition. For \(t\geq\sqrt{3/2}\), the infimum falls to
	zero. The duration therefore affects the threshold, as do the reference
	and the apparatus. The geodesics in this example follow the spacetime
	metric. The scalar principal tensor degenerates on this branch, so a
	timing bound on the couplings of a propagating scalar would require a
	different background.

	\section{Periodic optical identities}
	\label{sec:periodic-optics}
	\label{sec:chronology-horizons}
	\label{app:periodic-optics}
	Integrating the optical equation around a closed orbit gives the change
	in expansion after one circuit. For a CTC \(\Gamma\), we take the orbit
	to follow a smooth, single-valued field \(U^a\) of unit timelike vectors
	in a neighbourhood of the curve. If the optical quantities of this flow
	repeat after one period in proper time, the change in expansion vanishes.
	Integrating Eq.~\eqref{eq:timelike-ray} over that period gives
	\begin{equation}
		\oint_\Gamma R_{UU}\,\dd\tau
		=\oint_\Gamma\left[
		-\frac{\Theta^2}{D-1}-\Sigma^2+\Omega^2+\nabla_a A^a
		\right]\dd\tau.
		\label{eq:closed-timelike-balance}
	\end{equation}
	The divergence of the acceleration depends on the flow near the orbit.
	We integrate it along a single worldline, where the volume divergence
	theorem does not apply. If the particles follow geodesics in a neighbourhood
	of the orbit and the vorticity vanishes on it, the right-hand side is
	nonpositive. The curvature contraction \(R_{UU}\) must then be
	nonpositive somewhere on the orbit. Vorticity or a nonzero divergence of
	the acceleration can balance a positive Ricci contribution.
	
	A null geodesic can return to the same event and direction with a
	different affine normalisation. For a smooth closed curve this allows
	\begin{equation}
		\gamma(\lambda_2)=\gamma(\lambda_1),\qquad
		k^a(\lambda_2)=\zeta\,k^a(\lambda_1),\qquad \zeta>0.
		\label{eq:null-affine-holonomy}
	\end{equation}
	The affine tangent returns to its initial value if \(\zeta=1\). We impose
	this condition and require a regular congruence with zero twist, a
	single-valued affine tangent and optical quantities that repeat after one
	circuit. Integrating Eq.~\eqref{eq:null-ray} then gives
	\begin{equation}
		\oint_\gamma R_{kk}\,\dd\lambda
		=-\oint_\gamma\left[
		\frac{\theta^2}{D-2}+\sigma^2\right]\dd\lambda\leq0.
		\label{eq:closed-null-balance}
	\end{equation}
	Under null convergence, continuity requires
	\(R_{kk}=\theta=\sigma_{ab}=0\) at every point on the orbit. If the
	matrix \(J\) of transverse Jacobi fields is nonsingular, then the optical
	matrix is \(B=J'J^{-1}\). Its twist, expansion and shear all vanish, so
	\(B=0\). Equation~\eqref{eq:index-tidal-matrix} then gives
	\(B'=J''J^{-1}-B^2=-\mathcal R-B^2\), which also requires the tidal
	matrix \(\mathcal R\) to vanish along the orbit.
	
	The index test applies to displacements that vanish at two endpoints. For
	example, every geodesic segment that generates a smooth achronal null
	boundary must obey Eq.~\eqref{eq:achronal-F}. A positive test therefore
	rules out that segment as a generator. Locating the boundary of a region
	with CTCs requires its global causal structure. A caustic or a crease can
	end the smooth part of a null boundary. To identify a Cauchy horizon,
	we must also determine the domain of dependence.
	
	The theorem on the avoidance of compact sets requires null geodesic
	completeness, null convergence and the null generic condition
	\cite{GaoWald2000}. Our focusing tests use curvature along
	finite segments. In the examples in the main text, we determine the
	causal structure and arrival times directly from the metric.
	\bibliographystyle{JHEPmod}
	\bibliography{caueft}

@article{Raychaudhuri1955,
  author  = {Raychaudhuri, Amalkumar},
  title   = {Relativistic Cosmology. {I}},
  journal = {Phys. Rev.},
  volume  = {98},
  pages   = {1123--1126},
  year    = {1955},
  doi     = {10.1103/PhysRev.98.1123}
}

@article{Donoghue1994,
  author        = {Donoghue, John F.},
  title         = {General Relativity as an Effective Field Theory: The Leading Quantum Corrections},
  journal       = {Phys. Rev. D},
  volume        = {50},
  pages         = {3874--3888},
  year          = {1994},
  eprint        = {gr-qc/9405057},
  archivePrefix = {arXiv},
  primaryClass  = {gr-qc},
  doi           = {10.1103/PhysRevD.50.3874}
}

@article{Burgess2004,
  author        = {Burgess, Cliff P.},
  title         = {Quantum Gravity in Everyday Life: General Relativity as an Effective Field Theory},
  journal       = {Living Rev. Rel.},
  volume        = {7},
  pages         = {5},
  year          = {2004},
  eprint        = {gr-qc/0311082},
  archivePrefix = {arXiv},
  primaryClass  = {gr-qc},
  doi           = {10.12942/lrr-2004-5}
}

@article{Borde1987,
  author  = {Borde, Arvind},
  title   = {Geodesic Focusing, Energy Conditions and Singularities},
  journal = {Class. Quant. Grav.},
  volume  = {4},
  pages   = {343--356},
  year    = {1987},
  doi     = {10.1088/0264-9381/4/2/015}
}

@article{GaoWald2000,
  author        = {Gao, Sijie and Wald, Robert M.},
  title         = {Theorems on Gravitational Time Delay and Related Issues},
  journal       = {Class. Quant. Grav.},
  volume        = {17},
  pages         = {4999--5008},
  year          = {2000},
  eprint        = {gr-qc/0007021},
  archivePrefix = {arXiv},
  primaryClass  = {gr-qc},
  doi           = {10.1088/0264-9381/17/24/305}
}

@article{Hawking1992,
  author  = {Hawking, Stephen W.},
  title   = {Chronology Protection Conjecture},
  journal = {Phys. Rev. D},
  volume  = {46},
  pages   = {603--611},
  year    = {1992},
  doi     = {10.1103/PhysRevD.46.603}
}

@article{Israel1966,
  author  = {Israel, Werner},
  title   = {Singular Hypersurfaces and Thin Shells in General Relativity},
  journal = {Nuovo Cim. B},
  volume  = {44},
  pages   = {1--14},
  year    = {1966},
  doi     = {10.1007/BF02710419},
  note    = {Erratum: Nuovo Cim. B 48 (1967) 463}
}

@article{Lewis1932,
  author  = {Lewis, Thomas},
  title   = {Some Special Solutions of the Equations of Axially Symmetric Gravitational Fields},
  journal = {Proc. R. Soc. Lond. A},
  volume  = {136},
  number  = {829},
  pages   = {176--192},
  year    = {1932},
  doi     = {10.1098/rspa.1932.0073}
}

@article{vanStockum1937,
  author  = {van Stockum, W. J.},
  title   = {The Gravitational Field of a Distribution of Particles Rotating about an Axis of Symmetry},
  journal = {Proc. R. Soc. Edinburgh},
  volume  = {57},
  pages   = {135--154},
  year    = {1938},
  doi     = {10.1017/S0370164600013699}
}

@article{BrownKuchar1995,
  author        = {Brown, J. David and Kucha{\v r}, Karel V.},
  title         = {Dust as a Standard of Space and Time in Canonical Quantum Gravity},
  journal       = {Phys. Rev. D},
  volume        = {51},
  pages         = {5600--5629},
  year          = {1995},
  eprint        = {gr-qc/9409001},
  archivePrefix = {arXiv},
  primaryClass  = {gr-qc},
  doi           = {10.1103/PhysRevD.51.5600}
}

@article{Tipler1974,
  author  = {Tipler, Frank J.},
  title   = {Rotating Cylinders and the Possibility of Global Causality Violation},
  journal = {Phys. Rev. D},
  volume  = {9},
  pages   = {2203--2206},
  year    = {1974},
  doi     = {10.1103/PhysRevD.9.2203}
}

@article{CostaEtAl2021,
  author        = {Costa, L. Filipe O. and Nat{\'a}rio, Jos{\'e} and Santos, N. O.},
  title         = {Gravitomagnetism in the {Lewis} Cylindrical Metrics},
  journal       = {Class. Quant. Grav.},
  volume        = {38},
  pages         = {055003},
  year          = {2021},
  eprint        = {1912.09407},
  archivePrefix = {arXiv},
  primaryClass  = {gr-qc},
  doi           = {10.1088/1361-6382/abc570}
}

@article{GarrigaMukhanov1999,
  author        = {Garriga, Jaume and Mukhanov, V. F.},
  title         = {Perturbations in {$k$}-Inflation},
  journal       = {Phys. Lett. B},
  volume        = {458},
  pages         = {219--225},
  year          = {1999},
  eprint        = {hep-th/9904176},
  archivePrefix = {arXiv},
  primaryClass  = {hep-th},
  doi           = {10.1016/S0370-2693(99)00602-4}
}

@article{BabichevEtAl2008,
  author        = {Babichev, Eugeny and Mukhanov, Viatcheslav and Vikman, Alexander},
  title         = {{$k$}-Essence, Superluminal Propagation, Causality and Emergent Geometry},
  journal       = {JHEP},
  volume        = {02},
  pages         = {101},
  year          = {2008},
  eprint        = {0708.0561},
  archivePrefix = {arXiv},
  primaryClass  = {hep-th},
  doi           = {10.1088/1126-6708/2008/02/101}
}

@article{GhostCondensate2004,
  author        = {Arkani-Hamed, Nima and Cheng, Hsin-Chia and Luty, Markus A. and Mukohyama, Shinji},
  title         = {Ghost Condensation and a Consistent Infrared Modification of Gravity},
  journal       = {JHEP},
  volume        = {05},
  pages         = {074},
  year          = {2004},
  eprint        = {hep-th/0312099},
  archivePrefix = {arXiv},
  primaryClass  = {hep-th},
  doi           = {10.1088/1126-6708/2004/05/074}
}

@article{GibbonsEtAl2005,
  author        = {Gibbons, G. W. and L{\"u}, H. and Page, Don N. and Pope, C. N.},
  title         = {The General {Kerr--de Sitter} Metrics in All Dimensions},
  journal       = {J. Geom. Phys.},
  volume        = {53},
  pages         = {49--73},
  year          = {2005},
  eprint        = {hep-th/0404008},
  archivePrefix = {arXiv},
  primaryClass  = {hep-th},
  doi           = {10.1016/j.geomphys.2004.05.001}
}

@article{DrummondHathrell1980,
  author  = {Drummond, I. T. and Hathrell, S. J.},
  title   = {{QED} Vacuum Polarization in a Background Gravitational Field and Its Effect on the Velocity of Photons},
  journal = {Phys. Rev. D},
  volume  = {22},
  pages   = {343--355},
  year    = {1980},
  doi     = {10.1103/PhysRevD.22.343}
}

@article{ReallTanahashiWay2014,
  author        = {Reall, Harvey S. and Tanahashi, Norihiro and Way, Benson},
  title         = {Causality and Hyperbolicity of {Lovelock} Theories},
  journal       = {Class. Quant. Grav.},
  volume        = {31},
  pages         = {205005},
  year          = {2014},
  eprint        = {1406.3379},
  archivePrefix = {arXiv},
  primaryClass  = {hep-th},
  doi           = {10.1088/0264-9381/31/20/205005}
}

@article{PapalloReall2017,
  author        = {Papallo, Giuseppe and Reall, Harvey S.},
  title         = {On the Local Well-Posedness of {Lovelock} and {Horndeski} Theories},
  journal       = {Phys. Rev. D},
  volume        = {96},
  pages         = {044019},
  year          = {2017},
  eprint        = {1705.04370},
  archivePrefix = {arXiv},
  primaryClass  = {gr-qc},
  doi           = {10.1103/PhysRevD.96.044019}
}

@article{deRhamTolley2020,
  author        = {de Rham, Claudia and Tolley, Andrew J.},
  title         = {Causality in Curved Spacetimes: The Speed of Light and Gravity},
  journal       = {Phys. Rev. D},
  volume        = {102},
  pages         = {084048},
  year          = {2020},
  eprint        = {2007.01847},
  archivePrefix = {arXiv},
  primaryClass  = {hep-th},
  doi           = {10.1103/PhysRevD.102.084048}
}

@article{deRhamTolleyZhang2022,
  author        = {de Rham, Claudia and Tolley, Andrew J. and Zhang, Jun},
  title         = {Causality Constraints on Gravitational Effective Field Theories},
  journal       = {Phys. Rev. Lett.},
  volume        = {128},
  number        = {13},
  pages         = {131102},
  year          = {2022},
  eprint        = {2112.05054},
  archivePrefix = {arXiv},
  primaryClass  = {gr-qc},
  doi           = {10.1103/PhysRevLett.128.131102}
}

@article{AdamsEtAl2006,
  author        = {Adams, Allan and Arkani-Hamed, Nima and Dubovsky, Sergei and Nicolis, Alberto and Rattazzi, Riccardo},
  title         = {Causality, Analyticity and an {IR} Obstruction to {UV} Completion},
  journal       = {JHEP},
  volume        = {10},
  pages         = {014},
  year          = {2006},
  eprint        = {hep-th/0602178},
  archivePrefix = {arXiv},
  primaryClass  = {hep-th},
  doi           = {10.1088/1126-6708/2006/10/014}
}

@article{CamanhoEtAl2016,
  author        = {Camanho, Xi{\'a}n O. and Edelstein, Jos{\'e} D. and Maldacena, Juan and Zhiboedov, Alexander},
  title         = {Causality Constraints on Corrections to the Graviton Three-Point Coupling},
  journal       = {JHEP},
  volume        = {02},
  pages         = {020},
  year          = {2016},
  eprint        = {1407.5597},
  archivePrefix = {arXiv},
  primaryClass  = {hep-th},
  doi           = {10.1007/JHEP02(2016)020}
}

@article{LeeNilssonThakur2026,
  author        = {Lee, Bum-Hoon and Nilsson, Nils A. and Thakur, Somyadip},
  title         = {Global causality constraints in rotating scalar-tensor spacetimes},
  journal       = {Phys. Rev. D},
  year          = {2026},
  eprint        = {2602.17724},
  archivePrefix = {arXiv},
  primaryClass  = {gr-qc},
  doi           = {10.1103/3wgy-tzpl},
  url           = {https://arxiv.org/abs/2602.17724},
  volume        = {114},
  number        = {8},
  pages         = {084027}
}

@article{FewsterKontou2020,
  author        = {Fewster, Christopher J. and Kontou, Eleni-Alexandra},
  title         = {A New Derivation of Singularity Theorems with Weakened Energy Hypotheses},
  journal       = {Class. Quant. Grav.},
  volume        = {37},
  pages         = {065010},
  year          = {2020},
  eprint        = {1907.13604},
  archivePrefix = {arXiv},
  primaryClass  = {gr-qc},
  doi           = {10.1088/1361-6382/ab685b}
}

@article{Witten2020,
  author        = {Witten, Edward},
  title         = {Light Rays, Singularities, and All That},
  journal       = {Rev. Mod. Phys.},
  volume        = {92},
  pages         = {045004},
  year          = {2020},
  eprint        = {1901.03928},
  archivePrefix = {arXiv},
  primaryClass  = {hep-th},
  doi           = {10.1103/RevModPhys.92.045004}
}

@article{Reall2021,
  author        = {Reall, Harvey S.},
  title         = {Causality in Gravitational Theories with Second Order Equations of Motion},
  journal       = {Phys. Rev. D},
  volume        = {103},
  pages         = {084027},
  year          = {2021},
  eprint        = {2101.11623},
  archivePrefix = {arXiv},
  primaryClass  = {gr-qc},
  doi           = {10.1103/PhysRevD.103.084027}
}

@article{BucciottiEtAl2026,
  author        = {Bucciotti, Bruno and Creminelli, Paolo and Longo, Alessandro and McBlain, Warin Patrick and Trincherini, Enrico},
  title         = {On the Asymptotic Causal Structure in Gravitational {EFTs}},
  year          = {2026},
  eprint        = {2605.00089},
  archivePrefix = {arXiv},
  primaryClass  = {hep-th},
  url           = {https://arxiv.org/abs/2605.00089}
}

@article{GibbonsEtAl2009Optical,
  author        = {Gibbons, G. W. and Herdeiro, C. A. R. and Warnick, C. M. and Werner, M. C.},
  title         = {Stationary Metrics and Optical {Zermelo--Randers--Finsler} Geometry},
  journal       = {Phys. Rev. D},
  volume        = {79},
  pages         = {044022},
  year          = {2009},
  eprint        = {0811.2877},
  archivePrefix = {arXiv},
  primaryClass  = {gr-qc},
  doi           = {10.1103/PhysRevD.79.044022}
}

@article{SokolowskiGolda2015,
  author = {Soko{\l}owski, Leszek M. and Golda, Zdzis{\l}aw A.},
  title = {Jacobi fields, conjugate points and cut points on timelike geodesics in special spacetimes},
  journal = {Acta Phys. Polon. B},
  volume = {46},
  year = {2015},
  pages = {773--787},
  doi = {10.5506/APhysPolB.46.773},
  eprint = {1402.3976},
  archivePrefix = {arXiv},
  primaryClass = {gr-qc}
}

@article{CarrilloGonzalezEtAl2022,
 author = {Carrillo Gonz{\'a}lez, Mariana and de Rham, Claudia and Pozsgay, Victor and Tolley, Andrew J.},
 title = {Causal Effective Field Theories},
 journal = {Phys. Rev. D},
 volume = {106},
 pages = {105018},
 year = {2022},
 eprint = {2207.03491},
 archivePrefix = {arXiv},
 primaryClass = {hep-th},
 doi = {10.1103/PhysRevD.106.105018}
}

@article{CarrilloGonzalez2024,
 author = {Carrillo Gonz{\'a}lez, Mariana},
 title = {Bounds on {EFT}'s in an expanding Universe},
 journal = {Phys. Rev. D},
 volume = {109},
 pages = {085008},
 year = {2024},
 eprint = {2312.07651},
 archivePrefix = {arXiv},
 primaryClass = {hep-th},
 doi = {10.1103/PhysRevD.109.085008}
}

@article{HuiEtAl2025,
  author        = {Hui, Lam and Nicolis, Alberto and Podo, Alessandro and Zhou, Shengjia},
  title         = {Microcausality without {Lorentz} invariance},
  journal       = {JHEP},
  volume        = {07},
  pages         = {188},
  year          = {2025},
  eprint        = {2502.04215},
  archivePrefix = {arXiv},
  primaryClass  = {hep-th},
  doi           = {10.1007/JHEP07(2025)188}
}

@article{deRhamEtAl2017,
 author = {de Rham, Claudia and Melville, Scott and Tolley, Andrew J. and Zhou, Shuang-Yong},
 title = {Positivity bounds for scalar field theories},
 journal = {Phys. Rev. D}, volume = {96}, number = {8}, pages = {081702}, year = {2017},
 doi = {10.1103/PhysRevD.96.081702}, eprint = {1702.06134}, archivePrefix = {arXiv}, primaryClass = {hep-th}
}

@article{TokudaEtAl2020,
 author = {Tokuda, Junsei and Aoki, Katsuki and Hirano, Shin'ichi},
 title = {Gravitational positivity bounds},
 journal = {JHEP}, volume = {11}, pages = {054}, year = {2020},
 doi = {10.1007/JHEP11(2020)054}, eprint = {2007.15009}, archivePrefix = {arXiv}, primaryClass = {hep-th}
}

@book{HawkingEllis1973,
  author = {Hawking, S. W. and Ellis, G. F. R.},
  title = {The Large Scale Structure of Space-Time},
  publisher = {Cambridge University Press},
  year = {1973},
  doi = {10.1017/CBO9780511524646}
}

@article{Minguzzi2019,
  author = {Minguzzi, Ettore},
  title = {Lorentzian Causality Theory},
  journal = {Living Rev. Rel.},
  volume = {22},
  pages = {3},
  year = {2019},
  doi = {10.1007/s41114-019-0019-x}
}

@article{Godel1949,
  author = {G{\"o}del, Kurt},
  title = {An Example of a New Type of Cosmological Solutions of {Einstein}'s Field Equations of Gravitation},
  journal = {Rev. Mod. Phys.},
  volume = {21},
  pages = {447--450},
  year = {1949},
  doi = {10.1103/RevModPhys.21.447}
}

@article{HollowoodShore2016,
  author = {Hollowood, Timothy J. and Shore, Graham M.},
  title = {Causality Violation, Gravitational Shockwaves and {UV} Completion},
  journal = {JHEP},
  volume = {03},
  pages = {129},
  year = {2016},
  doi = {10.1007/JHEP03(2016)129},
  eprint = {1512.04952},
  archivePrefix = {arXiv},
  primaryClass = {hep-th}
}

@article{SawickiTrenklerVikman2025,
    author        = "Sawicki, Ignacy and Trenkler, Georg
                     and Vikman, Alexander",
    title         = "{Causality and Stability from Acoustic Geometry}",
    journal       = "JHEP",
    volume        = "10",
    pages         = "227",
    year          = "2025",
    doi           = "10.1007/JHEP10(2025)227",
    eprint        = "2412.21169",
    archivePrefix = "arXiv",
    primaryClass  = "gr-qc"
}

@article{GoonHinterbichler2017,
  author        = {Goon, Garrett and Hinterbichler, Kurt},
  title         = {Superluminality, black holes and {EFT}},
  journal       = {JHEP},
  volume        = {02},
  year          = {2017},
  pages         = {134},
  doi           = {10.1007/JHEP02(2017)134},
  eprint        = {1609.00723},
  archivePrefix = {arXiv},
  primaryClass  = {hep-th}
}

@article{LeichenauerLevine2019,
  author        = {Leichenauer, Stefan and Levine, Adam},
  title         = {Upper and lower bounds on the integrated null energy in gravity},
  journal       = {JHEP},
  volume        = {01},
  year          = {2019},
  pages         = {133},
  doi           = {10.1007/JHEP01(2019)133},
  eprint        = {1808.09970},
  archivePrefix = {arXiv},
  primaryClass  = {hep-th}
}

@article{CriadoPerezVictoria2019,
  author        = {Criado, Juan Carlos and P{\'e}rez-Victoria, Manuel},
  title         = {Field redefinitions in effective theories at higher orders},
  journal       = {JHEP},
  volume        = {03},
  year          = {2019},
  pages         = {038},
  doi           = {10.1007/JHEP03(2019)038},
  eprint        = {1811.09413},
  archivePrefix = {arXiv},
  primaryClass  = {hep-ph}
}

@article{GrojeanJiangVuong2026,
  author        = {Grojean, Christophe and Jiang, Minyuan and Vuong, Pham Ngoc Hoa},
  title         = {Shockwaves and time delays in {Einstein-Maxwell} effective field theory},
  journal       = {JHEP},
  volume        = {05},
  year          = {2026},
  pages         = {253},
  doi           = {10.1007/JHEP05(2026)253},
  eprint        = {2512.15927},
  archivePrefix = {arXiv},
  primaryClass  = {hep-th}
}

@article{Glavan2018,
  author        = {Glavan, Dra{\v{z}}en},
  title         = {Perturbative reduction of derivative order in {EFT}},
  journal       = {JHEP},
  volume        = {02},
  year          = {2018},
  pages         = {136},
  doi           = {10.1007/JHEP02(2018)136},
  eprint        = {1710.01562},
  archivePrefix = {arXiv},
  primaryClass  = {hep-th}
}

@article{PapalloReall2015,
  author        = {Papallo, Giuseppe and Reall, Harvey S.},
  title         = {Graviton time delay and a speed limit for small black holes in {Einstein-Gauss-Bonnet} theory},
  journal       = {JHEP},
  volume        = {11},
  year          = {2015},
  pages         = {109},
  doi           = {10.1007/JHEP11(2015)109},
  eprint        = {1508.05303},
  archivePrefix = {arXiv},
  primaryClass  = {gr-qc}
}

@article{RaeymaekersEtAl2010,
  author        = {Raeymaekers, Joris and {Van den Bleeken}, Dieter and Vercnocke, Bert},
  title         = {Relating chronology protection and unitarity through holography},
  journal       = {JHEP},
  volume        = {04},
  year          = {2010},
  pages         = {021},
  doi           = {10.1007/JHEP04(2010)021},
  eprint        = {0911.3893},
  archivePrefix = {arXiv},
  primaryClass  = {hep-th}
}

@article{Babichev2016,
  author        = {Babichev, Eugeny},
  title         = {Formation of caustics in {$k$-essence} and {Horndeski} theory},
  journal       = {JHEP},
  volume        = {04},
  year          = {2016},
  pages         = {129},
  doi           = {10.1007/JHEP04(2016)129},
  eprint        = {1602.00735},
  archivePrefix = {arXiv},
  primaryClass  = {hep-th}
}

@article{KaplanRajendranSerra2025,
  author        = {Kaplan, David E. and Rajendran, Surjeet and Serra, Francesco},
  title         = {Wrong signs are alright},
  journal       = {JHEP},
  volume        = {03},
  year          = {2025},
  pages         = {031},
  doi           = {10.1007/JHEP03(2025)031},
  eprint        = {2406.06681},
  archivePrefix = {arXiv},
  primaryClass  = {hep-th}
}

@article{BellazziniEtAl2022,
  author        = {Bellazzini, Brando and Isabella, Giulia and Lewandowski, Matthew and Sgarlata, Francesco},
  title         = {Gravitational causality and the self-stress of photons},
  journal       = {JHEP},
  volume        = {05},
  year          = {2022},
  pages         = {154},
  doi           = {10.1007/JHEP05(2022)154},
  eprint        = {2108.05896},
  archivePrefix = {arXiv},
  primaryClass  = {hep-th}
}

@article{HollowoodShore2008,
  author        = {Hollowood, Timothy J. and Shore, Graham M.},
  title         = {The causal structure of {QED} in curved spacetime: analyticity and the refractive index},
  journal       = {JHEP},
  volume        = {12},
  year          = {2008},
  pages         = {091},
  doi           = {10.1088/1126-6708/2008/12/091},
  eprint        = {0806.1019},
  archivePrefix = {arXiv},
  primaryClass  = {hep-th}
}

@article{deRhamMelvilleTolley2018,
  author        = {de Rham, Claudia and Melville, Scott and Tolley, Andrew J.},
  title         = {Improved positivity bounds and massive gravity},
  journal       = {JHEP},
  volume        = {04},
  year          = {2018},
  pages         = {083},
  doi           = {10.1007/JHEP04(2018)083},
  eprint        = {1710.09611},
  archivePrefix = {arXiv},
  primaryClass  = {hep-th}
}

@article{NoumiTokuda2023,
  author        = {Noumi, Toshifumi and Tokuda, Junsei},
  title         = {Finite energy sum rules for gravitational {Regge} amplitudes},
  journal       = {JHEP},
  volume        = {06},
  year          = {2023},
  pages         = {032},
  doi           = {10.1007/JHEP06(2023)032},
  eprint        = {2212.08001},
  archivePrefix = {arXiv},
  primaryClass  = {hep-th}
}

@article{CreminelliEtAl2026,
  author        = {Creminelli, Paolo and Longo, Alessandro and Salehian, Borna and Zahed, Ahmadullah},
  title         = {Analyticity and positivity of {Green's} functions without {Lorentz}},
  journal       = {JHEP},
  volume        = {06},
  year          = {2026},
  pages         = {135},
  doi           = {10.1007/JHEP06(2026)135},
  eprint        = {2512.10843},
  archivePrefix = {arXiv},
  primaryClass  = {hep-th}
}

@article{DebDesaiGhosh2026,
  author        = {Deb, Madhukar and Desai, Jay and Ghosh, Diptimoy},
  title         = {Stable causality and microcausality for {Drummond--Hathrell} photons},
  journal       = {JHEP},
  volume        = {05},
  year          = {2026},
  pages         = {311},
  doi           = {10.1007/JHEP05(2026)311},
  eprint        = {2602.06083},
  archivePrefix = {arXiv},
  primaryClass  = {hep-th}
}

@article{BeemEhrlich1979,
  author  = {Beem, John K. and Ehrlich, Paul E.},
  title   = {A {Morse} index theorem for null geodesics},
  journal = {Duke Math. J.},
  volume  = {46},
  number  = {3},
  pages   = {561--569},
  year    = {1979},
  doi     = {10.1215/S0012-7094-79-04629-5}
}
\end{document}